\documentclass[prb,twocolumn,amsmath,amssymb,floatfix,footinbib,bibnotes,longbibliography]{revtex4}
\pdfoutput=1

\usepackage[colorlinks=true,citecolor=blue,linkcolor=magenta]{hyperref}
\usepackage{soul}
\usepackage{multirow}
\usepackage{amsmath}
\usepackage{bbm}
\usepackage{graphicx}
\usepackage{dsfont}
\usepackage{changepage}
\usepackage{fancyhdr}
\usepackage{amsthm, amssymb}
\usepackage{array}
\newcolumntype{P}[1]{>{\centering\arraybackslash}p{#1}}
\usepackage[usenames,dvipsnames]{color}
\usepackage{placeins}
\usepackage[T1]{fontenc}
\usepackage[latin9]{inputenc}
\usepackage[active]{srcltx}
\usepackage{color}
\usepackage{amssymb}
\usepackage{esint}
\usepackage[version=4]{mhchem}
\usepackage{comment}
\usepackage{natbib}
\graphicspath{ {Plots} }

\newcommand{\ci}{\mathrm{i}}
\newcommand{\mc}[1]{\mathcal{#1}}
\newcommand{\mr}[1]{\mathrm{#1}}
\newcommand{\bs}[1]{\boldsymbol{#1}}
\newcommand {\apgt} {\ {\raise-.5ex\hbox{$\buildrel>\over\sim$}}\ }
\newcommand {\aplt} {\ {\raise-.5ex\hbox{$\buildrel<\over\sim$}}\ }

\newcommand {\rem}[1]{}

\def  \w{\omega}
\def  \qinv{Q^{-1}}
\def  \G{\Gamma}
\def  \q0{\frac{\w_k^2}{\G}+z}

\def \titlename { Flocking and non-reciprocity from the semiclassical limit of monitored quantum systems}
\def \authors{Sumilan Banerjee$^1$}
\def \affiliations{$^1$Centre for Condensed Matter Theory, Department of Physics, Indian Institute of Science, Bangalore 560012, India}

\begin{document}
	\title{\titlename}
	\author{\authors}
	\affiliation{\affiliations}
	\email{sumilan@iisc.ac.in}
	\date\today

\maketitle 
{\bf Active matters are assemblies of self-driven units from bacteria to bird flocks that exhibit collective phenomena forbidden in equilibrium, such as flocking phase transitions and non-reciprocal phase interactions. However, given the \emph{macroscopic} nature of the constituents, their theoretical descriptions have to rely on phenomenological mechanisms of self-propulsion, alignment and non-reciprocal couplings in classical stochastic equations, rather than derived from microscopic dynamics. Here we show that paradigmatic active-matter models can emerge from the most basic ingredients of quantum mechanics, namely unitary evolution interspersed with weak measurements and outcome-dependent feedback. Using a Schwinger--Keldysh formulation of continuously monitored quantum particles, we find that, in a suitable semiclassical limit, the measurement record locks onto the classical trajectory, measurement back-action becomes stochastic noise, and quasi-local feedback generates self-propulsion, alignment and engineered non-reciprocal interactions. We thereby derive active Brownian, Vicsek-type, non-reciprocal XY and velocity-alignment dynamics from monitored quantum dipoles, rotors and particles. Moreover, we show that finite-range detectors naturally produce multiplicative noise leading to geometric Brownian motion, the process underlying the Black--Scholes model of asset prices, with  heavy-tailed momentum statistics while leaving the flocking transition intact. Our results establish quantum monitoring as a microscopic route to active matter and reveal an unexpected bridge between quantum measurement, active matter and stochastic finance.}

\section*{Introduction}

\begin{figure*}[t]
\centering
\includegraphics[width=\textwidth]{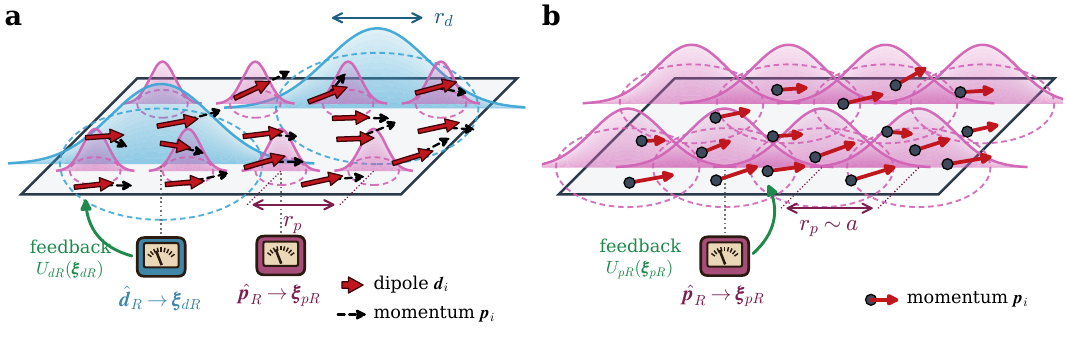}
\caption{{\bf Active matter from monitored quantum particles.} (a) Dipolar particles with momenta $\bs{p}_i$ (dashed arrows) and dipole moments $\bs{d}_i$ (red arrows) are weakly measured by momentum (magenta) and dipole (blue) detectors on a square lattice, with Gaussian ranges $r_p\ll r_d$ (bell-shaped profiles). The outcomes $\bs{\xi}_{pR}$ and $\bs{\xi}_{dR}$ are fed back to the particles (green), which generates friction, self-propulsion and alignment (Sec.~\ref{sec:ActiveRotor}). (b) Particles without internal degrees of freedom, measured only by momentum detectors with overlapping ranges $r_p\sim a$; non-linear feedback yields a preferred speed and velocity alignment (Sec.~\ref{sec:VelocityAlignment}).}
\label{fig:schematic}
\end{figure*}

Active matter is composed of units that consume energy at the individual level and convert it into motion, often directed ones, while dissipating, and thus breaking detailed balance locally \cite{Ramaswamy2010,Marchetti2013,Bechinger2016,Gompper2020,teVrugt2026}. This seemingly simple ingredient gives rise to a wealth of collective behaviour with no analogue in equilibrium. Self-propelled particles that align their directions of motion form flocks with true long-range polar order in two dimensions \cite{Vicsek1995,TonerTu1995,TonerTu1998,Gregoire2004,Chate2020}, purely repulsive self-propelled particles undergo motility-induced phase separation \cite{Fily2012,Cates2015}, and a single active Brownian particle performs persistent motion with a strongly enhanced long-time diffusion constant \cite{Romanczuk2012,Bechinger2016}. It has been recognised that interactions mediated by non-equilibrium agents need not obey Newton's third law. Such non-reciprocal interactions generate chasing, chiral and time-dependent phases, and a new class of non-reciprocal phase transitions \cite{Ivlev2015,Saha2020,You2020,Fruchart2021}; in flocks, non-mutual torques and vision-cone interactions qualitatively change the nature of order \cite{Barberis2016,Dadhichi2020,Loos2023}.

The theoretical description of these phenomena rests on minimal stochastic models -- active Brownian particles, the Vicsek model, Kuramoto-type oscillators \cite{Acebron2005} and their non-reciprocal generalisations -- in which self-propulsion, alignment rules, friction and noise are introduced phenomenologically and justified by symmetry and coarse-graining arguments. Their microscopic origin, in particular that of non-reciprocity, is typically tied to an agent that senses its environment and responds to it. This is made explicit in experiments on feedback-controlled colloids, where particles are propelled according to the measured positions of others, so that vision cones and other non-reciprocal rules are directly programmed through measurement and feedback \cite{Khadka2018,Lavergne2019}. This suggests a broader perspective, in which activity is the outcome of a continuous exchange of energy and information between a system and its observers, and raises two questions. Can the established models of active matter be derived from a fundamental microscopic dynamics, rather than postulated? And what becomes of active phenomena when the constituents themselves are quantum mechanical?

The second question has recently motivated a growing effort to define quantum active matter. Activity has been encoded in non-Hermitian Hamiltonians with spin-dependent asymmetric hopping, leading to quantum analogues of motility-induced phase separation and activity-induced ferromagnetism \cite{Adachi2022,Takasan2024}; in Lindblad dynamics with directed jump operators, giving rise to active quantum flocks with long-range coherence \cite{Khasseh2025}; in quantum analogues of the Vicsek model \cite{Yuan2024}; in non-unitary quantum walks \cite{Yamagishi2024}; in quantum particles dragged by traps that follow active trajectories \cite{Antonov2025}; and in heat-to-motion conversion by internal quantum degrees of freedom \cite{Penner2025}. Non-reciprocal interactions have been proposed in driven-dissipative spin and light--matter systems \cite{Chiacchio2023,Nadolny2025,Hanai2025}, signatures of active motion have been identified in monitored pure-state dynamics of one-dimensional fermions \cite{Steiner2026}, and active motion of single atoms powered by quantum spin exchange with an ultracold bath has been reported experimentally \cite{Burgardt2026}. In most of these approaches, however, activity is engineered at the level of effective jump operators or imposed by a classical drive, and the connection to the continuum models of classical active matter -- including the structure of their noise -- is indirect. A microscopic route that reproduces these models, and identifies how quantum mechanics constrains them, is still lacking.

Here we propose such a route based on monitored quantum dynamics, i.e., unitary evolution interspersed with weak continuous measurements \cite{Caves1987,Jacobs2006,WisemanMilburn2009}. Monitored many-body systems have emerged as a new arena of non-equilibrium physics, hosting measurement-induced transitions in entanglement and chaos \cite{Li2018,Skinner2019,Fisher2023,Ruidas2024}, and feedback based on measurement outcomes enables genuinely new non-equilibrium phases \cite{Friedman2023}. At the same time, measurement-based feedback is now routinely used to control mechanical motion in the quantum regime \cite{Rossi2018,Magrini2021,Tebbenjohanns2021}. Measurement and feedback naturally contain the essential ingredients of activity: detectors locally inject energy and extract information from each constituent, which breaks detailed balance, and feedback can be designed at will -- in particular, the outcome of measuring one degree of freedom can be applied to another, so that the resulting effective interactions need not be reciprocal.

We make this connection explicit for continuously monitored quantum particles with motional and internal (dipolar or rotor) degrees of freedom, measured by finite-range detectors and subjected to outcome-dependent unitary feedback (Fig.~\ref{fig:schematic}). Formulating the conditional density-matrix evolution as a phase-space Schwinger--Keldysh path integral \cite{Kamenev2011,Sieberer2016}, we take a semiclassical limit in which the measurement strength scales with $\hbar^2~$ \cite{Ruidas2024,Das2025}. In this limit, the measurement record follows the classical trajectory of the measured observables, the measurement back-action becomes a set of Gaussian noises, and the feedback produces deterministic forces. We show that (i) monitoring the momenta and dipole moments of quantum dipolar particles, with feedback that couples momentum outcomes to particle positions and the dipole outcomes to both positions and dipole moments, generates friction, self-propulsion and Kuramoto-type alignment, and thus active Brownian and Vicsek-type dynamics with inertia; (ii) feedback that depends non-reciprocally on the outcomes at neighbouring detectors yields non-reciprocal XY models, including vision-cone and anti-symmetric couplings; and (iii) monitoring momenta alone, with linear and non-linear feedback, produces velocity alignment with a selected speed, that is, Rayleigh--Helmholtz active particles with velocity alignment \cite{Erdmann2000}. A generic feature of quasi-local monitoring is a multiplicative noise that renders the particle speed a geometric Brownian motion \cite{BlackScholes1973}. We obtain exact single-particle moments, stationary distributions and effective diffusion constants, which show that this noise produces power-law momentum tails or, with non-linear feedback, randomises the direction of motion at a rate independent of the speed. Large-scale simulations demonstrate that a flocking transition survives this unconventional noise. Remarkably, geometric Brownian motion is the process that Black, Scholes and Merton used to model the price of a stock, whose relative fluctuations are independent of its value \cite{BlackScholes1973,Merton1973}. Its appearance here has a simple origin: a finite-range detector couples to the particle momentum through the spatial gradient of its range function, so that the back-action of the measurement is proportional to the momentum itself, just as the volatility of an asset is proportional to its price. The resulting power-law tails of the momentum distribution mirror the heavy tails of financial returns \cite{Mantegna2000}. Our results thus establish a microscopic, quantum-mechanical foundation for active matter models and a framework in which active phenomena can be followed beyond the semiclassical regime, and reveal an unexpected connection between quantum monitoring, active matter and the stochastic dynamics of financial markets.

\section{Active Brownian motion and flocking from monitored dipolar quantum particles}\label{sec:ActiveRotor}

We first describe a continuum model of dipolar or rotor quantum bosonic particles with positions and momenta $\{\hat{\bs{r}}_i,\hat{\bs{p}}_i\}$ ($i=1,\cdots,N$) moving on a two-dimensional (2D) ($xy$) (square) plane of area $L^2$ under continuous weak measurements and quantum feedback, i.e., weak quantum monitoring. Apart from the motional degrees of freedom, the particles have dipolar moments $\hat{\bs{d}}_i=(\cos\hat{\theta}_i,\sin\hat{\theta}_i)$ with canonically conjugate angular momentum $L_i$ along $z$ directions with $[\hat{\theta}_i,\hat{L}_j]=\mr{i}\hbar \delta_{ij}$. In the absence of monitoring, the system is described by the Hamiltonian
\begin{align}
\mc{H}_s&=\sum_i \left(\frac{\hat{\bs{p}}_i^2}{2m}+\frac{\hbar^2 \hat{L}_i^2}{2I}\right)+U(\{\hat{\bs{r}}_i\}), \label{eq:Hs_ActiveRotor}
\end{align}
where $U(\{\hat{\bs{r}}_i\})$ can contain inter-particle many-body interactions and one-body external potentials.

As shown schematically in Fig.~\ref{fig:schematic}a, the particles are monitored by $M$ detectors, indexed by $R=1,\cdots,M$, arranged on a square lattice $\{\bs{R}\}$ with lattice spacing $r_p$. There are two types of detectors, henceforth denoted as momentum and dipole detectors, which respectively perform weak measurements of the following operators,
\begin{subequations} \label{eq:MeasOp_ActiveRotor}
\begin{align}
\hat{\bs{p}}_R&=\frac{1}{2}\sum_i \left[\hat{\bs{p}}_i f_p(\hat{\bs{r}}_i-\bs{R})+f_p(\hat{\bs{r}}_i-\bs{R})\hat{\bs{p}}_i\right], \label{eq:MeasOp_p}\\
\hat{\bs{d}}_R&=\sum_i \hat{\bs{d}}_i f_d(\hat{\bs{r}}_i-\bs{R}).\label{eq:MeasOp_d}
\end{align}
\end{subequations}
Here $f_p(r)$ and $f_d(r)$ are range functions of the detectors, chosen, for simplicity, as Gaussians $f_p(r)=\exp(-r^2/2r_p^2)$ and $f_d(r)=\exp(-r^2/2r_d^2)$, such that the total momentum and dipole moment of the particles within the distances $r_p$ and $r_d$ from the detectors are measured. Specifically, we consider the limit where the inter-particle separation $a\sim 1/\sqrt{\rho}\sim r_d\gg r_p$ for particle (areal) density $\rho=N/L^2$. Furthermore, the measurement outcomes are used to give feedback to the dipolar particles as discussed below.

We use a weak monitoring setup similar to those in Refs.\onlinecite{Ruidas2024,Das2025,Caves1987}.  In this setup, weak measurements on the system are performed by coupling it to detectors or meters, which are quantum degrees of freedom, and then performing projective measurements on the detectors. The measurements are performed around the discrete times $n\delta t$, where $\delta t$ is eventually taken to zero. Thus the state of the system evolves with the unitary evolution $e^{-\ci \mc{H}_s \delta t/\hbar}$ between two consecutive measurement steps, say at $(n-1)\delta t$ and $n\delta t$. Before each measurement, the detectors are freshly initialised and thus the quantum degrees of freedom of the detectors are denoted as canonically conjugate position and momentum $\{\hat{\bs{\xi}}_{\phi Rn},\hat{\bs{\pi}}_{\phi Rn}\}$ in 2D with $\phi=p,d$ referring to the momentum and dipole measurements. The detectors are prepared in Gaussian states $\langle \bs{\xi}_{\phi Rn}|\psi_{\phi Rn}\rangle= \psi_{\phi Rn}(\bs{\xi}_{\phi Rn})=(\pi \sigma_{\phi})^{-1/4}\exp(-\bs{\xi}_{\phi Rn}^2/2\sigma_{\phi})$ with width $\sigma_{\phi}$ at time $n\delta t^{-}$ before the measurements, and then instantly and sequentially coupled to the system through the time-dependent system-detector Hamiltonian,
\begin{align}
\mc{H}_{sd}(t)&=\sum_{Rn}\left[\delta(t-n\delta t)\hat{\bs{p}}_R\cdot \hat{\bs{\pi}}_{pRn} \right.\nonumber \\
&\left. +\delta(t-n\delta t-\epsilon)\hat{\bs{d}}_R\cdot \hat{\bs{\pi}}_{dRn}\right]  \label{eq:Hsd_ActiveRotor}
\end{align}
such that $n\delta t<n\delta t+\epsilon <n\delta t^{+}$. At time $t=n\delta t^{+}$ the position of the detectors are projectively measured to obtain the outcomes $\{\bs{\xi}_{\phi Rn}\}$. Immediately after the measurements, the following unitary feedback based on the measurement outcomes is applied to the system,
\begin{subequations} \label{eq:feedback_rotor}
\begin{align}
U_{pRn}&=e^{-\ci \gamma_{pr}\bs{\xi}_{pRn}\cdot \hat{\bs{r}}_R \delta t/\hbar}, \\
U_{dRn}&=e^{\ci \bs{\xi}_{dRn}\cdot(\gamma_{dd} \hat{\bs{d}}_R+\gamma_{dr} \hat{\bs{r}}_R) \delta t/\hbar}, 
\end{align}
\end{subequations}
where the momentum measurement outcomes $\bs{\xi}_{pRn}$ are fed back to the collective position operator $\hat{\bs{r}}_R=\sum_i (\hat{\bs{r}}_i-\bs{R}) f_p(\hat{\bs{r}}_i-\bs{R})$. This leads to the dissipation that damps the particle momenta for the feedback strength $\gamma_{pr}>0$, i.e., \emph{negative feedback}, in the semiclassical limit, as we will see below. The dipole outcomes $\bs{\xi}_{dRn}$ are fed back to both $\hat{\bs{d}}_R$ and $\hat{\bs{r}}_R$ with positive feedback strengths $\gamma_{dd}$ and $\gamma_{dr}$. The former leads to an alignment interaction among dipole moments $\hat{\bs{d}}_i$ of the particles within a distance $\sim r_d$ from each other, effectively mediated by the detectors due to quasi-local monitoring. The latter feedback of dipole measurements to $\hat{\bs{r}}_R$ effectively leads to a non-reciprocal coupling between motional and internal degrees of freedom, where the latter act on the former differently than the former react to the latter. This feedback induces \emph{active self propulsion} at the level of individual particle, and thus possible collective momenta alignment for many particles in a symmetry broken \emph{flocking} phase. As shown in Supplementary Sec.~\ref{sec:ActiveRotor_S}, the non-unitary evolution of the (un-normalised) density matrix of the system after $\mc{M}$ measurements at $t_f=\mc{M}\delta t$, starting from an initial density matrix $\rho_0$, can be obtained as 
\begin{subequations}\label{eq:ActiveRotor_DensityMatrix}
\begin{align}
 \rho(t_f,\{\xi\})&=\left(\prod_{n=1}^\mc{M}\mc{U}(\{\xi_n\})\right) \rho_0  \left( \prod_{n=1}^\mc{M}\mc{U}(\{\xi_n\})^\dagger\right), \label{eq:rho_TimeEvo}\\
 \mc{U}(\{\xi_n\})&=\left(\prod_{\phi=p,d;R} U_{\phi Rn} M_{\phi Rn}\right) e^{-\ci \mc{H}_s \delta t/\hbar},
\end{align}
where the Kraus operators for the measurements are given by,
\begin{align}
M_{\phi Rn}&=\frac{1}{(\pi \sigma_{\phi})^{1/4}}\exp{\left[-\frac{(\bs{\xi}_{\phi Rn}-\bs{\phi}_R)^2}{2\Delta_{\phi}}\delta t\right]}, \label{eq:Kraus_ActiveRotor}
\end{align}
with $\Delta_{\phi}=\sigma_{\phi}\delta t$.
\end{subequations}
Here $\{\xi\}=\{\xi_n\}=\{\bs{\xi}_{pRn},\bs{\xi}_{dRn}\}_{R=1,\cdots,M;n=1,\cdots,\mc{M}}$ denotes the entire quantum trajectory of the measurement outcomes from time $t=0$ to $t=t_f$. We consider the continuous weak monitoring limit \cite{Caves1987}, $\delta t\to 0,~\sigma_{\phi}\to\infty$ with $\Delta_{\phi}$ finite. To derive the semiclassical dynamics in this continuous weak monitoring limit, we describe the density matrix evolution of Eq.\eqref{eq:rho_TimeEvo} in the semiclassical limit $\hbar \to 0$ using a phase-space Schwinger--Keldysh (SK) path integral,
\begin{subequations}\label{eq:SK_ActiveRotor}
\begin{align}
&Z[t_f,\{\xi\}]=\mr{Tr}[\rho(t_f,\{\xi\})]\nonumber\\
&=\int\mc{D}[\bs{r},\bs{p},\theta,L]e^{\frac{\ci}{\hbar}S[\bs{r},\bs{p},\theta,L,\xi]}\langle \bs{r}_+(0)\theta_+(0)|\rho_0|\bs{r}_-(0)\theta_-(0)\rangle, \label{eq:SK_Z_1}
\end{align}
with the action
\begin{align}
S&=\int_0^{t_f}dt\sum_{s=\pm} s\left[ \sum_i \left(-\frac{\hbar^2 L_{is}^2}{2I}-\frac{\bs{p}_{is}^2}{2m}+\dot{\theta}_{is}L_{is}+\dot{\bs{r}}_{is}\cdot \bs{p}_{is}\right)\right. \nonumber \\
&-U(\{\bs{r}_{is}\}) \nonumber \\
&+\sum_R \{-\gamma_{pr} \bs{\xi}_{pR}\cdot \bs{r}_{Rs}+\bs{\xi}_{dR}\cdot (\gamma_{dd}\bs{d}_{Rs}+\gamma_{dr}\bs{r}_{Rs}) \nonumber \\
&\left.+\ci s\hbar \left(\frac{(\bs{\xi}_{pR}-\bs{p}_{Rs})^2}{2\Delta_p}+\frac{(\bs{\xi}_{dR}-\bs{d}_{Rs})^2}{2\Delta_d}\right)\}\right],\label{eq:SK_Action_1}
\end{align}
\end{subequations}
along the forward ($s=+$) and backward ($s=-$) branches. The path integral above neglects the bosonic statistics of the particles. In the subsequent derivations, we also keep the initial density matrix element in Eq.\eqref{eq:SK_Z_1} implicit, where $|\bs{r}_s(0)\theta_s(0)\rangle=|\{\bs{r}_{is}(0),\theta_{is}(0)\}\rangle$. This provides the initial conditions for the semiclassical equations as discussed later. To take the semiclassical limit, we make the Keldysh rotations $\phi_{is}=\phi_i+s \phi_{iq}$ ($\phi_i=\bs{r}_i,\bs{p}_i,\theta_i,L_i$) and write the generating function $Z$ and the action $S$ of Eqs.\eqref{eq:SK_ActiveRotor} in terms of the classical and quantum components $\phi_{ic}\equiv \phi_i$ and $\phi_{iq}$. Further, we make the transformation $\phi_{iq}/\hbar\to\phi_{iq}$ and expand the action in powers of $\hbar$. To this end, the collective variables can be expanded as
\begin{subequations}\label{eq:Collective_phi}
\begin{align}
\bs{\phi}_{Rs}&\simeq \bs{\phi}_R+s\hbar \bs{\phi}_{Rq}+\mc{O}(\hbar^2),\\
\bs{\phi}_R&=\sum_i \bs{\phi}_i f_{\phi}(\bs{r}_i-\bs{R}) \\
\bs{\phi}_{Rq}&=\sum_i \left(f_{\phi}(\bs{r}_i-\bs{R}) \bs{\phi}_{iq}+\bs{\phi}_i \bs{r}_{iq}\cdot \partial_{\bs{r}_i}f_{\phi}(\bs{r}_i-\bs{R})\right)
\end{align}
($\phi=r,p,d$) with $f_r(r)=f_p(r)$. Subsequently, to take a non-trivial semiclassical limit \cite{Ruidas2024,Das2025}, we take $I/\hbar^2\to I$ and $\Delta_{\phi}/\hbar^2\to \Delta_{\phi}$ finite in the $\hbar \to 0$ limit. As a result, 
\begin{align}
\sum_s \frac{(\bs{\xi}_{\phi R}-\bs{\phi}_{Rs})^2}{2\Delta_{\phi}}\simeq \frac{(\bs{\xi}_{\phi R}-\bs{\phi}_{R})^2}{\Delta_\phi \hbar^2}+\frac{1}{\Delta_{\phi}}\bs{\phi}_{Rq}^2+\mc{O}(\hbar).
\end{align}
\end{subequations}
The above implies that one can neglect the fluctuations $|(\bs{\xi}_{\phi R}-\bs{\phi}_R)|\sim \mc{O}(\hbar)$ and the quantum trajectory can be approximated by the time evolution of the corresponding classical components of the measured observable, i.e., $\{\bs{\xi}_{\phi R}(t)\}\approx \{\bs{\phi}_{R}(t)\}$, in the semiclassical limit \cite{Ruidas2024,Purnendu}. Thus, the first term above vanishes and we introduce the Hubbard--Stratonovich transformations
\begin{align}
e^{-(1/\Delta_{\phi})\sum_R \int dt \bs{\phi}_{Rq}^2}\propto \int \mc{D}\bs{\eta}_{\phi}e^{\int dt \sum_R [-\Delta_{\phi}\bs{\eta}_{\phi R}^2+2\ci \bs{\eta}_{\phi R}\cdot \bs{\phi}_{Rq}]} \label{eq:HS_Noise}
\end{align}
As a result, from Eqs.\eqref{eq:SK_ActiveRotor}, we get
\begin{subequations}
\begin{align}
Z\propto &\int \mc{D}[\bs{r},\bs{p},\theta,L,\bs{\eta}_{pR},\bs{\eta}_{dR}]e^{-\int dt\sum_{\phi,R}\Delta_{\phi}\bs{\eta}_{\phi R}^2}\nonumber \\
&\times e^{\ci S[\bs{r},\bs{p},\theta,L,\bs{\eta}_{pR},\bs{\eta}_{dR}]/\hbar} \label{eq:SK_Z_2}
\end{align}
where
\begin{align}
\frac{S}{\hbar}&\approx\int_0^{t_f}dt \left[ \sum_i \left(-\frac{1}{I}L_iL_{iq}-\frac{1}{m}\bs{p}_i\cdot \bs{p}_{iq}+\dot{\theta}_iL_{iq}-\dot{L}_i \theta_{iq}\right.\right. \nonumber \\
&\left. +\dot{\bs{r}}_i\cdot \bs{p}_{iq}-\dot{\bs{p}}_i\cdot \bs{r}_{iq}-\partial_{\bs{r}_i}U\cdot \bs{r}_{iq}\right)+\sum_R \left(-\gamma_{pr}\bs{p}_i.\bs{r}_{iq}\right.\nonumber \\
&+\gamma_{dr}\sum_j\kappa_{ij}\bs{d}_j\cdot \bs{r}_{iq}+\gamma_{dd}\sum_j\ell_{ij}\sin(\theta_j-\theta_i)\theta_{iq} \nonumber \\
&-\frac{\gamma_{dd}}{2r_d^2}\sum_{ij}\ell_{ij}\cos(\theta_j-\theta_i) \bs{r}_{ij}\cdot\bs{r}_{iq} \nonumber \\
&\left.-\bs{\eta}_{i}\cdot \bs{p}_{iq}+p_i\bs{\zeta}_i\cdot \bs{r}_{iq}+\varphi_i \theta_{iq}+\bs{\chi}_i\cdot \bs{r}_{iq}\right)\label{eq:SK_Action_2}
\end{align}
\end{subequations}
To derive the above, we have approximated $\sum_R f_p(\bs{r}_j-\bs{R})f_p(\bs{r}_i-\bs{R})\approx \delta_{ij}$, $\sum_R f_p(\bs{r}_j-\bs{R})f_d(\bs{r}_i-\bs{R})\approx \kappa_{ij}$ and $\sum_R f_d(\bs{r}_j-\bs{R})f_d(\bs{r}_i-\bs{R})\approx \ell_{ij}$ in the limit $r_p\ll r_d\sim a$ (inter-particle separation), where $\ell_{ij}=\ell(r_{ij})\sim \exp{[-r_{ij}^2/(4r_d^2)]}$, and $\kappa_{ij}=\kappa(r_{ij})\sim \exp{[-r_{ij}^2/(2(r_d^2+r_p^2))]}$ ($\bs{r}_{ij}=\bs{r}_i-\bs{r}_j$) (see Supplementary Sec.\ref{sec:ActiveRotor_S}). In the above action,
\begin{subequations}
\begin{align}
\bs{\eta}_i&=-\sum_R f_p(\bs{r}_i-\bs{R})\bs{\eta}_{pR}, \\
\bs{\zeta}_i&=\sum_R \partial_{\bs{r}_i}f_p(\bs{r}_i-\bs{R})(\hat{\bs{p}}_i\cdot \bs{\eta}_{pR}), \\
\varphi_i&=\sum_R f_d(\bs{r}_i-\bs{R})(-\sin\theta_i \eta^x_{dR}+\cos\theta_i \eta_{dR}^y), \\
\bs{\chi}_i&=\sum_R \partial_{\bs{r}_i}f_d(\bs{r}_i-\bs{R})(\bs{d}_i\cdot \bs{\eta}_{dR}),
\end{align}
\end{subequations}
are multiplicative, and, in principle, spatially correlated, Gaussian noises  constructed out of the Gaussian white noises $\bs{\eta}_{\phi R}$ in Eq.\eqref{eq:SK_Z_2}. The above noises have zero mean. In the limit $r_d,a\gg r_p$, $\bs{\eta}_i$ and $\bs{\zeta}_i$, both of which originates from the momentum measurements, can be approximated as spatially uncorrelated, and uncorrelated with each other ($\langle \eta_i^\alpha(t)\zeta_j^\beta(t')\rangle \approx 0$) ($\alpha,\beta=x,y$), such that
\begin{subequations}
\begin{align}
\langle \eta_i^\alpha(t)\eta_j^\beta(t')\rangle&\approx 2D\delta_{ij}\delta_{\alpha\beta}\delta(t-t'), \label{eq:Noise_eta}\\
\langle \zeta_i^\alpha(t)\zeta_j^\beta(t')\rangle&\approx 2b D \delta_{ij}\delta_{\alpha\beta}\delta(t-t'),\label{eq:Noise_zeta}
\end{align}
\end{subequations}
where $D=\pi/(4\Delta_p)$ and $b=1/(2r_p^2)$ (Supplementary Sec.~\ref{sec:ActiveRotor_S}). $D$ is the short-time diffusion constant of the particles as we discuss later.
 The noises $\varphi_i$ and $\bs{\chi}_i$, that arise from longer-range dipole measurements, are spatially correlated and correlated with each other. However, for our numerical computations, discussed later, we approximated them as uncorrelated with 
 \begin{subequations}
\begin{align}
\langle \varphi_i(t)\varphi_j(t')\rangle &\approx 2\mu^2D_r\delta_{ij} \delta(t-t'), \label{eq:Noise_varphi}\\
\langle \chi_i^\alpha(t)\chi_j^\beta(t')\rangle &\approx 2 c \mu^2 D_r\delta_{ij}\delta_{\alpha\beta}\delta(t-t'), \label{eq:Noise_chi}
\end{align}
 \end{subequations}
and $\langle \varphi_i(t)\chi^\beta_j(t')\rangle \approx 0$, for simplicity. Here, $\mu^2D_r=\pi/(4\Delta_d)$ and $c=1/(2r_d^2)$. $D_r$ is the rotational diffusion constant of the angular variables as we see below.

Since only terms linear in quantum components appear in the action of Eq.\eqref{eq:SK_Action_2}, we can integrate out $L_{iq},\theta_{iq},\bs{r}_{iq},\bs{p}_{iq}$ in the generating function of Eq.\eqref{eq:SK_Z_2} to obtain delta function constraints on the classical components ($L_i,\theta_i,\bs{r}_i,\bs{p}_i$) and noises ($\bs{\eta}_i,\bs{\zeta}_i,\varphi_i,\bs{\chi}_i$). These lead to the semiclassical equations of motion. Here we discuss a simplified version by keeping the most important terms in comparison with well-known active-system dynamics model, such as single-particle active Brownian motion and many-particle Vicsek model \cite{Romanczuk2012,Bechinger2016,Vicsek1995,Chate2020}, namely
\begin{subequations} \label{eq:ActiveRotor}
\begin{align}
\dot{\bs{r}}_i&=\bs{p}_i+\bs{\eta}_i, \label{eq:r_rotors}\\
\dot{\bs{p}}_i+\gamma\bs{p}_i&\simeq-\partial_{\bs{r}_i}U+\kappa \bs{d}_i+\bs{\chi}_i+p_i\bs{\zeta}_i, \label{eq:p_rorors}\\
I\ddot{\theta}_i+\mu \dot{\theta}_i&\simeq \lambda \sum_{j;r_{ij}\leq r_d}\sin(\theta_j-\theta_i)+\varphi_i,\label{eq:angle_rotors}
\end{align}
\end{subequations}
with mass $m=1$.
In the above, we have defined $\gamma\equiv \gamma_{pr}$, $\kappa=\gamma_{dr}\kappa(0)(r_p^2/r_d^2)$, and approximated Gaussian range [$\ell(r_{ij})\sim e^{-r_{ij}^2/4r_d^2}$] in the angular alignment interaction between particles [Eq.\eqref{eq:SK_Action_2}], $\gamma_{dd}\sum_j \ell(r_{ij})\sin(\theta_j-\theta_i)$, by $\lambda\sum_{j;r_{ij}\leq r_d}\sin(\theta_j-\theta_i)$, where the particles interact when they come within a distance $r_d$ from each other. Here we have redefined the original dipole detector range $r_d$ and strength of the interaction (feedback) $\gamma_{dd}$ in terms of the effective parameters $r_d$ and $\lambda$, for notational convenience. We have also added a phenomenological damping term, $\mu\dot{\theta}_i$, for the angular variable in Eq.\eqref{eq:angle_rotors}. This term does not appear in the measurement model discussed here. However, it can be generated by introducing an additional thermal bath or a measurement bath with auxiliary degrees of freedom, as shown in Supplementary Sec.\ref{sec:Bath_S}. There are some additional noise terms due to the bath that we omit here.

The semiclassical equations for the monitored dipole particles are our main results, which describe dynamics of active rotor particles akin to the Vicsek model \cite{Vicsek1995,Gregoire2004,Chate2020}. The alignment interaction in Eq.\eqref{eq:angle_rotors} is of Kuramoto type \cite{Acebron2005}, where the set of particles interacting with each other is dynamically updated due to the motion of the particles, as in the Vicsek model \cite{Vicsek1995}. On average, the mean interparticle separation $a$ needs to be comparable or smaller than the range $r_d$ for this interaction to be operative. Due to designed feedback [Eq.\eqref{eq:feedback_rotor}], there is a non-reciprocal effect of the dipole moment $\bs{d}_i$ on the particle motion inducing an active velocity or \emph{self-propulsion} of constant magnitude through the $\kappa \bs{d}_i$ term in Eq.\eqref{eq:p_rorors}, again similar to the Vicsek model. In fact, in the low-density limit $a\gg r_d$, one can neglect the alignment interaction term in Eq.\eqref{eq:angle_rotors}, and Eqs.\eqref{eq:ActiveRotor} reduce to that of independent active-Brownian particles \cite{Romanczuk2012,Bechinger2016} for inter-particle interaction $U=0$. For example, in this limit, neglecting also the inertial term in Eq.\eqref{eq:angle_rotors}, we get
\begin{subequations} \label{eq:ActiveBrownian}
\begin{align}
\dot{\bs{r}}_i&=\bs{p}_i+\bs{\eta}_i, \label{eq:r_rotor}\\
\dot{\bs{p}}_i+\gamma\bs{p}_i&=\kappa \bs{d}_i+\bs{\chi}_i+p_i\bs{\zeta}_i, \label{eq:p_roror}\\
\mu \dot{\theta}_i&\simeq \varphi_i,\label{eq:angle_rotor}
\end{align}
which describes dynamics of active Brownian particles.
\end{subequations}

However, as already discussed, the noise terms generated from the microscopic model of monitored particles are more complicated than in the usual active Brownian motion and/or Vicsek-type models \cite{Romanczuk2012,Vicsek1995,Chate2020}. In particular, the multiplicative noise term $p_i\bs{\zeta}_i$ in Eq.\eqref{eq:p_roror}, in the absence of other terms on the right hand side of the equation, leads to geometric or exponential Brownian motion \cite{Gardiner2009}, well known in the context of Black--Scholes model for stock prices in finance \cite{BlackScholes1973}. It is remarkable that such multiplicative noise also emerges in the semiclassical dynamics of monitored systems. In fact, as we demonstrate later for another simpler model (Sec.~\ref{sec:VelocityAlignment}) with only momentum measurements, such geometric Brownian noise generically arises semiclassically whenever quasi-local collective operators of the type of Eqs.\eqref{eq:MeasOp_ActiveRotor} are measured repeatedly with finite-range detectors. In this work, we only treat the multiplicative noise in the It\^o sense \cite{Gardiner2009}.

The single-particle stochastic Eqs.\eqref{eq:ActiveBrownian} are exactly solvable in the absence of the multiplicative noise term in Eq.\eqref{eq:p_roror}. The multiplicative noise term is non-linear due to $p_i=|\bs{p}_i|$. However, as shown in Supplementary Sec.~\ref{sec:SingleRotor_S}, closed form expressions for various moments of particle momentum, such as $\langle \bs{p}_i(t)\rangle$, $\langle p_i^2(t)\rangle$, also its correlation function $\langle \bs{p}_i(t)\cdot \bs{p}_i(t')\rangle$, the dipole-momentum alignment $\langle \bs{p}_i(t)\cdot \bs{d}_i(t)\rangle$, and mean-square displacement (MSD) $\langle \Delta \bs{r}_i^2(t)\rangle=\langle (\bs{r}_i(t)-\bs{r}_i(0))^2\rangle$ of the position, etc., can be obtained even in the presence of the multiplicative noise. Here $\langle\cdots \rangle$ denotes averaging over noise realisations and/or initial position and momentum. The MSD exhibits crossovers from a short-time diffusive to intermediate-time ballistic to an eventual diffusive behaviour at long times, in agreement with simulations (Supplementary Fig.~\ref{fig:S_SingleRotor}a). The effective diffusion constant $D_{\rm eff}$ can also be estimated analytically. At short times, $D_{\rm eff}\simeq D$, i.e., directly determined by the noise strength of Eq.\eqref{eq:Noise_eta}. At long times, $D_{\rm eff}$ gets enhanced by strengths of \emph{active} velocity $\kappa$ and active noise $\propto D_r$ [see Supplementary Eq.~\eqref{eq:S_Deff}], as usual for active Brownian particle \cite{Romanczuk2012}. In our case, the long-time $D_{\rm eff}$ is also affected by the strengths of noise $\bs{\chi}_i$ and $\bs{\zeta}_i$ [Eqs.\eqref{eq:Noise_chi},\eqref{eq:Noise_zeta}]. The steady-state value of the $n$-th moment $\langle p_i^n\rangle$ is finite for $n<\gamma/D_\zeta=\gamma/bD$ and diverges otherwise, i.e., when the multiplicative noise strength $2bD$ [Eq.\eqref{eq:Noise_zeta}] becomes large, e.g., for $n=2$ when $\gamma\le2D_\zeta$, due to power-law tails of the momentum distribution (Supplementary Sec.~\ref{sec:SteadyState_S} and Fig.~\ref{fig:S_SingleRotor}b,c).  

\begin{figure*}[t]
\centering
\includegraphics[width=\textwidth]{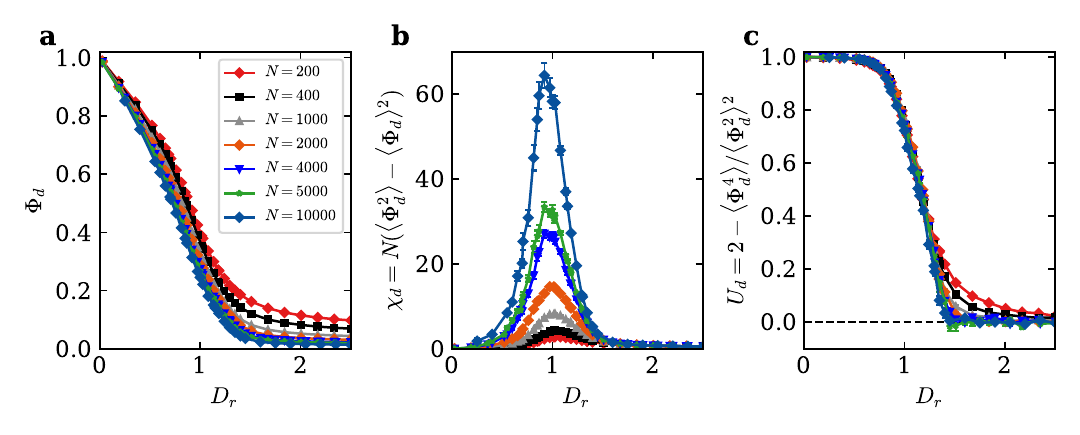}
\caption{{\bf Flocking of monitored dipolar particles.} (a) Dipole (Vicsek) order parameter $\Phi_d=|(1/N)\sum_i\bs{d}_i|$, (b) its susceptibility $\chi_d=N(\langle\Phi_d^2\rangle-\langle\Phi_d\rangle^2)$ and (c) its Binder cumulant $U_d=2-\langle\Phi_d^4\rangle/\langle\Phi_d^2\rangle^2$ as a function of the rotational noise strength $D_r$, from simulations of Eqs.~\eqref{eq:ActiveRotor} (without the inertial term) for $N=200$--$10^4$ particles at density $\rho=1$. Parameters: $\gamma=\kappa=\lambda=\mu=1$, $r_d=1$, $D=0.15$, $D_\zeta=0.3$ and $D_\chi=D_r/2$; time step $h=0.05$, total simulation time $t_f=1000$, observables computed over $t\in[t_f/2,t_f]$ and over $100$--$500$ independent realisations per point. Error bars (jackknife over realisations) are shown in (b) and (c); those in (a) are smaller than the symbols. The dashed line in (c) marks $U_d=0$.}
\label{fig:DipoleOrder}
\end{figure*}

We also numerically simulate the many-particle dynamics of Eqs.\eqref{eq:ActiveRotor}, neglecting the inertial term in Eq.\eqref{eq:angle_rotors}. The numerical scheme, its accuracy checks and the simulation parameters are given in Supplementary Sec.~\ref{sec:Numerics_S} and Tables~\ref{tab:S_conv_rotor}--\ref{tab:S_params}. In Fig.~\ref{fig:DipoleOrder}, we show the dipole (Vicsek) order parameter $\Phi_d=|(1/N)\sum_i \bs{d}_i|$, its susceptibility $\chi_d=N(\langle\Phi_d^2\rangle-\langle\Phi_d\rangle^2)$ and its Binder cumulant $U_d=2-\langle \Phi_d^4\rangle/\langle \Phi_d^2\rangle^2$ (see Supplementary Sec.~\ref{sec:Observables_S} for the definitions, reference values and error estimates) as a function of the rotational noise strength $D_r$ [Eq.\eqref{eq:Noise_varphi}], for $N=200$--$10^4$ particles at fixed density $\rho=1$ (box sizes $L=\sqrt{N/\rho}\approx14$--$100$), run for a total time $t_f=1000$, with observables computed over $t\in[t_f/2,t_f]$ and averaged over $\mc{N}_{tr}=100$--$500$ stochastic trajectories. Here we have chosen $m=1$, $\gamma=\kappa=\lambda=1$, $\mu=1$, $r_d=1$, the translational noise $D=0.15$ and the multiplicative noise $D_\zeta=bD=0.3$ (i.e., $r_p=0.5$) [Eqs.\eqref{eq:Noise_eta},\eqref{eq:Noise_zeta}], while the additive momentum noise, which originates from the same dipole measurements as the rotational noise, varies with it as $D_\chi=c\mu^2D_r=D_r/2$ [Eq.\eqref{eq:Noise_chi}]. For small noise, the dipoles are aligned, $\Phi_d\to1$ and $U_d\to1$, and the particles form a flock. For large noise, $U_d$ approaches zero and $\Phi_d$ decreases as $N^{-1/2}$, as expected for a disordered phase; its value, about $1.5$ times that of uncorrelated orientations, $\sqrt{\pi/(4N)}$, reflects short-range alignment. In between, the susceptibility develops a pronounced maximum, whose height grows from $\chi_d\approx3$ for $N=200$ to $\chi_d\approx64$ for $N=10^4$ (roughly as $L^{1.9}$ for the largest sizes; see Supplementary Sec.~\ref{sec:FSS_S} and Fig.~\ref{fig:S_FSS} for finite-size scaling), while its position shifts from $D_r\approx1.08$ to $D_r\approx0.92$. The Binder cumulants for different $N$ nearly coincide in the ordered regime, drop sharply around $D_r\approx1.1$--$1.3$, and reach zero at $D_r\approx1.45$--$1.5$ for the largest systems, without a negative minimum within the statistical errors. These results clearly demonstrate the presence of an ordered flocking phase for small noise and a disordered phase for large noise, as in the original Vicsek model \cite{Vicsek1995,Chate2020}, despite the unconventional multiplicative noise. In Vicsek-type models, the coupling between density and order makes the flocking transition discontinuous in sufficiently large systems, which shows up as a negative minimum of the Binder cumulant and travelling bands \cite{Gregoire2004,Chate2020}. Such signatures are not resolved at the system sizes accessible here, although the particles show giant number fluctuations and enhanced local clustering in the ordered phase (Supplementary Secs.~\ref{sec:NumberFluct_S} and \ref{sec:Neighbours_S}, Figs.~\ref{fig:S_NumberFluct} and \ref{fig:S_Neighbours}), and determining the nature of the transition in our model requires larger systems. The order parameter of the momentum directions, $\Phi_p=|(1/N)\sum_i \hat{\bs{p}}_i|$, behaves similarly, with susceptibility maxima at the same values of $D_r$ (Supplementary Fig.~\ref{fig:S_MomentumOrder}). Simulations without the noises from the momentum measurements ($D=D_\zeta=0$) show the transition at a similar noise strength, $D_r\approx0.95$--$1.0$, but with a different finite-size behaviour of the Binder cumulant in the ordered phase and much stronger clustering (Supplementary Secs.~\ref{sec:NoMomNoise_S}, \ref{sec:NumberFluct_S} and \ref{sec:Neighbours_S}, Figs.~\ref{fig:S_DipoleOrder_Dzeta0}, \ref{fig:S_MomentumOrder_Dzeta0} and \ref{fig:S_NumberFluct_Dzeta0}).

To summarise this section, we show that, remarkably, the well-known models of active system dynamics, widely used for living matter, biological systems and driven-dissipative classical systems with macroscopic degrees of freedom, can be derived microscopically as a semiclassical limit of quantum systems with only the basic ingredients of quantum mechanics, namely unitary dynamics interspersed with measurements and feedback. In particular, quasilocal monitoring through finite-range operators and engineered feedback coupling motional and internal degrees of freedom in a non-reciprocal manner can lead to monitoring mediated active \emph{self propulsion} and flocking. 

It is an outstanding question whether these active phenomena survive beyond the semiclassical limit, in the fully quantum regime. In principle, the density-matrix evolution of Eq.\eqref{eq:ActiveRotor_DensityMatrix} can be unravelled into a stochastic Schr\"{o}dinger equation or quantum-state diffusion dynamics for quantum trajectories, e.g., in a related bosonic lattice model, which could be simulated in the quantum limit. However, the monitored dynamics of Eq.\eqref{eq:ActiveRotor_DensityMatrix} leads to non-Gaussian evolution even for non-interacting particles, and, thus, can not be simulated for sufficiently large systems even in 1D, let alone 2D, for dipolar particles with large internal Hilbert space. In the next two sections (Secs.~\ref{sec:NonReciprocal_Rotor} and \ref{sec:VelocityAlignment}), we discuss two related, albeit simpler, models with a smaller number of degrees of freedom, which, respectively, capture the two basic aspects of active systems, namely non-reciprocal interactions, and velocity alignment interactions in systems with homogeneous drive and dissipation at the level of individual degrees of freedom.

\section{Non-reciprocal interactions from monitored quantum rotors} \label{sec:NonReciprocal_Rotor}
We now discuss a simpler model of quantum planar rotors $\hat{\bs{d}}_i=(\cos\hat{\theta}_i,\sin\hat{\theta}_i)$ on a lattice to demonstrate how weak measurements and engineered feedback can be used to obtain dynamics of active rotors governed by non-reciprocal interactions (see Supplementary Sec.\ref{sec:NonReciprocalRotor_S} for details). In the absence of monitoring the rotors, placed on a lattice in some general dimension with sites $\bs{r}_i$ ($i=1,\cdots,N$), are described by the Hamiltonian,
\begin{align}
\mc{H}_s&=\sum_i \frac{\hbar^2 \hat{L}_i^2}{2I}.
\end{align}
We could also add a generic potential energy term $U(\{\hat{\theta}_i\})$, e.g., nearest-neighbour interactions $U(\{\hat{\theta}_i\})=J\sum_{\langle ij\rangle} \cos(\hat{\theta}_i-\hat{\theta}_j)$, for the rotors. But we omit such terms to simplify the presentation. Similar to the monitoring protocol in the model in Sec.\ref{sec:ActiveRotor}, the dipole moments $\hat{\bs{d}}_i$ for all $i$ are weakly measured at times $t_n^+=n\delta t^+$ using quantum detectors with position and momentum $(\hat{\bs{\xi}}_{in},\hat{\bs{\pi}}_{in})$, where detectors are initialised at time $n\delta t^{-}$ in Gaussian state $\psi_{in}(\bs{\xi}_{in})=(\pi \sigma)^{-1/4}\exp{(-\bs{\xi}_{in}^2/2\sigma)}$ with width $\sigma$ and coupled with the system at $n\delta t$ via,
\begin{align}
 \mc{H}_{sd}&=\sum_{in}\delta(t-n\delta t)\hat{\bs{d}}_i\cdot \hat{\bs{\pi}}_{in}. 
\end{align}
The positions of the detectors are projectively measured at $n\delta t^{+}$ to obtain outcomes $\{\bs{\xi}_{in}\}$. Now, to engineer non-reciprocal interactions, we apply the following unitary feedback using the measurement outcomes,
\begin{align}
U_{in}&=e^{\ci \sum_j \gamma_{ij}(\bs{\xi }_{in})\bs{\xi}_{jn}\cdot\hat{\bs{d}}_i \delta t/\hbar}. \label{eq:Feedback_NonReciprocal}
\end{align}
The signs of the feedback strengths $\gamma_{ij}$ can be positive or negative, and can be restricted to nearest-neighbour rotors $\langle ij\rangle$ on the lattice. Most importantly, we can choose the feedback to be non-reciprocal, i.e., $\gamma_{ij}\neq \gamma_{ji}$. In fact, the feedback could be non-linear in the measurement outcomes. For example, $\gamma_{ij}=\gamma_s+\gamma_a (\bs{\xi}_{in}\cdot \hat{\bs{r}}_{ij})$ for nearest-neighbour sites $\langle ij\rangle$, such that the feedback strength depends on the outcome at $i$, and, as a result, acts non-reciprocally between $i$ and $j$ depending on their mutual orientation \cite{Dadhichi2020} (here $\hat{\bs{r}}_{ij}$ denotes unit vector along $\bs{r}_{ij}=\bs{r}_i-\bs{r}_j$, not an operator). One can also engineer a vision-cone interaction through the feedback \cite{Barberis2016,Loos2023}. A density matrix evolution similar to Eqs.\eqref{eq:ActiveRotor_DensityMatrix} can be written down with Kraus operators $M_{in}=(\pi \sigma)^{-1/4} \exp{[-(\bs{\xi}_{in}-\bs{d}_i)^2\delta t/2\Delta]}$ with $\Delta=\sigma \delta t$. Again taking the continuous weak measurement limit $\sigma\to \infty,~\delta t\to 0$ with finite $\Delta$, we obtain a SK path integral for the density-matrix evolution for a quantum trajectory $\{\bs{\xi}_i(t)\}$. Subsequently, doing a Keldysh rotation into classical and quantum components, $\phi_{is}=\phi_i+s\phi_{iq}$ ($\phi_{is}=\theta_{is},L_{is}$, $s=\pm $), scaling the quantum components $\phi_{iq}/\hbar\to \phi_{iq}$, and $I/\hbar^2\to I,~\Delta/\hbar^2\to\Delta$ in the semiclassical limit $\hbar \to 0$, and introducing a Hubbard--Stratonovich Gaussian noise variable $\bs{\eta}_i$ conjugate to $\bs{d}_{iq}$ as in Eq.\eqref{eq:HS_Noise}, we eventually get a semiclassical SK generating function,
\begin{subequations}
\begin{align}
 Z&\propto \int \mc{D}[\theta,L,\bs{\eta}]e^{-\Delta\sum_i \int dt \bs{\eta}_i^2} e^{\ci S[\theta,L,\bs{\eta}]/\hbar} \label{eq:Z_NonReciprocal}
 \end{align}
 with the action,
 \begin{align}
 \frac{S}{\hbar}&\simeq2\int dt \sum_i \left[ -\frac{1}{I}L_i L_{iq}+\dot{\theta}_iL_{iq}-\dot{L}_i \theta_{iq}\right.\nonumber \\
 &\left.+\sum_{j}\gamma_{ij}(\theta_i)\sin(\theta_j-\theta_i)\theta_{iq}+\varphi_i \theta_{iq}\right]. \label{eq:S_NonReciprocal}
\end{align}
The quantum trajectory again is pinned to the classical trajectory, $\{\bs{\xi}_i(t)\}\simeq \{\bs{d}_i(t)\}=\{(\cos\theta_i(t),\sin\theta_i(t))\}$, in this semiclassical limit. In the above, $\varphi_i=(-\sin\theta_i \eta_i^x+\cos\theta_i \eta_i^y)$ is a stochastic noise with zero mean and
\begin{align}
\langle \varphi_i(t)\varphi_j(t')\rangle =\frac{1}{2\Delta}\delta_{ij}\delta(t-t'). \label{eq:Noise_NonReciprocal}
\end{align}
\end{subequations}
Integrating out the quantum components $L_{iq}$ and $\theta_{iq}$ from Eq.\eqref{eq:Z_NonReciprocal}, we obtain the classical equation of motion,
\begin{align}
I\ddot{\theta}_i+\mu\dot{\theta}_i=\sum_j \gamma_{ij}(\theta_i)\sin(\theta_j-\theta_i)+\varphi_i. \label{eq:NonReciprocal_XY}
\end{align}
In the above, we have again added a phenomenological damping term $\mu\dot{\theta}_i$, which can be introduced by adding an additional bath (see Supplementary Sec.\ref{sec:Bath_S}). For $\gamma_{ij}(\theta_i)\neq \gamma_{ji}(\theta_j)$, we get the non-reciprocal rotor or XY model dynamics.

Here for simplicity we have considered the rotors localised on the lattice. However, the non-reciprocal feedback similar to that in Eq.\eqref{eq:Feedback_NonReciprocal} can be also applied for the continuum model of dipolar particles in Sec.\ref{sec:ActiveRotor}, e.g., replacing the second feedback operator in Eq.\eqref{eq:feedback_rotor} with,
\begin{subequations} \label{eq:feedback_rotor_NR}
\begin{align}
U_{dRn}&=e^{\ci \sum_{R'}\gamma_{RR'}(\bs{\xi}_{dRn}) \bs{\xi}_{dR'n}\cdot \hat{\bs{d}}_R \delta t/\hbar}\cdots
\end{align}
\end{subequations}
Now, the feedback $\gamma_{RR'}(\bs{\xi}_{dRn})$ of dipole measurements outcome $\bs{\xi}_{dR'n}$ to the collective dipole operator $\hat{\bs{d}}_R$ [Eq.\eqref{eq:MeasOp_ActiveRotor}] is non-linear and can be non-reciprocal $\gamma_{RR'}(\bs{\xi}_{dRn})\neq \gamma_{R'R}(\bs{\xi}_{dR'n})$, e.g., for nearest neighbour detectors $\langle RR'\rangle$, $\gamma_{RR'}(\bs{\xi}_{dRn})=\gamma_s+\gamma_a (\bs{\xi}_{dRn}\cdot \hat{\bs{r}}_{RR'})$ ($\bs{r}_{RR'}=\bs{r}_R-\bs{r}_{R'}$).
At the minimal level, this would replace $\lambda \sum_{j;r_{ij}\leq r_d}\sin(\theta_j-\theta_i)\to \sum_{j;r_{ij}\leq r_d} \lambda_{ij}(\theta_i)\sin(\theta_j-\theta_i)$ in Eq.\eqref{eq:angle_rotors}. Thus, non-reciprocal interactions, e.g., purely anti-symmetric \cite{Dadhichi2020}, or vision-cone type interactions \cite{Barberis2016,Loos2023} can be engineered in the Vicsek-type model in Eqs.\eqref{eq:ActiveRotor}. The phase diagram of similar models, namely non-reciprocal Vicsek-type model, and non-reciprocal spin models like that in Eq.\eqref{eq:NonReciprocal_XY}, have been widely studied and discussed in the context of active classical systems \cite{Fruchart2021,Dadhichi2020,Loos2023,Barberis2016,Saha2020,You2020}. These models can give rise to ordered chiral phases at the mean-field level or associated novel disordered phases in low dimensions $d\leq 2$ in the presence of noise.

\section{Velocity alignment and flocking from momentum monitoring}\label{sec:VelocityAlignment}

\begin{figure*}[t]
\centering
\includegraphics[width=\textwidth]{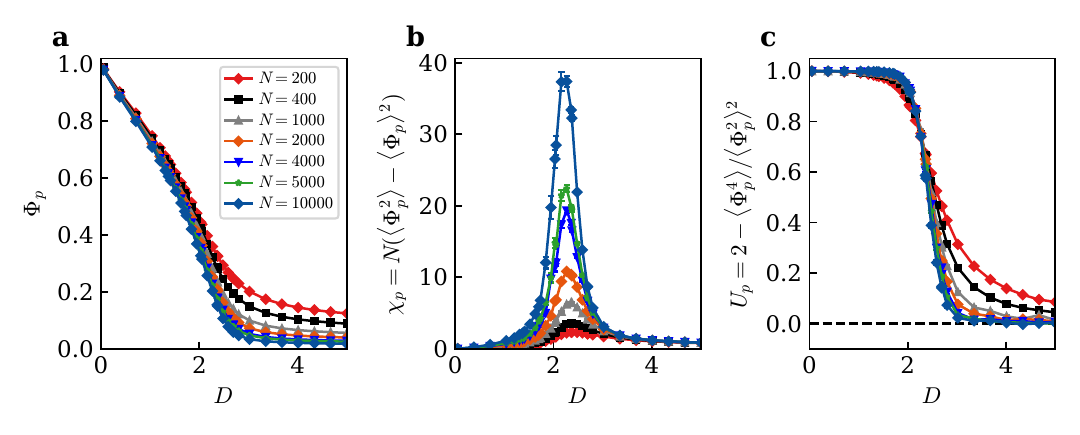}
\caption{{\bf Flocking of monitored particles with velocity alignment.} (a) Order parameter of the momentum directions $\Phi_p=|(1/N)\sum_i\hat{\bs{p}}_i|$, (b) its susceptibility $\chi_p=N(\langle\Phi_p^2\rangle-\langle\Phi_p\rangle^2)$ and (c) its Binder cumulant $U_p=2-\langle\Phi_p^4\rangle/\langle\Phi_p^2\rangle^2$ as a function of the noise strength $D$, from simulations of Eqs.~\eqref{eq:r_particle},\eqref{eq:p_particles} with $U=0$ for $N=200$--$10^4$ particles at density $\rho=1$ (box sizes $L=\sqrt{N/\rho}\approx14$--$100$). Parameters: $\gamma=u=\lambda=1/2$, $r_p=1$ and multiplicative noise $D_\zeta=D/2$ [Eqs.~\eqref{eq:Noise_eta},\eqref{eq:Noise_zeta}]; splitting scheme with time step $h=0.05$ (Supplementary Sec.~\ref{sec:NumericsLandau_S}), total simulation time $t_f=1000$, observables computed over $t\in[t_f/2,t_f]$ and over $300$--$600$ independent realisations per point. Error bars (jackknife over realisations) are shown in (b) and (c). The dashed line in (c) marks $U_p=0$.}
\label{fig:LandauOrder}
\end{figure*}

We now consider a simplified continuum 2D model related to the model of Sec.\ref{sec:ActiveRotor}, where the particles with positions and momenta $\{\hat{\bs{r}}_i,\hat{\bs{p}}_i\}$ ($i=1,\cdots,N$) do not carry any dipole moments, and are, thus, described by the Hamiltonian $\mc{H}_s=\sum_i (\hat{\bs{p}}_i^2/2m)+U(\{\hat{\bs{r}}_i\})$ (see Supplementary Sec.\ref{sec:ActiveParticles} for details). The measurement model is similar, however, only with the lattice of detectors $R=1,\cdots,M$ (Fig.~\ref{fig:schematic}b) that perform continuous weak measurements of the momentum operator of Eq.\eqref{eq:MeasOp_p} with the range function $f_p(r)=\exp(-r^2/2r_p^2)$. Moreover, we now consider the range of the momentum operator to be comparable to mean inter-particle spacing, i.e., $a\sim r_p$, so that the detection regions of neighbouring detectors overlap (Fig.~\ref{fig:schematic}b), and set $r_p=1$ as the unit of length. The measurement protocol involving the preparation of the momentum detector's state before the measurement at $n\delta t^{-}$, the coupling of the detector to the system [Eq.\eqref{eq:Hsd_ActiveRotor}] and projective measurements of the detector with outcomes $\{\bs{\xi}_{pRn}\}$ follow exactly the same steps as in Sec.\ref{sec:ActiveRotor} sans the dipole parts. After the measurements, we now apply the following feedback to the positions of the particles,
\begin{align}
U_{pRn}&=e^{\ci (\gamma-u \xi^2_{pRn})\bs{\xi}_{pRn}.\hat{\bs{r}}_R\delta t/\hbar}.~~~~(\gamma,~u >0) \label{eq:Feedback_Nonlinear}
\end{align}
Again, we can incorporate more complicated non-reciprocal feedback, similar to that discussed in Sec.~\ref{sec:NonReciprocal_Rotor}. However, for convenience of presentation omit those here. The non-linear part of the feedback involving $u \xi^2_{pRn}$ ($\xi_{pRn}=|\bs{\xi}_{pRn}|$) has been added for the stability of the dynamics with positive linear feedback $\gamma>0$, as discussed later. We obtain density matrix evolution similar to Eqs.\eqref{eq:ActiveRotor_DensityMatrix} with $\mc{U}(\{\xi_p\})=U_{pRn}M_{pRn} e^{-\ci \mc{H}_s \delta t/\hbar}$ and the Kraus operator $M_{pRn}$ for only momentum measurements in Eq.\eqref{eq:Kraus_ActiveRotor} for the quantum trajectory $\{\xi_p\}=\{\bs{\xi}_{pRn}\}_{R=1,\cdots,M;n=1,\cdots,\mc{M}}$. Further, taking the continuous weak measurement limit, we follow the same steps through the SK path integral and its semiclassical limit, albeit now with longer-range momentum measurements like the dipole measurements in Sec.~\ref{sec:ActiveRotor} (see Supplementary Sec.~\ref{sec:ActiveParticles} for details). Under approximations similar to those discussed in Sec.\ref{sec:ActiveRotor}, we eventually obtain the following semiclassical equations for the classical components of positions and momenta of the particles,
\begin{subequations} \label{eq:ActiveParticles}
\begin{align}
\dot{\bs{r}}_i&\simeq\bs{p}_i+\bs{\eta}_i, \label{eq:r_particle}\\
\dot{\bs{p}}_i&\simeq-\partial_{\bs{r}_i}U+(\gamma-u p_i^2)\bs{p}_i+\lambda\sum_{j\neq i;r_{ij}\leq r_p} \bs{p}_j+p_i\bs{\zeta}_i. \label{eq:p_particles}
\end{align}
\end{subequations}
In the above, we have redefined $(1/2)\gamma \ell(0)\to \gamma$, and replaced $(1/2)\gamma\sum_{j\neq i} \ell(r_{ij})\bs{p}_j$ by $\lambda \sum_{j\neq i;r_{ij}\leq r_p}\bs{p}_j$, with $\ell(r_{ij})\sim e^{-r_{ij}^2/4r_p^2}$; $\bs{\eta}_i$ and $\bs{\zeta}_i$ are spatially and inter-correlated Gaussian noises due to the longer range of the momentum measurements $r_p\sim a$, unlike those in Sec.\ref{sec:ActiveRotor}. However, we approximated them as uncorrelated white noises as in Eq.\eqref{eq:Noise_eta} and Eq.\eqref{eq:Noise_zeta}. Again, $\bs{\zeta}_i$ leads to the multiplicative noise $p_i\bs{\bs{\zeta}}_i$ in Eq.\eqref{eq:p_particles}, corresponding to the geometric Brownian motion \cite{Gardiner2009,BlackScholes1973}. For $\lambda=0$ and without noise, Eq.\eqref{eq:p_particles} reduces to the Rayleigh--Helmholtz friction law of active particles \cite{Erdmann2000}; we therefore refer to the particles described by Eqs.\eqref{eq:ActiveParticles} as Rayleigh--Helmholtz particles.

The single-particle dynamics, i.e., Eqs.\eqref{eq:r_particle} and \eqref{eq:p_particles} with $\lambda=0$ and $U=0$, can be analysed in detail (Supplementary Sec.~\ref{sec:SingleLandau_S}). In polar variables, the multiplicative noise generates a free Brownian motion of the direction of $\bs{p}_i$ with the rotational diffusion constant $D_\zeta=bD$, independent of the speed $p_i$, while the speed obeys a closed one-dimensional stochastic equation. The linear and nonlinear feedback select a preferred speed $p^*=\sqrt{\gamma/u}$, so that, without the alignment interaction, the particles move persistently like active Brownian particles with swim speed $p^*$ and rotational diffusion $D_\zeta$, with the long-time diffusion constant $D_{\rm eff}\simeq D+p^{*2}/2D_\zeta$ for $D_\zeta\ll\gamma$. The exact $D_{\rm eff}$ for arbitrary $D_\zeta$ follows from a one-dimensional equation for the speed; for the parameters of the many-particle simulations, the persistence is weak near the flocking transition, and the MSD crosses over from $4Dt$ to $4D_{\rm eff}t$ with $D_{\rm eff}$ only $\sim20\%$ above $D$ (Supplementary Fig.~\ref{fig:S_single_Landau}a). The steady-state distribution of $p^2$ is a Gamma distribution with shape $\gamma/2D_\zeta$ and rate $u/2D_\zeta$, with a mean $\langle p^2\rangle=\gamma/u$ that is independent of the noise strength. For $D_\zeta\ll\gamma$ the speeds are concentrated around $p^*$, whereas for $D_\zeta>\gamma$ the distribution is dominated by small speeds (Supplementary Fig.~\ref{fig:S_single_Landau}b). Unlike the rotor model of Sec.~\ref{sec:ActiveRotor}, the momentum distribution has no power-law tails due to the nonlinear feedback $u$. For comparison, the case of purely additive momentum noise, as in the rotor model, is discussed in Supplementary Sec.~\ref{sec:LandauAdditive_S} and Table~\ref{tab:S_MultAdd}; it leads to a speed distribution that vanishes at small speeds and peaks above $p^*$ (Supplementary Fig.~\ref{fig:S_single_Landau}b).

We simulate the many-particle dynamics of Eqs.\eqref{eq:r_particle} and \eqref{eq:p_particles} in a periodic box up to a total time $t_f=1000$, computing observables over $t\in[t_f/2,t_f]$, using a splitting scheme that treats the deterministic Rayleigh--Helmholtz dynamics and the multiplicative noise exactly (Supplementary Sec.~\ref{sec:NumericsLandau_S}; accuracy checks and parameters in Tables~\ref{tab:S_hdep} and \ref{tab:S_params_Landau}). We compute the order parameters of the momentum directions, $\Phi_p=|(1/N)\sum_i\hat{\bs{p}}_i|$, and of the momenta, $\Phi=|(1/N)\sum_i\bs{p}_i|$, their Binder cumulants and susceptibilities, and the spatial structure of the particles through number fluctuations and the distribution of the number of neighbours (Supplementary Sec.~\ref{sec:ObservablesLandau_S}).

Figure~\ref{fig:LandauOrder} shows $\Phi_p$, its susceptibility $\chi_p=N(\langle\Phi_p^2\rangle-\langle\Phi_p\rangle^2)$ and its Binder cumulant $U_p=2-\langle\Phi_p^4\rangle/\langle\Phi_p^2\rangle^2$ as a function of the noise strength $D$, for $N=200$--$10^4$ particles at density $\rho=1$, with $\gamma=u=\lambda=1/2$ and $r_p=1$, so that the multiplicative noise has the strength $D_\zeta=bD=D/2$ [Eqs.~\eqref{eq:Noise_eta},\eqref{eq:Noise_zeta}]. As for the dipolar particles (Fig.~\ref{fig:DipoleOrder}), the velocity alignment produces a flocking phase for weak noise, $\Phi_p\to1$ and $U_p\to1$, and a disordered phase for strong noise, where $\Phi_p$ decreases as $N^{-1/2}$ and $U_p$ approaches zero. In the disordered phase, $\Phi_p$ is twice the value $\sqrt{\pi/(4N)}$ of uncorrelated directions and $\chi_p\approx0.85$ exceeds $1-\pi/4\approx0.21$, which reflects short-range alignment of the momenta. In between, the susceptibility maximum grows from $\chi_p\approx2.3$ for $N=200$ to $\chi_p\approx39$ for $N=10^4$ (roughly as $L^{1.6}$ for $N\ge1000$), while its position moves from $D\approx2.45$ to $D\approx2.23$. The Binder cumulants of different sizes nearly coincide around $D\approx2.0$; they increase with $N$ for smaller and decrease for larger noise, and they do not become negative within the statistical errors. Remarkably, the flock survives up to $D_\zeta\approx1.1$, i.e., beyond the noise strength $D_\zeta=\gamma$ above which the speed distribution of an isolated particle is dominated by small speeds (Supplementary Sec.~\ref{sec:SingleLandau_S}). The multiplicative noise thus leaves the flocking transition intact. For comparison, with purely additive momentum noise of the same strength at $p=p^*$ the transition occurs at a larger noise strength and shows the signatures of a discontinuous transition, a negative minimum of the Binder cumulant that deepens with $N$ (Supplementary Sec.~\ref{sec:LandauAdditiveOrder_S} and Fig.~\ref{fig:S_LandauOrder_add}); such signatures are absent for the multiplicative noise up to $N=10^4$, and the nature of the transition in this case requires larger systems.

A finite-size-scaling analysis (Supplementary Sec.~\ref{sec:LandauFSS_S} and Fig.~\ref{fig:S_FSS_Landau}) gives a common collapse of $\Phi_p$, $\chi_p$ and $U_p$ that is good by eye, with $D_c\approx2.1$ and a large correlation-length exponent $\nu\approx3$, but not within the statistical errors, which points to strong corrections to scaling at the accessible sizes; for additive noise no collapse exists, consistent with a discontinuous transition. The flock shows anomalous number fluctuations, $\Delta N\propto\langle n\rangle^{\beta}$ with $\beta\approx0.73$--$0.75$ in the ordered phase for $N=10^4$, and moderate local clustering, both of which are considerably stronger with additive noise, where $\beta\approx0.82$--$0.85$ (Supplementary Secs.~\ref{sec:LandauNumberFluct_S} and \ref{sec:LandauLocalDensity_S}, Figs.~\ref{fig:S_NumberFluct_Landau}, \ref{fig:S_NumberFluct_Landau_add} and \ref{fig:S_Neighbours_Landau}). The alignment interaction also changes the speed distribution qualitatively: in the interacting system, the weight at small speeds that dominates for an isolated particle at these noise strengths is suppressed, and the typical speed in the flock exceeds $p^*$ (Supplementary Fig.~\ref{fig:S_single_Landau}c,d).


\section*{Conclusions}

We have shown that paradigmatic models of active matter can be derived from a microscopic quantum dynamics consisting only of unitary evolution, weak continuous measurements and outcome-dependent feedback. In the semiclassical limit of the Schwinger--Keldysh description, the measurement record follows the classical trajectory of the measured observables, the measurement back-action becomes stochastic noise, and the feedback produces deterministic forces. With suitably designed feedback, monitoring of dipolar particles generates friction, self-propulsion and Kuramoto-type alignment, i.e., active Brownian and Vicsek-type dynamics (Sec.~\ref{sec:ActiveRotor}); outcome-dependent feedback between neighbouring rotors yields non-reciprocal XY models, including anti-symmetric and vision-cone couplings (Sec.~\ref{sec:NonReciprocal_Rotor}); and monitoring of momenta alone, with linear and non-linear feedback, produces velocity alignment with a selected speed (Sec.~\ref{sec:VelocityAlignment}). In this picture, the energy injection and the breaking of detailed balance that define active matter are provided by the detectors, and non-reciprocity follows from feeding back the outcome of one measurement to another degree of freedom.

Our approach complements recent work on active quantum matter. Steiner \emph{et al.}\ \cite{Steiner2026} find active signatures in monitored pure-state fermion chains using replica field theory, without feedback and without a semiclassical limit, and focus on quantum correlations and a Berezinskii--Kosterlitz--Thouless transition; Lindblad-based active quantum flocks \cite{Khasseh2025} likewise engineer activity at the quantum level. The quantum analogue of the Vicsek model of Ref.~\cite{Yuan2024} starts from a Hermitian spin--position Hamiltonian in a radially varying magnetic field, coupled to a thermal bath, and reaches Vicsek-type equations only after a mean-field and high-temperature reduction to classical Langevin equations. There the spin--position coupling is reciprocal, as both couplings derive from the same Hamiltonian term, and the correspondence with the Vicsek model is argued rather than derived. For non-reciprocal interactions, Shi \emph{et al.}\ \cite{Shi2026} showed that classical non-reciprocal Langevin dynamics can be generated from a reciprocal Hamiltonian with auxiliary degrees of freedom under a preserved constraint, and suggest its quantisation as a future direction. Here, instead, the classical active-matter models themselves are derived, with feedback generating self-propulsion, alignment and non-reciprocity in many-particle systems. On the formal side, Bauer, Bernard and Jin \cite{Bauer2018} showed that strong monitoring of a single continuous observable maps quantum trajectories onto classical stochastic equations, with multiplicative noise for Lindblad dynamics quadratic in momentum; our Schwinger--Keldysh treatment extends this to interacting particles with internal degrees of freedom and outcome-dependent feedback, and traces the multiplicative noise to the gradient of the detector range function.

A distinctive feature of quasi-local monitoring with finite-range detectors is a multiplicative noise proportional to the particle momentum, which renders the speed a geometric Brownian motion, as in the Black--Scholes model of asset prices. For the dipolar particles, it produces power-law tails of the momentum distribution and divergent moments; with non-linear feedback, it randomises the direction of motion at a rate independent of the speed, and the speed distribution becomes dominated by small speeds at strong noise. Large-scale simulations show that flocking transitions nevertheless survive in both many-particle models. For the dipolar particles and for the particles with velocity alignment, the order parameters, susceptibilities and Binder cumulants indicate a transition between a flocking phase with anomalous number fluctuations and a disordered phase, without the negative Binder cumulant that signals the discontinuous transition of Vicsek-type models at the sizes accessible here. In contrast, for the particles with velocity alignment, purely additive momentum noise of comparable strength leads to such coexistence signatures and to considerably stronger density fluctuations, so that the type of noise generated by the measurements affects the collective behaviour. Finite-size scaling reveals strong corrections to scaling, and determining the nature of the transitions with multiplicative noise requires larger systems.

Several directions remain open. The semiclassical equations derived here neglect the spatial correlations of the noises and the inertial and additional bath terms; their effect on the collective behaviour, in particular on the nature of the flocking transition, deserves a systematic study. Since the monitoring protocol is formulated at the level of quantum trajectories, it provides a framework to follow active phenomena beyond the semiclassical limit, where quantum statistics, coherence and entanglement may modify or compete with the classical active phases; simulating the corresponding non-Gaussian quantum-trajectory dynamics is a challenge for future work. Experimentally, measurement-based feedback is already used to control the motion of mechanical and levitated quantum systems \cite{Rossi2018,Magrini2021,Tebbenjohanns2021} and to program non-reciprocal interactions between classical colloids \cite{Khadka2018,Lavergne2019}, which suggests that monitored quantum active matter, including engineered non-reciprocal couplings, may be realised in platforms with continuous weak measurement and fast feedback. Finally, the emergence of geometric Brownian motion from quantum back-action provides an unexpected link between quantum measurement, active matter and the stochastic dynamics of financial markets.

\section*{Acknowledgements}
We acknowledge fruitful discussions with Sriram Ramaswamy and collaboration with Writipriya Paul in a related project. The use of Claude (Anthropic) in this work is described in Methods. SB acknowledges support from CRG, SERB (ANRF), DST, India (File No. CRG/2022/001062) and STARS, MoE, Govt. of India (File. No. MoE-STARS/STARS-2/2023-0716). 

\bigskip\bigskip\bigskip
\noindent
\underline{\bf Methods}

\noindent {\bf Use of AI tools}

\noindent The analytical derivations of observables and steady-state distributions from the single-particle semiclassical equations, the development of the numerical schemes and simulation codes for single and many-particle cases, their benchmarks against exact results, and the drafting of parts of the manuscript were carried out with the assistance of Claude (Anthropic), a large language model: Claude Opus 5.5 was used for the parts on the active rotor models (Supplementary Secs.~\ref{sec:SingleRotor_S}, \ref{sec:SteadyState_S}, \ref{sec:Numerics_S} and \ref{sec:Observables_S}), and Claude Sonnet 5.5 for the Rayleigh--Helmholtz particles (Supplementary Secs.~\ref{sec:SingleLandau_S}, \ref{sec:NumericsLandau_S} and \ref{sec:ObservablesLandau_S}); Claude Opus 5.5, Claude Sonnet 5.5 and Claude Fable 5.2 were all used for drafting parts of the manuscript. The original idea of the work, the monitoring and feedback protocols, and the derivations of the semiclassical equations of motion from quantum monitoring with and without thermal and measurement baths are due to the author. All AI-assisted derivations, codes and text were checked by the author, who takes full responsibility for the content of this work. The records of these interactions are available as described under Code availability.

\medskip
\noindent {\bf Code availability}

\noindent The simulation codes used in this work, together with the detailed records of the interactions with Claude (Anthropic; Claude Opus 5.5, Claude Sonnet 5.5 and Claude Fable 5.2) used in developing the analytical derivations of the single-particle dynamics, the numerical schemes and codes, and parts of the manuscript (see Use of AI tools), are available from the author upon reasonable request.

 
\bibliographystyle{unsrtnat}
\bibliography{references,supp_numerics,intro_refs} 

\clearpage
\newpage
\def\makeSM{1}
\ifdefined\makeSM

\FloatBarrier
\appendix
\renewcommand{\appendixname}{}
\let\oldsection\section
\renewcommand{\section}{\FloatBarrier\oldsection}
\renewcommand{\thesection}{{S\arabic{section}}}
\renewcommand{\theequation}{\thesection.\arabic{equation}}
\renewcommand{\thefigure}{S\arabic{figure}}
\setcounter{page}{1}
\setcounter{figure}{0}
\setcounter{equation}{0}

\widetext

\centerline{\bf Supplemental Material}
\centerline{\bf for}
\begin{center}
\bf \titlename
\end{center}
\centerline{ \authors}
\centerline{\affiliations}
\fi 

\def  \qinv{Q^{-1}}
\def  \q0{\frac{\w_k^2}{\G}+z}

\newcommand{\lin}{linspace}
\newcommand{\m}{\Delta_0}
\newcommand{\M}{\Delta}
\newcommand{\g}{Q}
\newcommand{\ginv}{\big(Q^{-1}\big)_{ab}}
\newcommand{\qr}{q_{\text{reg}}} 
\newcommand{\sr}{\Sigma_{\text{reg}}}
\newcommand{\qt}{\tilde{q}_{{EA}}}
\newcommand{\bfig}{\begin{figure}[H]\centering}
\newcommand{\efig}{\end{figure}}
\newcommand{\s}{\hspace{0.5cm }} 
\newcommand{\sh}{\hspace{0.25cm }} 

\section{Semiclassical limit of monitored quantum dipolar particles}\label{sec:ActiveRotor_S}

Here we discuss the details of the derivations of semiclassical dynamics of the model of monitored quantum dipolar particles discussed in Sec.\ref{sec:ActiveRotor} in the main text. The model and the monitoring protocol have been described there. Before the $n$-th measurements at time $t_n^-=n\delta t^-$ of operators $\hat{\bs{\phi}}_R$ ($\phi=p,d$) [Eqs.\eqref{eq:MeasOp_ActiveRotor}], the whole systems of the particles and the detectors are described by the total density matrix $\rho_\mr{tot}(\{\xi_n\},t_n^{-})=\otimes_R |\psi_{\phi Rn}\rangle \langle \psi_{\phi Rn}|\otimes e^{-\ci \mathcal{H}_s \delta t/\hbar}\rho(\{\xi_{n-1}\},t_{n-1}^+)e^{\ci \mathcal{H}_s \delta t/\hbar}$, where $\rho(\{\xi_{n-1}\},t_{n-1}^+)$ is the (un-normalised) density matrix of the dipolar particles, described by the system Hamiltonian of Eq.\eqref{eq:Hs_ActiveRotor}. After the system-detector interaction at time $t_n$, the positions of the detectors are measured projectively, leading to
\begin{align}
\rho_{tot}(\{\xi_n\},t_n^+)&=\mc{P}_n\left[\prod_R \left(e^{-\ci \hat{\bs{\phi}}_R\cdot \hat{\bs{\pi}}_{\phi Rn}/\hbar}\right)\otimes_R |\psi_{\phi Rn}\rangle \langle \psi_{\phi Rn}|\otimes e^{-\ci \mathcal{H}_s \delta t/\hbar}\rho(\{\xi_{n-1}\},t_{n-1}^+)e^{\ci \mathcal{H}_s \delta t/\hbar}\prod_R \left(e^{\ci \hat{\bs{\phi}}_R\cdot \hat{\bs{\pi}}_{\phi Rn}/\hbar}\right)\right]\mc{P}_n
\end{align}
where $\mc{P}_n=\otimes_R |\bs{\xi}_{\phi R n}\rangle \langle \bs{\xi}_{\phi R n}|$ is the projection operator corresponding to the measurement outcomes $\{\bs{\xi}_{\phi Rn}\}$ in the $n$-th measurements. Thus the density matrix of the dipolar particles are obtained by formally tracing ($\mr{tr}_d$) over the detectors as
\begin{align}
\rho(\{\xi_n\},t_n^+)&=\mr{tr}_d\left[\rho_{tot}(\{\xi_n\},t_n^+)\right]=\prod_R M_{\phi R n}e^{-\ci \mathcal{H}_s \delta t/\hbar}\rho(\{\xi_{n-1}\},t_{n-1}^+)e^{\ci \mathcal{H}_s \delta t/\hbar}\prod_R M_{\phi R n}
\end{align}
where the system (non-unitary) Kraus operator is given in Eq.\eqref{eq:Kraus_ActiveRotor}. Further, applying the unitary feedback of Eqs. \eqref{eq:feedback_rotor} based on the measurement outcomes, we obtain the density-matrix evolution of Eq.\eqref{eq:ActiveRotor_DensityMatrix} for $\mc{M}$ such measurements up to time $t_f=\mc{M}\delta t$. Following steps similar to those in Refs.~\cite{Ruidas2024,Das2025}, the density-matrix evolution can be written in terms of the Schwinger--Keldysh (SK) generating function $Z[t_f,\{\xi\}]\neq 1$ of Eq.\eqref{eq:SK_ActiveRotor}. $Z[t_f,\{\xi\}]$ is proportional to the Born probability of the trajectory.

We make Keldysh
rotations into classical $\phi_{ic}\equiv \phi_{i}$ and quantum components
$\phi_{iq}$, i.e., $\phi_{is}=\phi_{i}+s\phi_{iq}$ ($\phi_{i}=\boldsymbol{r}_{i},\boldsymbol{p}_{i},\theta_{i},L_{i}$).
From Eq.\eqref{eq:SK_Action_1}, these lead to the following action
\begin{subequations}
\begin{align}
S= & 2\int_{t_{0}}^{t_{f}}dt\left[\sum_{i}\left(-\frac{\hbar^2}{I}L_{i}L_{iq}-\frac{1}{m}\boldsymbol{p}_{i}\cdot\boldsymbol{p}_{iq}+\dot{\theta}_{i}L_{iq}+L_{i}\dot{\theta}_{iq}+\dot{\boldsymbol{r}}_{i}\cdot\boldsymbol{p}_{iq}+\boldsymbol{p}_{i}\cdot\dot{\boldsymbol{r}}_{iq}\right)-\frac{1}{2}\sum_{s}sU(\{\boldsymbol{r}_{is}\})\right. \nonumber\\
 & \left.+\sum_{R}\left(-\gamma_{pr}\boldsymbol{\xi}_{pR}\cdot\boldsymbol{r}_{Rq}+\gamma_{dr}\boldsymbol{\xi}_{dR}\cdot\boldsymbol{r}_{Rq}+\gamma_{dd}\boldsymbol{\xi}_{dR}\cdot\boldsymbol{d}_{Rq}\right)+\sum_{Rs}\left(\frac{\mathrm{i}s\hbar}{2\Delta_{p}}(\boldsymbol{\xi}_{pR}-\boldsymbol{p}_{Rs})^{2}+\frac{\mathrm{i}s\hbar}{2\Delta_{d}}(\boldsymbol{\xi}_{dR}-\boldsymbol{d}_{R})^{2}\right)\right]. \label{eq:SK_Action_S1}
 \end{align}
 We also expand the collective operators
 \begin{align}
\phi_{Rs}= & \sum_{i}\phi_{is}f_{\phi}(\bs{r}_{is}-\bs{R})\nonumber\\
= & \sum_{i}\left[\phi_{i}f_{\phi}(\bs{\phi}_{i}-\bs{R})+\mathcal{O}(\bs{r}_{iq}^{2},\phi_{iq}r_{iq})+\cdots\right]+s\sum_{i}\left[f_{\phi}(\bs{r}_{i}-\bs{R})\phi_{iq}+\phi_{i}\bs{r}_{iq}\cdot \partial_{\bs{r}_i}f_{\phi}(\bs{r}_{i}-\bs{R})+\mathcal{O}(\phi_{iq}r_{iq}^{2})+\cdots\right] \nonumber \\
\equiv & \phi_{R}+s\phi_{Rq}
\end{align}
\end{subequations}
To take the semiclassical limit, we make the transformation $\phi_{qq}/\hbar\to \phi_{iq}$ and expand in powers of $\hbar$, such that
\begin{subequations}
\begin{align}
\cos\theta_{is} & \simeq\cos\theta_{i}-s\hbar\sin\theta_{i}\theta_{iq},~~~~\sin\theta_{is}  \simeq\sin\theta_{i}+s\hbar\cos\theta_{i}\theta_{iq}\\
\phi_{Rs}= & \sum_{i}\left[\phi_{i}f_{\phi}(\bs{r}_{i}-\bs{R})+\mathcal{O}(\hbar^{2})+\cdots\right]+s\hbar\sum_{i}\left[f_{\phi}(\bs{r}_{i}-\bs{R})\phi_{iq}+\phi_{i}\bs{r}_{iq}\cdot \partial_{\bs{r}_i}f_{\phi}(\bs{r}_{i}-\bs{R})+\mathcal{O}(\hbar^{2})+\cdots\right]
\end{align}
\end{subequations}
The above leads to the Eqs.\eqref{eq:Collective_phi}. As a result, from Eq.\eqref{eq:SK_Action_S1}, we get
\begin{align}
e^{-\frac{1}{2\Delta_{\phi}}\int  dt\sum_{s}\left(\bs{\xi}_{\phi R}-\bs{\phi}_{Rs}\right)^{2}}\simeq & e^{-\int dt\frac{\left(\bs{\xi}_{\phi R}-\bs{\phi}_{R}\right)^{2}}{\Delta_{\phi}}} e^{-2\int dt\frac{(\bs{\xi}_{\phi R}-\bs{\phi}_{R})}{\Delta_{\phi}}\mathcal{O}(\hbar^{2})+\cdots} e^{-\frac{\hbar^{2}}{\Delta_{\phi}}\int dt \bs{\phi}_{Rq}^{2}+\cdots}
\end{align}

We take a semiclassical limit such that $\Delta_{\phi}/\hbar^{2}\to \Delta_{\phi}$ remains
finite for $\hbar\to0$. In this case the terms $|\bs{\xi}_{\phi R}-\bs{\phi}_R|\sim\mathcal{O}(\hbar)$ and the trajectory of measurement outcomes $\{\bs{\xi}_{\phi R}(t)\}\simeq \{\bs{\phi}_R(t)\}+\mc{O}(\hbar)$, i.e., becomes same as the trajectory of the classical fields $\bs{\phi}_R(t)$. Thus, we replace $\bs{\xi}_{\phi R}$ by $\bs{\phi}_R(t)$ in the action of Eq.\eqref{eq:SK_Action_S1}. We further introduce the Hubbard--Stratonovich noise field through Eq.\eqref{eq:HS_Noise}, to obtain
\begin{subequations}
\begin{align}
Z\propto & \int\mathcal{D}[\boldsymbol{r},\boldsymbol{p},\theta,L,\boldsymbol{\eta}_{pR},\boldsymbol{\eta}_{dR}]e^{-\sum_{R,\phi}\Delta_{\phi}\int dt\boldsymbol{\eta}_{\phi R}^{2}}e^{\frac{\mathrm{i}}{\hbar}S[\boldsymbol{r},\boldsymbol{p},\theta,L,\eta]}\label{eq:SK_Z_Rotor}
\end{align}
with the semiclassical action [$I/\hbar^2\to I$]
\begin{align}
\frac{S}{\hbar}= & 2\int dt\left[\sum_{i}\left(-\frac{1}{I}L_{i}L_{iq}-\frac{1}{m}\boldsymbol{p}_{i}\cdot\boldsymbol{p}_{iq} +\dot{\theta}_{i}L_{iq}-\dot{L}_{i}\theta_{iq}+\dot{\boldsymbol{r}}_{i}\cdot\boldsymbol{p}_{iq}-\dot{\boldsymbol{p}}_{i}\cdot\boldsymbol{r}_{iq}-\partial_{\boldsymbol{r}_{i}}U\cdot\boldsymbol{r}_{iq}\right)\right.\nonumber \\
 & \left.+\sum_{R}\left(-\gamma_{pr}\boldsymbol{p}_{R}\cdot\boldsymbol{r}_{Rq}+\gamma_{dr}\boldsymbol{d}_{R}\cdot\boldsymbol{r}_{Rq}+\gamma_{dd}\boldsymbol{d}_{R}\cdot\boldsymbol{d}_{Rq}+\boldsymbol{\eta}_{pR}\cdot\boldsymbol{p}_{Rq}+\boldsymbol{\eta}_{dR}\cdot\boldsymbol{d}_{Rq}\right)\right]\label{eq:SK_Action_S2}
 \end{align}
 \end{subequations}
 where,
 \begin{subequations}\label{eq:CollectivePhi_S}
 \begin{align}
\boldsymbol{r}_{R}= & \sum_{i}(\boldsymbol{r}_{i}-\boldsymbol{R})f_{p}(\boldsymbol{r}_{i}-\boldsymbol{R}),\hspace{1em}\boldsymbol{r}_{Rq}=\sum_{i}\left(f_{p}(\boldsymbol{r}_{i}-\boldsymbol{R})\boldsymbol{r}_{iq}+(\boldsymbol{r}_{i}-\boldsymbol{R})\boldsymbol{r}_{iq}\cdot\partial_{\boldsymbol{r}_{i}}f_{p}(\boldsymbol{r}_{i}-\boldsymbol{R})\right) \label{eq:r_clq_S}\\
\boldsymbol{p}_{R}= & \sum_{i}\boldsymbol{p}_{i}f_{p}(\boldsymbol{r}_{i}-\boldsymbol{R}),\hspace{1em}\boldsymbol{p}_{Rq}=\sum_{i}\left(f_{p}(\boldsymbol{r}_{i}-\boldsymbol{R})\boldsymbol{p}_{iq}+\boldsymbol{p}_{i}\boldsymbol{r}_{iq}\cdot\partial_{\boldsymbol{r}_{i}}f_{p}(\boldsymbol{r}_{i}-\boldsymbol{R})\right)\label{eq:p_clq_S}\\
d_{R}^x= & \sum_{i}\cos\theta_{i}f_{d}(\boldsymbol{r}_{i}-\boldsymbol{R}),\hspace{1em}d_{Rq}^x=\sum_{i}\left(-f_{d}(\boldsymbol{r}_{i}-\boldsymbol{R})\sin\theta_{i}\theta_{iq}+\cos\theta_{i}\boldsymbol{r}_{iq}\cdot\partial_{\boldsymbol{r}_{i}}f_{d}(\boldsymbol{r}_{i}-\boldsymbol{R})\right)\\
d_{R}^y= & \sum_{i}\sin\theta_{i}f_{d}(\boldsymbol{r}_{i}-\boldsymbol{R}),\hspace{1em}d_{Rq}^y=\sum_{i}\left(f_{d}(\boldsymbol{r}_{i}-\boldsymbol{R})\cos\theta_{i}\theta_{iq}+\sin\theta_{i}\boldsymbol{r}_{iq}\cdot\partial_{\boldsymbol{r}_{i}}f_{d}(\boldsymbol{r}_{i}-\boldsymbol{R})\right)
\end{align}
\end{subequations}

We now write the terms involving collective fields $(\phi_{R},\phi_{Rq})$ in the second line of Eq.\eqref{eq:SK_Action_S2} in terms of the fields $(\bs{r}_i,\bs{p}_i,\theta_i,L_i)$ and their quantum components. For example,
\begin{align}
\sum_{R}\boldsymbol{p}_{R}\cdot\boldsymbol{r}_{Rq}\simeq & \sum_{Rji}\boldsymbol{p}_{j}f_{p}(\boldsymbol{r}_{j}-\boldsymbol{R})\cdot\left(f_{p}(\boldsymbol{r}_{i}-\boldsymbol{R})\boldsymbol{r}_{iq}+(\boldsymbol{r}_{i}-\boldsymbol{R})\boldsymbol{r}_{iq}\cdot\partial_{\boldsymbol{r}_{i}}f_{p}(\boldsymbol{r}_{i}-\boldsymbol{R})\right)\nonumber\\
= & \sum_{ij}\left[\left(\sum_{R}f_{p}(\boldsymbol{r}_{j}-\boldsymbol{R})f_{p}(\boldsymbol{r}_{i}-\boldsymbol{R})\right)\boldsymbol{p}_{j}\cdot\boldsymbol{r}_{iq}+(\boldsymbol{p}_{j}\cdot(\boldsymbol{r}_{i}-\boldsymbol{R})\boldsymbol{r}_{iq}\cdot\partial_{\boldsymbol{r}_{i}}\left(\sum_{R}f_{p}(\boldsymbol{r}_{j}-\boldsymbol{R})f_{p}(\boldsymbol{r}_{i}-\boldsymbol{R})\right)\right] \label{eq:pr}
\end{align}
Here the detectors positions are placed on a square lattice $\{\bs{R}\}$ with spacing $r_p$. Using $f_p(r)=\exp{(-r^2/2r_p^2)}$, $f_d(r)=\exp{(-r^2/2r_d^2)}$, taking
the limit where inter-particle separation $a \sim r_{d}\gg r_{p}$, and approximating the summation $\sum_R$ by an integral $(1/r_p^2)\int d^2R$ over infinite 2D plane for such dense assembly of detectors, we get
\begin{subequations}
\begin{align}
\sum_{R}f_p(\boldsymbol{r}_{j}-\boldsymbol{R})f_p(\boldsymbol{r}_{i}-\boldsymbol{R})\approx & \frac{1}{ r_{p}^{2}}\int d^{2}R\exp\left[-\frac{(\boldsymbol{r}_{j}-\boldsymbol{R})^{2}}{2r_{p}^{2}}\right]\exp\left[-\frac{(\boldsymbol{r}_{i}-\boldsymbol{R})^{2}}{2r_{p}^{2}}\right] =\pi \exp\left[-\frac{(\boldsymbol{r}_{j}-\boldsymbol{r}_{i})^{2}}{4r_{p}^{2}}\right]\overset{(r_{ij})_{i\neq j}\gg r_p}{\approx}\pi \delta_{ij}\label{eq:ff}\\
\sum_{R}f_d(\boldsymbol{r}_{j}-\boldsymbol{R})f_d(\boldsymbol{r}_{i}-\boldsymbol{R})\approx & \frac{\pi r_{d}^{2}}{r_{p}^{2}}\exp\left[-\frac{(\boldsymbol{r}_{j}-\boldsymbol{r}_{i})^{2}}{4r_{d}^{2}}\right]\equiv\ell(r_{ij})=\ell_{ij}\label{eq:gg}\\
\sum_{R}f_d(\boldsymbol{r}_{j}-\boldsymbol{R})f_p(\boldsymbol{r}_{i}-\boldsymbol{R})\approx & \frac{2\pi r_{d}^{2}}{r_{d}^{2}+r_{p}^{2}}\exp\left[-\frac{(\boldsymbol{r}_{j}-\boldsymbol{r}_{i})^{2}}{2(r_{d}^{2}+r_{p}^{2})}\right]=\kappa(r_{ij})=\kappa_{ij}\label{eq:gf}
\end{align}
\end{subequations}
where $\bs{r}_{ij}=\bs{r}_i-\bs{r}_j$. In the above, to simplify our subsequent derivations, we have done a continuum approximation to replace the sum over detector positions by an integral. It can be shown that the correction term due to the summation over the integral approximation $\sim e^{-\pi^2 r^2/r_p^2}$, where $r=r_p,r_d$. Thus, even for $r/r_p\gtrsim 1$, the correction is very small and the continuum approximation is almost exact. 

Using the above, we eventually get
\begin{subequations}
\begin{align}
\sum_{R}\boldsymbol{p}_{R}\cdot\boldsymbol{r}_{Rq}\simeq & \sum_{i}\boldsymbol{p}_{i}\cdot\boldsymbol{r}_{iq}
\end{align}
Similarly, we get
\begin{align}
\sum_{R}\boldsymbol{d}_{R}\cdot\boldsymbol{r}_{Rq}\simeq & \sum_{ij}\kappa(r_{ij})\boldsymbol{d}_{j}\cdot\boldsymbol{r}_{iq}-\frac{1}{(r_{d}^{2}+r_{p}^{2})}\sum_{ij}\kappa(r_{ij})\left[r_{p}^{2}\boldsymbol{d}_{i}+\frac{r_{p}^{2}}{(r_{d}^{2}+r_{p}^{2})}(\boldsymbol{d}_{j}\cdot\boldsymbol{r}_{ij})\boldsymbol{r}_{ij}\right]\cdot\boldsymbol{r}_{iq}\nonumber \\
= & \frac{r_p^2}{r_d^2}\sum_{ij}\kappa(r_{ij})\boldsymbol{d}_{j}\cdot\boldsymbol{r}_{iq}-\frac{r_p^2}{(r_d^2+r_p^2)^2}\sum_{ij}\kappa(r_{ij})(\bs{d}_j\cdot \bs{r}_{ij})(\bs{r}_{ij}\cdot \bs{r}_{iq})
\end{align}
Both the terms in the second line above are $\mc{O}(r_p^2/r_d^2)$ ($r_p\ll r_d$). In our subsequent analysis, we approximate the above with the first term since only terms with $r_{ij}\lesssim (r_d^2+r_p^2)^{1/2}$ contributes to $\sum_{ij}$ due to the Gaussian function $\kappa(r_{ij})$ and thus the second term is further suppressed due to $r_{ij}/(r_d^2+r_p^2)^{1/2}<1$. Moreover, for simplicity and to keep the effect of active force at a minimal level, in our discussion in the main text and in our numerical simulations, we approximate
\begin{align}
\sum_R \bs{d}_R\cdot \bs{r}_{Rq}&\approx \kappa \bs{d}_i\cdot \bs{r}_{iq}   
\end{align}
where we redefined $(r_p^2/r_d^2)\kappa(0)\to \kappa$. The neglected non-local terms would add non-local component to active velocity or \emph{self-propulsion} in Eq.\eqref{eq:p_rorors}. The consequence of the non-local terms will be studied in future work. Through an analogous calculation, we get
\begin{align}
\sum_{R}\boldsymbol{d}_{R}\cdot\boldsymbol{d}_{Rq}\simeq & \sum_{ij}\ell(r_{ij})\sin(\theta_{j}-\theta_{i})\theta_{iq}-\frac{1}{2r_{d}^{2}}\sum_{ij}(\boldsymbol{d}_{i}\cdot\boldsymbol{d}_{j})\ell(r_{ij})\boldsymbol{r}_{ij}\cdot\boldsymbol{r}_{iq} \nonumber \\
&\approx \sum_{ij}\ell(r_{ij})\sin(\theta_j-\theta_i)\theta_{iq}
\end{align}
Again, in the above we neglect the second term. However, we keep the non-local term that arises from the first term, which only contributes for $i\neq j$. This terms leads to the Kuramoto-type \cite{Acebron2005} alignment interaction between dipolar particles which dynamically come within a distance $r_{ij}\lesssim r_d$, like in the Vicsek-type models \cite{Vicsek1995,Chate2020}.
\end{subequations}

We similarly analyse the noise terms in the second line of Eq.\eqref{eq:SK_Action_S2}. For example,
\begin{subequations}\label{eq:eta_p_S}
\begin{align}
\sum_{R}\boldsymbol{\eta}_{pR}\cdot\boldsymbol{p}_{R}= & \sum_{R}\boldsymbol{\eta}_{pR}\cdot\left(f_{p}(\boldsymbol{r}_{i}-\boldsymbol{R})\boldsymbol{p}_{iq}+\boldsymbol{p}_{i}\boldsymbol{r}_{iq}\cdot\partial_{\boldsymbol{r}_{i}}f_{p}(\boldsymbol{r}_{i}-\boldsymbol{R})\right)=  \sum_{i}\left(\boldsymbol{\eta}_{i}\cdot\boldsymbol{p}_{iq}+\boldsymbol{\zeta_{i}}\cdot\boldsymbol{r}_{iq}\right)\\
\boldsymbol{\eta}_{i}\equiv & \sum_{R}f_{p}(\boldsymbol{r}_{i}-\boldsymbol{R})\boldsymbol{\eta}_{pR},~~~~\boldsymbol{\zeta}_{i}\equiv  \sum_{R}\partial_{\boldsymbol{r}_{i}}f_{p}(\boldsymbol{r}_{i}-\boldsymbol{R})\left(\boldsymbol{p}_{i}\cdot\boldsymbol{\eta}_{pR}\right) 
\end{align}
Since $\boldsymbol{\eta}_{pR}$ is a white noise in Eq.\eqref{eq:SK_Z_Rotor}, for inter-particle separation $a \gg r_{p}$, using Eq.\eqref{eq:ff}, we get 
\begin{align}
\langle\eta_{i}^{\mu}(t)\eta_{j}^{\nu}(t')\rangle= & \sum_{RR'}f_{p}(\boldsymbol{r}_{i}-\boldsymbol{R})f_{p}(\boldsymbol{r}_{j}-\boldsymbol{R})\langle\eta_{pR}^{\mu}(t)\eta_{pR'}^{\nu}(t')\rangle,\hspace{1em}(\mu,\nu=x,y)\nonumber \\
= & \sum_{RR'}f_{p}(\boldsymbol{r}_{i}-\boldsymbol{R})f_{p}(\boldsymbol{r}_{j}-\boldsymbol{R})\frac{\pi}{2\Delta_{p}}\delta^{\mu\nu}\delta_{RR'}\delta(t-t')\overset{r_{ij}\gg r_{p}}{\approx} \frac{\pi}{2\Delta_{p}}\delta(t-t')\delta_{ij}\delta^{\mu\nu}
\end{align}
Similarly,
\begin{align}
\langle\zeta_{i}^{\mu}(t)\zeta_{j}^{\nu}(t')\rangle= & \sum_{RR'\alpha\beta}\partial_{r_{i}^{\mu}}f(\boldsymbol{r}_{i}-\boldsymbol{R})\partial_{r_{j}^{\nu}}f(\boldsymbol{r}_{j}-\boldsymbol{R})p_{i}^{\alpha}p_{j}^{\beta}\langle\eta_{pR}^{\alpha}(t)\eta_{pR'}^{\beta}(t')\rangle\nonumber \\
= & \frac{1}{2\Delta_{p}}p_{i}^{2}\delta(t-t')\frac{1}{r_{p}^{4}}\sum_{R}(r_{i}^{\mu}-R^{\mu})(r_{j}^{\nu}-R^{\nu})\exp\left[-\frac{(\boldsymbol{r}_{i}-\boldsymbol{R})^{2}}{2r_{p}^{2}}\right]\exp\left[-\frac{(\boldsymbol{r}_{j}-\boldsymbol{R})^{2}}{2r_{p}^{2}}\right]\nonumber \\
\approx & \frac{1}{2\Delta_{p}}p_{i}^{2}\frac{\pi}{4r_{p}^{2}}\left[2\delta^{\mu\nu}-\frac{(r_{i}^{\mu}-r_{j}^{\mu})(r_{i}^{\nu}-r_{j}^{\nu})}{r_{p}^{2}}\right]\exp\left[-\frac{r_{ij}^{2}}{4r_{p}^{2}}\right]\delta(t-t')\overset{r_{ij}\gg r_{p}}{\approx}  \frac{\pi}{4\Delta_{p}r_p^2}p_{i}^{2}\delta_{ij}\delta^{\mu\nu}\delta(t-t')
\end{align}
As a result we can define,
\begin{align*}
\boldsymbol{\zeta}_{i}\to & p_{i}\boldsymbol{\zeta}_{i}, ~~~~
\langle\zeta_{i}^{\mu}(t)\zeta_{j}^{\nu}(t')\rangle\approx  \frac{\pi}{4\Delta_{p}r_p^2}\delta_{ij}\delta^{\mu\nu}\delta(t-t')
\end{align*}
Through similar calculations and approximation, it can be shown 
\begin{align}
\langle\zeta_{i}^{\mu}(t)\eta_{j}^{\nu}(t')\rangle &\overset{r_{ij}\gg r_{p}}{\approx}  0
\end{align}
Thus, we finally get
\begin{align}
\sum_{R}\boldsymbol{\eta}_{Rp}\cdot\boldsymbol{p}_{R}\approx & \sum_{i}\left(\boldsymbol{\eta}_{i}\cdot\boldsymbol{p}_{iq}+p_{i}\boldsymbol{\zeta_{i}}\cdot\boldsymbol{r}_{iq}\right)\\
\langle\eta_{i}^{\mu}(t)\eta_{j}^{\nu}(t')\rangle= & \frac{\pi}{2\Delta_{p}}\delta(t-t')\delta_{ij}\delta^{\mu\nu},~~~~
\langle\zeta_{i}^{\mu}(t)\zeta_{j}^{\nu}(t')\rangle= \frac{\pi}{4\Delta_{p}r_p^2}\delta_{ij}\delta^{\mu\nu}\delta(t-t'),~~~~
\langle\zeta_{i}^{\mu}(t)\eta_{j}^{\nu}(t')\rangle=  0
\end{align}
\end{subequations}
Similarly, using Eq.\eqref{eq:CollectivePhi_S}, we can write
\begin{subequations}
\begin{align}
\sum_{R}\boldsymbol{\eta}_{dR}\cdot\boldsymbol{d}_{Rq}\simeq & \sum_{i}\left[\left(-\sin\theta_{i}\varphi_{i}^{x}+\cos\theta_{i}\varphi_{i}^{y}\right)\theta_{iq}+\boldsymbol{\chi_{i}}\cdot\boldsymbol{r}_{iq}\right]\\
\boldsymbol{\varphi}_{i}\equiv & \sum_{R}f_{d}(\boldsymbol{r}_{i}-\boldsymbol{R})\boldsymbol{\eta}_{dR},~~~~\boldsymbol{\chi}_{i}\equiv  \sum_{R}\partial_{\boldsymbol{r}_{i}}f_{d}(\boldsymbol{r}_{i}-\boldsymbol{R})\left(\boldsymbol{d}_{i}\cdot\boldsymbol{\eta}_{dR}\right)
\end{align}
Using Eq.~\eqref{eq:gg} and following analogous manipulations as in Eqs.\eqref{eq:eta_p_S}, for inter-particle separation $a\sim r_{d}$, we get 
\begin{align}
\langle\varphi_{i}^{\mu}(t)\varphi_{j}^{\nu}(t')\rangle
\simeq & \frac{1}{2\Delta_{d}}\ell(r_{ij})\delta^{\mu\nu}\delta(t-t')\approx \frac{\pi}{2\Delta_{d}}\delta_{ij}\delta^{\mu\nu}\delta(t-t'),\\
\langle\chi_{i}^{\mu}(t)\chi_{j}^{\nu}(t')\rangle
\simeq & \frac{1}{2\Delta_{d}}\frac{1}{4r_{d}^{2}}\left[2\delta^{\mu\nu}-\frac{(r_{i}^{\mu}-r_{j}^{\mu})(r_{i}^{\nu}-r_{j}^{\nu})}{r_{d}^{2}}\right]\ell(r_{ij})\delta(t-t')\approx \frac{\pi}{4\Delta_d r_d^2}\delta_{ij}\delta_{\mu\nu}\delta(t-t'),\\
\langle\chi_{i}^{\mu}(t)\varphi_{j}^{\nu}(t')\rangle
\simeq & \frac{1}{2\Delta_{d}}\left(\sum_{\alpha}d_{i}^{\alpha}\right)\frac{1}{2r_{d}}\frac{(r_{i}^{\mu}-r_{j}^{\mu})}{r_{d}}\ell(r_{ij})\delta(t-t')\approx 0,
\end{align}
\end{subequations}
where the last approximations in all the three equations above are made to simplify our numerical simulations and discussions in the main text. In future, the effects of inter- and spatially correlated noises can be studied. The above lead to the semiclassical action of Eq.\eqref{eq:SK_Action_2} in the main text, where we have redefined $(-\sin\theta_i\varphi_i^x+\cos\theta_i\varphi_i^y)\to\varphi$, which is a Gaussian white noise as shown in Eq.\eqref{eq:Noise_varphi}. All the quantum components $\phi_{iq}$ now appear in linear order in the action of Eq.\eqref{eq:SK_Action_2}. Thus we integrate out the quantum components of the fields in the semiclassical generating function of Eq.\eqref{eq:SK_Z_2}, to get
\begin{align*}
Z\propto & \int\mathcal{D}[\boldsymbol{r},\boldsymbol{p},\theta,L,\boldsymbol{\eta}_{pR},\boldsymbol{\eta}_{dR}]e^{-\sum_{R,\phi}\Delta_{\phi}\int dt\boldsymbol{\eta}_{\phi R}^{2}}\\
 & \prod_{it}\delta\left(-\frac{L_{i}}{I}+\dot{\theta}_{i}\right)\delta\left(-\dot{L}_{i}+\gamma_{dd}\sum_{j}\ell(\boldsymbol{r}_{i}-\boldsymbol{r}_{j})\sin(\theta_{j}-\theta_{i})+\varphi_i\right)\\
 &\delta\left(-\frac{\boldsymbol{p}_{i}}{m}+\dot{\boldsymbol{r}_{i}}+\boldsymbol{\eta}_{i}\right) \delta\left(\dot{\boldsymbol{p}}_{i}+\partial_{\boldsymbol{r}_{i}}U+\gamma_{pr}\boldsymbol{p}_{i}-\gamma_{dr}\kappa \boldsymbol{d}_{i}-\boldsymbol{\chi}_{i}-p_{i}\boldsymbol{\zeta}_{i}\right)
\end{align*}

The above leads to the following coupled Langevin-type equations
\begin{align} \label{eq:ActiveRotor_S}
L_{i}= & I\dot{\theta}_{i},\\
\dot{L}_{i}= & \gamma_{dd}\sum_{j}\ell(r_{ij})\sin(\theta_{j}-\theta_{i})+\varphi_i,\\
m\dot{\boldsymbol{r}_{i}}= & \boldsymbol{p}_{i}+m\boldsymbol{\eta}_{i},\\
\dot{\boldsymbol{p}}_{i}+\gamma_{pr}\boldsymbol{p}_{i}= & -\partial_{\boldsymbol{r}_{i}}U+\gamma_{dr}\kappa\boldsymbol{d}_{i}+\boldsymbol{\chi}_{i}+p_{i}\boldsymbol{\zeta}_{i}.
\end{align}
We treat all the noises above in the It\^o sense, and have redefined  $-\boldsymbol{\eta}_{i}\to\boldsymbol{\eta}_{i}$.
In the above, the sum $\sum_j$ in the second line is cut off by the Gaussian $\ell(r)$ for $r_{ij}\gtrsim r_d$ [Eq.\eqref{eq:gg}]. In the main text, in Eq.\eqref{eq:angle_rotors}, we replace this term by an effective term $\lambda \sum_{j;r_{ij}\leq r_d}\sin(\theta_j-\theta_i)$, where $\lambda$ is the effective alignment strength of the dipoles.

To obtain the dynamics of isolated single-particle from the above equations, e.g., as in Eqs.\eqref{eq:ActiveBrownian}, we further take the low density limit $r_d\ll a$,inter-particle separation, where we can drop the alignment interaction and many-particle interaction in $U(\{\bs{r}_i\})$ in Eqs.\eqref{eq:ActiveRotor_S}. For a single particle, the above dynamics then lead to $I\ddot{\theta}_i=\varphi_i$, which will give rise to super-diffusion of the angular variable $\langle \theta_i^2(t)\rangle\sim t^3$. Thus, to make the angular dynamics diffusive for both single and many-particle cases, in general, we need to introduce damping term $\mu\dot{\theta}_i$ in the dynamics. This can be done by either introducing additional local measurement baths or usual local Caldeira-Leggett-type thermal baths \cite{Caldeira1981_S,Kamenev2011} at $\{\bs{R}\}$, as we discuss below.

\section{Dipoles coupled to local \emph{quasi-thermal} measurement bath and thermal bath}\label{sec:Bath_S}
\subsection{Local measurement bath}
We consider ancilla or bath particles at each $R$ which are continuously measured
weakly by additional detectors at $R$, but without keeping the records.
The particle has canonically conjugate position and momentum (in 2D)
$\hat{\boldsymbol{X}}_{R}$ and $\hat{\boldsymbol{P}}_{R}$ and described by the
Hamiltonian
\begin{subequations}
\begin{align}
\mathcal{H}_{bR}= & \frac{1}{2}\hat{\boldsymbol{P}}_{R}^{2}+\frac{1}{2}\omega_{0}^{2}\hat{\boldsymbol{X}}_{R}^{2}
\end{align}
The particle is coupled to a collective dipole operator
\begin{align}
\hat{\boldsymbol{d}}_{bR}= & \sum_{i}\hat{\boldsymbol{d}}_{i}f_{b}(\hat{\boldsymbol{r}}_{i}-\boldsymbol{R})
\end{align}
 via
\begin{align}
\mathcal{H}_{sbR}= & g\hat{\boldsymbol{d}}_{bR}\cdot\hat{\boldsymbol{X}}_{R}
\end{align}
\end{subequations}
We take $f_{b}(r)=f_p(r)=\exp[-r^{2}/2r_{p}^{2}]$, i.e., same as that of the short-range detectors for momentum measurements in Eq.\eqref{eq:MeasOp_p},
with $r_{p}\ll$ inter-particle separation. Thus the collective dipole operator $\hat{\bs{d}}_{bR}$ here is shorter range than the dipole operator of Eq.\eqref{eq:MeasOp_d}. The bath particle is measured by following our general measurement setup in this work, i.e.,
by coupling to the detector with $(\hat{\boldsymbol{\xi}}_{Rn},\hat{\boldsymbol{\pi}}_{Rn})$
through
\begin{subequations}
\begin{align}
\mathcal{H}_{bdR}(t)= & \sum_{n}\delta(t-n\delta t)\hat{\boldsymbol{X}}_{R}\cdot\hat{\boldsymbol{\pi}}_{Rn}
\end{align}
where the detector is prepared in the state $\psi_{b}(\boldsymbol{\xi}_{Rn})=(\pi\sigma_{b})^{-1/4}\exp(-\boldsymbol{\xi}_{Rn}^{2}/2\sigma_{b})$
at $n\delta t^{-}$ and its position is measured projectively at $n\delta t^{+}$
with outcomes $\boldsymbol{\xi}_{Rn}$. After the measurement, we
apply a feedback
\begin{align}
U_{Rn}= & e^{\mathrm{i}\mu\hat{\boldsymbol{\xi}}_{Rn}\cdot\hat{\boldsymbol{X}}_{R}\delta t/\hbar}\hspace{1em}
\end{align}
\end{subequations} 
After the measurement and feedback we do not keep track of the outcomes.
As a result we can trace over the outcomes. Hence, in the continuous
weak measurement limit $\sigma_{b}\to\infty,\delta t\to0$ with $\Delta_{b}=\sigma_{b}\delta t$
kept finite, the effective action for the dipole due to coupling with the bath can be written as
\begin{subequations}
\begin{align}
e^{\mathrm{i}S_{sb}[\boldsymbol{d}_{bR}]}= & \int\mathcal{D}[\boldsymbol{X},\boldsymbol{\xi}]e^{\mathrm{i}S_{b}[\boldsymbol{X},\boldsymbol{\xi}]/\hbar-(\mathrm{i}/\hbar)\int dt\sum_{s=\pm1}sg\boldsymbol{d}_{bRs}\cdot\boldsymbol{X}_{Rs}}\\
S_{b}= & \int dt\sum_{s}s\left[\frac{1}{2}\dot{\boldsymbol{X}}_{Rs}^{2}-\frac{1}{2}\omega_{0}^{2}\boldsymbol{X}_{Rs}^{2}+\mu\boldsymbol{\xi}_{R}\cdot\dot{\boldsymbol{X}}_{Rs}+\frac{\mathrm{i}s\hbar}{\Delta_{b}}\left(\boldsymbol{\xi}_{R}-\boldsymbol{X}_{Rs}\right)^{2}\right]
\end{align}
\end{subequations}
In the above we have neglected the initial density matrix of the ancilla
particle or the bath, since we are eventually going to look at steady
state at long times. By doing a Keldysh rotation, $\boldsymbol{X}_{Rs}=\boldsymbol{X}_{Rc}+s\boldsymbol{X}_{Rq}$,
$\boldsymbol{d}_{bRs}=\boldsymbol{d}_{bR}+s\boldsymbol{d}_{bRq}$,
we can write the above bath action as
\begin{subequations}
\begin{align}
\frac{\mathrm{i}}{\hbar}S_{b}= & \frac{\mathrm{i}}{2\hbar}\int dtdt'\left(\begin{array}{cc}
\boldsymbol{X}_{Rc}(t) & \boldsymbol{X}_{Rq}(t)\end{array}\right)\cdot2\left[\begin{array}{cc}
\frac{\mathrm{i}\hbar}{\Delta_{b}} & (\mathrm{i}\partial_{t}-\mathrm{i}0^{+})-\omega_{0}^{2}\\
(\mathrm{i}\partial_{t}+\mathrm{i}0^{+})-\omega_{0}^{2} & \frac{\mathrm{i}\hbar}{\Delta_{b}}
\end{array}\right]\delta(t-t')\left(\begin{array}{c}
\boldsymbol{X}_{Rc}(t')\\
\boldsymbol{X}_{Rq}(t')
\end{array}\right)\nonumber \\
 & -\frac{2\mathrm{i}}{\hbar}\int dt\left(\begin{array}{cc}
\boldsymbol{X}_{Rc}(t) & \boldsymbol{X}_{Rq}(t)\end{array}\right)\cdot\left(\begin{array}{c}
\frac{\mathrm{i}\hbar}{\Delta_{b}}\boldsymbol{\xi}_{R}\\
\mu\partial_{t}\boldsymbol{\xi}_{R}
\end{array}\right)-\frac{1}{2\Delta_{b}}\int dt\boldsymbol{\xi}_{R}^{2}
\end{align}
\begin{align}
\sum_{s}sg\boldsymbol{d}_{bRs}\cdot\boldsymbol{X}_{Rs}= & 2(\boldsymbol{d}_{bR}\cdot\boldsymbol{X}_{Rq}+\boldsymbol{d}_{bRq}\cdot\boldsymbol{X}_{Rc})
\end{align}
\end{subequations}

We integrate out the measurement outcomes to obtain
\begin{subequations}
\begin{align}
e^{\mathrm{i}S_{sb}[\boldsymbol{d}_{bR}]/\hbar}= & \int\mathcal{D}\boldsymbol{X}e^{\mathrm{i}S_{b}[\boldsymbol{X}]/\hbar+(1/\hbar)\int dt\sum_{s=\pm1}sg\boldsymbol{d}_{bRs}\cdot\boldsymbol{X}_{Rs}}\\
\frac{\mathrm{i}}{\hbar}S_{b}= & \frac{\mathrm{i}}{2\hbar}\int dtdt'\left(\begin{array}{cc}
\boldsymbol{X}_{Rc}(t) & \boldsymbol{X}_{Rq}(t)\end{array}\right)\cdot D_{b}^{-1}(t,t')\left(\begin{array}{c}
\boldsymbol{X}_{Rc}(t')\\
\boldsymbol{X}_{Rq}(t')
\end{array}\right)\\
D_{b}^{-1}(t,t')= & 2\left[\begin{array}{cc}
0 & (\mathrm{i}\partial_{t}-\mathrm{i}0^{+})^{2}-\mathrm{i}\mu(\mathrm{i}\partial_{t}-\mathrm{i}0^{+})-\omega_{0}^{2}\\
(\mathrm{i}\partial_{t}+\mathrm{i}0^{+})^{2}+\mathrm{i}\mu(\mathrm{i}\partial_{t}+\mathrm{i}0^{+})-\omega_{0}^{2} & \mathrm{i}\left(\frac{\hbar}{\Delta_{b}}-\frac{\mu^{2}\Delta_{b}}{\hbar}\partial_{t}^{2}\right)
\end{array}\right]\delta(t-t')
\end{align}
\end{subequations}

For the long-time steady state, we can extend the time integrals from
$-\infty$ to $\infty$ and use Fourier transform $\boldsymbol{X}_{Rb}(t)=\int_{-\infty}^{\infty}\frac{d\omega}{2\pi}e^{-\mathrm{i}\omega t}\boldsymbol{X}_{R\alpha}(\omega)$
($b=c,q$) to frequency to write the above as
\begin{subequations}
\begin{align}
\frac{\mathrm{i}}{\hbar}S_{b}= & \frac{\mathrm{i}}{2\hbar}\int\frac{d\omega}{2\pi}\left(\begin{array}{cc}
\boldsymbol{X}_{Rc}(-\omega) & \boldsymbol{X}_{Rq}(-\omega)\end{array}\right)\cdot D_{b}^{-1}(\omega)\left(\begin{array}{c}
\boldsymbol{X}_{Rc}(\omega)\\
\boldsymbol{X}_{Rq}(\omega)
\end{array}\right)\\
D_{b}^{-1}(\omega)= & 2\left[\begin{array}{cc}
0 & (\omega-\mathrm{i}0^{+})^{2}-\mathrm{i}\mu(\omega-\mathrm{i}0^{+})-\omega_{0}^{2}\\
(\omega+\mathrm{i}0^{+})^{2}+\mathrm{i}\mu(\omega+\mathrm{i}0^{+})-\omega_{0}^{2} & \mathrm{i}\left(\frac{\hbar}{\Delta_{b}}+\frac{\mu^{2}\Delta_{b}}{\hbar}\omega^{2}\right)
\end{array}\right]\delta(t-t')
\end{align}
\end{subequations}
We now integrate out the $\boldsymbol{X}$ to obtain the effective
action for dipole due to its coupling with the measurement bath
\begin{subequations}
\begin{align}
\frac{\mathrm{i}}{\hbar}S_{sb}[\boldsymbol{d}_{bR}]= & \frac{\mathrm{i}}{2\hbar}\int dtdt'\left(\begin{array}{cc}
\boldsymbol{d}_{bR}(t) & \boldsymbol{d}_{bRq}(t)\end{array}\right)\cdot\mathcal{D}_{b}^{-1}(t,t')\left(\begin{array}{c}
\boldsymbol{d}_{bR}(t')\\
\boldsymbol{d}_{bRq}(t')
\end{array}\right)\\
\mathcal{D}_{b}^{-1}(\omega)=g^{2} & \left[\begin{array}{cc}
0 & -\frac{1}{2}\frac{1}{\omega^{2}-\mathrm{i}\mu\omega-\omega_{0}^{2}}\\
-\frac{1}{2}\frac{1}{\omega^{2}+\mathrm{i}\mu\omega-\omega_{0}^{2}} & \frac{\mathrm{i}}{2}\frac{\left(\frac{\hbar}{\Delta_{b}}+\frac{\mu^{2}\Delta_{b}}{\hbar}\omega^{2}\right)}{(\omega^{2}-\omega_{0}^{2})^{2}+\mu^{2}\omega^{2}}
\end{array}\right] \label{eq:InverseBathProp_S}
\end{align}
From the above, we define the retarded and advanced functions
\begin{equation}
D^{R/A}(\omega)=\frac{1}{\omega^{2}\pm i\mu\omega-\omega_{0}^{2}},\qquad c\equiv1-\frac{\mu^{2}}{\omega_{0}^{2}}.
\end{equation}
\end{subequations}

We now assume that the characteristic frequency of the variation of the dipole field $\boldsymbol{d}_{bR}(t)$ is much slower than $\mathrm{min}(\omega_{0},\omega_{0}^{2}/\mu)$, i.e., the ancilla particle or the bath has much faster time scale of the dynamics. In this limit, we can expand
\begin{subequations}
\begin{equation}
D^{R/A}(\omega)=-\frac{1}{\omega_{0}^{2}}\mp\frac{i\mu}{\omega_{0}^{4}}\omega-\frac{c}{\omega_{0}^{4}}\omega^{2}\mp\frac{i\mu(1+c)}{\omega_{0}^{6}}\omega^{3}+O(\omega^{4}).\label{eq:DRA}
\end{equation}
These are convergent series for $\omega\ll\mathrm{min}(\omega_{0},\omega_{0}^{2}/\mu)$. Similarly 
for the Keldysh component in Eq.\eqref{eq:InverseBathProp_S}, with $N(\omega)=\hbar/\Delta_b+(\mu^2 \Delta_b/\hbar) \omega^2$,
\begin{equation}
\frac{i}{2}\frac{N(\omega)}{(\omega^{2}-\omega_{0}^{2})^{2}+\mu^{2}\omega^{2}}=\frac{i}{2\omega_{0}^{4}}\left[\frac{\hbar}{\Delta_{b}}+\tilde{N}_{2}\omega^{2}+O(\omega^{4})\right],\label{eq:DK}
\end{equation}
with 
\begin{equation}
\tilde{N}_{2}\equiv\frac{\mu^{2}\Delta_{b}}{\hbar}+\left(2-\frac{\mu^{2}}{\omega_{0}^{2}}\right)\frac{\hbar}{\Delta_{b}\omega_{0}^{2}}.\label{eq:N2}
\end{equation}
\end{subequations}

We further define a frequency scale
\begin{align*}
\omega_{sc}= & \frac{\hbar}{\mu\Delta_{b}}
\end{align*}
 In the semiclassical limit we scale $\Delta_{b}\propto\hbar^{2}$.
As a result $\omega_{sc}$ becomes large in this limit. Thus for $\omega\ll\omega_{sc},\mathrm{min}(\omega_{0},\omega_{0}^{2}/\mu)$,
we can approximate
\begin{equation}
\frac{i}{2}\frac{N(\omega)}{(\omega^{2}-\omega_{0}^{2})^{2}+\mu^{2}\omega^{2}}\overset{\hbar\to0}{\simeq}\frac{i}{2\omega_{0}^{4}}\frac{\hbar}{\Delta_{b}}\label{eq:DK-1}
\end{equation}

For each entry $K$ of $\mathcal{D}_{b}^{-1}$ we write $(Kf)(t)=\int dt'\,K(t-t')\,f(t')$
for a function $f(t)$ which varying slowly with frequency $\mathrm{min}(\omega_0,\omega_0^2/\mu)$ and substitute $\omega\to i\partial_{t}$ in Eqs.~\eqref{eq:DRA}
and \eqref{eq:DK}. 
\begin{subequations}
\begin{align}
\text{Retarded:}\quad & \frac{g^{2}}{2\omega_{0}^{2}}\left[f-\frac{\mu}{\omega_{0}^{2}}\dot{f}-\frac{c}{\omega_{0}^{2}}\ddot{f}+\frac{\mu(1+c)}{\omega_{0}^{4}}\dddot{f}+\dots\right],\\[1ex]
\text{Advanced:}\quad & \frac{g^{2}}{2\omega_{0}^{2}}\left[f+\frac{\mu}{\omega_{0}^{2}}\dot{f}-\frac{c}{\omega_{0}^{2}}\ddot{f}-\frac{\mu(1+c)}{\omega_{0}^{4}}\,\dddot{f}+\dots\right],\\[1ex]
\text{Keldysh:}\quad & \frac{ig^{2}}{2\omega_{0}^{4}}\left[\frac{\hbar}{\Delta_{b}}f-\tilde{N}_{2}\ddot{f}+O(\partial_{t}^{4}f)\right],\\[1ex]
\end{align}
\end{subequations}
Thus, up to second order in derivatives, we get
\begin{equation}
\mathcal{D}_{b}^{-1}(t-t')\simeq\frac{g^{2}}{2\omega_{0}^{2}}\begin{bmatrix}0 & 1+\dfrac{\mu}{\omega_{0}^{2}}(\mathrm{i}\partial_{t}-\mathrm{i}0^{+})+\dfrac{c}{\omega_{0}^{2}}(\mathrm{i}\partial_{t}-\mathrm{i}0^{+})^{2}\\[3ex]
1-\dfrac{\mu}{\omega_{0}^{2}}(\mathrm{i}\partial_{t}+\mathrm{i}0^{+})+\dfrac{c}{\omega_{0}^{2}}(\mathrm{i}\partial_{t}+\mathrm{i}0^{+})^{2} & \dfrac{i}{\omega_{0}^{2}}\left(\dfrac{\hbar}{\Delta_{b}}-\tilde{N}_{2}\partial_{t}^{2}\right)
\end{bmatrix}\delta(t-t').\label{eq:local}
\end{equation}
Finally we obtain a local action for the dipole field due to the measurement
bath
\begin{subequations}
\begin{equation}
\frac{\mathrm{i}}{\hbar}S_{sb}[\boldsymbol{d}_{bR}]=\frac{\mathrm{i}}{2\hbar}\int dtdt'\left(\begin{array}{cc}
\boldsymbol{d}_{bR}(t) & \boldsymbol{d}_{bRq}(t)\end{array}\right)\cdot\mathcal{D}_{b}^{-1}(t,t')\left(\begin{array}{c}
\boldsymbol{d}_{bR}(t')\\
\boldsymbol{d}_{bRq}(t')
\end{array}\right)
\end{equation}
\begin{equation}
S_{sb}\simeq\frac{g^{2}}{2\hbar\omega_{0}^{2}}\int dt\boldsymbol{d}_{bRq}\cdot\left[1-\frac{\mu}{\omega_{0}^{2}}\partial_{t}-\frac{c}{\omega_{0}^{2}}\partial_{t}^{2}\right]\boldsymbol{d}_{bR}+\;\frac{ig^{2}}{4\hbar\omega_{0}^{4}}\int dt\left[\frac{\hbar}{\Delta_{b}}\boldsymbol{d}_{bRq}^{2}+\tilde{N}_{2}(\partial_{t}\boldsymbol{d}_{bRq})^{2}\right].
\end{equation}
\end{subequations}
Thus, in the semiclassical and high-frequency limit $\omega\ll\omega_{sc},\mathrm{min}(\omega_{0},\omega_{0}^{2}/\mu)$,
we get
\begin{equation}
\frac{S_{sb}}{\hbar}\simeq\frac{g^{2}}{2\hbar\omega_{0}^{2}}\int dt\boldsymbol{d}_{bRq}\cdot\left[1-\frac{\mu}{\omega_{0}^{2}}\partial_{t}\right]\boldsymbol{d}_{bR}+\;\frac{ig^{2}}{4\hbar\omega_{0}^{4}}\int dt\frac{\hbar}{\Delta_{b}}\boldsymbol{d}_{bRq}^{2}.
\end{equation}
In the semiclassical limit, we further scale $\boldsymbol{d}_{bRq}/\hbar\to\boldsymbol{d}_{bRq}$,
$\Delta_{b}/\hbar^{2}\to\Delta_{b}$ to obtain
\begin{align}
\frac{S_{sb}}{\hbar}&\simeq\frac{g^{2}}{2\omega_{0}^{2}}\int dt\boldsymbol{d}_{bRq}\cdot\left[1-\frac{\mu}{\omega_{0}^{2}}\partial_{t}\right]\boldsymbol{d}_{bR}+\;\frac{ig^{2}}{4\omega_{0}^{4}}\int dt\frac{1}{\Delta_{b}}\boldsymbol{d}_{bRq}^{2} \nonumber \\
 &= 2\int dt\left[\gamma_{b}\boldsymbol{d}_{bRq}\cdot\boldsymbol{d}_{bR}-\mu\boldsymbol{d}_{bRq}\cdot\dot{\boldsymbol{d}}_{bR}+\frac{\mathrm{i}}{2\Delta_{b}}\boldsymbol{d}_{bRq}^{2}\right], \label{eq:MeasBathAction_Dipole}
\end{align}
where
\begin{align*}
\gamma_{b}= \frac{g^{2}}{4\omega_{0}^{2}}, ~~~~
\frac{g^{2}\mu}{4\omega_{0}^{4}}\to \mu,~~~~
\frac{g^{2}}{4\omega_{0}^{4}\Delta_{b}}\to \frac{1}{\Delta_{b}}
\end{align*}
We introduce the Hubbard--Stratonovich noise field
\begin{align}
e^{-\frac{1}{\Delta_{b}}\int dt\boldsymbol{d}_{bRq}^{2}}\propto & \int\mathcal{D}\boldsymbol{\eta}_{bR}e^{\int dt[-\Delta_{b}\boldsymbol{\eta}_{bR}^{2}+2\mathrm{i}\boldsymbol{\eta}_{bR}\cdot\boldsymbol{d}_{bRq}]} \label{eq:MeasBath_Noise}
\end{align}
We now show that similar bath-induced action for the dipoles can be obtained through a local thermal bath.

\subsection{Local thermal bath}

We now consider a collections of oscillators $\{\boldsymbol{X}_{\alpha R},\boldsymbol{P}_{\alpha R}\}$
in thermal equilibrium at temperature $T$ at $R$, described by the Hamiltonian
\begin{subequations}
\begin{align}
\mathcal{H}_{bR}= & \frac{1}{2}\sum_{\alpha}\hat{\boldsymbol{P}}_{\alpha R}^{2}+\frac{1}{2}\sum_{\alpha}\omega_{\alpha}^{2}\hat{\boldsymbol{X}}_{\alpha R}^{2}.
\end{align}
Like in the case of the measurement bath above, the bath oscillators are coupled with the dipole operator
\begin{align}
\boldsymbol{d}_{bR}= & \sum_{i}\hat{\boldsymbol{d}}_{i}f_{b}(\hat{\boldsymbol{r}}_{i}-\boldsymbol{R})
\end{align}
 via
\begin{align}
\mathcal{H}_{sbR}= & \sum_{\alpha}g_{\alpha}\hat{\boldsymbol{d}}_{bR}\cdot\hat{\boldsymbol{X}}_{\alpha R}
\end{align}
\end{subequations}
with $f_{b}(x)=f_p(x)=\exp[-x^{2}/2r_{p}^{2}]$ and $r_{p}\ll a$ inter-particle separation. The effective action for
the dipole field can be written as
\begin{subequations}
\begin{align}
e^{\mathrm{i}S_{sb}[\boldsymbol{d}_{bR}]}= & \int\mathcal{D}[\boldsymbol{X}]e^{\mathrm{i}S_{b}[\boldsymbol{X},\boldsymbol{\xi}]/\hbar-(\mathrm{i}/\hbar)\int dt\sum_{\alpha,s=\pm1}sg_{\alpha}\boldsymbol{d}_{bRs}\cdot\boldsymbol{X}_{\alpha Rs}}\\
S_{b}= & \int dt\sum_{\alpha s}s\left[\frac{1}{2}\dot{\boldsymbol{X}}_{\alpha Rs}^{2}-\frac{1}{2}\omega_{\alpha}^{2}\boldsymbol{X}_{\alpha Rs}^{2}\right]
\end{align}
In the above, we have incorporated the thermal initial condition
by doing a Keldysh rotation, $\boldsymbol{X}_{\alpha Rs}=\boldsymbol{X}_{\alpha Rc}+s\boldsymbol{X}_{\alpha Rq}$,
$\boldsymbol{d}_{bRs}=\boldsymbol{d}_{bR}+s\boldsymbol{d}_{bRq}$, so that
we can write the above bath action as
\begin{align}
\frac{\mathrm{i}}{\hbar}S_{b}= & \frac{\mathrm{i}}{2\hbar}\int dtdt'\sum_{\alpha}\left(\begin{array}{cc}
\boldsymbol{X}_{\alpha Rc}(t) & \boldsymbol{X}_{\alpha Rq}(t)\end{array}\right)\cdot D_{\alpha}^{-1}(t,t')\left(\begin{array}{c}
\boldsymbol{X}_{\alpha Rc}(t')\\
\boldsymbol{X}_{\alpha Rq}(t')
\end{array}\right) \\
\sum_{\alpha s}sg_{\alpha}\boldsymbol{d}_{bRs}\cdot\boldsymbol{X}_{\alpha Rs}= & 2\sum_{\alpha}g_{\alpha}(\boldsymbol{d}_{bR}\cdot\boldsymbol{X}_{\alpha Rq}+\boldsymbol{d}_{bRq}\cdot\boldsymbol{X}_{\alpha Rc})\\
D_{\alpha}^{-1}= & \left[\begin{array}{cc}
0 & (D_{\alpha}^{A})^{-1}\\
(D_{\alpha}^{R})^{-1} & (D_{\alpha}^{-1})^{K}
\end{array}\right],~~~~D_{\alpha}= \left[\begin{array}{cc}
D_{\alpha}^{K} & D_{\alpha}^{R}\\
D_{\alpha}^{A} & 0
\end{array}\right]\\
D_{\alpha}^{R(A)}(\omega)= & \frac{1}{2}\frac{1}{(\omega\pm\mathrm{i}0^{+})^{2}-\omega_{\alpha}^{2}},~~~~
D_{\alpha}^{K}(\omega)=  \coth\left(\frac{\omega}{2T}\right)\left[D_{\alpha}^{R}(\omega)-D_{\alpha}^{A}(\omega)\right]
\end{align}
\end{subequations}
We now integrate out the $\boldsymbol{X}$ to obtain the effective
action for dipole due to its coupling with the measurement bath
\begin{subequations}
\begin{align}
\frac{\mathrm{i}}{\hbar}S_{sb}[\boldsymbol{d}_{bR}]= & \frac{\mathrm{i}}{2\hbar}\int dtdt'\left(\begin{array}{cc}
\boldsymbol{d}_{bR}(t) & \boldsymbol{d}_{bRq}(t)\end{array}\right)\cdot\mathcal{D}_{b}^{-1}(t,t')\left(\begin{array}{c}
\boldsymbol{d}_{bR}(t')\\
\boldsymbol{d}_{bRq}(t')
\end{array}\right)\\
\mathcal{D}_{b}^{-1}(\omega)= & \left[\begin{array}{cc}
0 & -\frac{1}{2}\sum_{\alpha}\frac{g_{\alpha}^{2}}{(\omega-\mathrm{i}0^{+})-\omega_{\alpha}^{2}}\\
-\frac{1}{2}\sum_{\alpha}\frac{g_{\alpha}^{2}}{(\omega+\mathrm{i}0^{+})-\omega_{\alpha}^{2}} & (\mathcal{D}_{b}^{-1})^{K}(\omega)
\end{array}\right]\\
(\mathcal{D}_{b}^{-1})^{R(A)}(\omega)= & -\frac{1}{2}\sum_{\alpha}\frac{g_{\alpha}^{2}}{(\omega\pm\mathrm{i}0^{+})-\omega_{\alpha}^{2}}=\int\frac{d\epsilon}{2\pi}\frac{\epsilon J(\epsilon)}{\epsilon^{2}-(\omega\pm\mathrm{i}0^{+})^{2}}\\
J(\epsilon)= & \pi\sum_{\alpha}\frac{g_{\alpha}^{2}}{\omega_{\alpha}}\delta(\epsilon-\omega_{\alpha})
\end{align}
We take a Ohmic bath spectral function \cite{Kamenev2011} 
\begin{align}
J(\epsilon)= & 4\mu\epsilon\theta(\omega_{c}-|\epsilon|)
\end{align}
where $\omega_{c}$ is frequency cutoff. As a result we get,
\begin{align}
(\mathcal{D}_{b}^{-1})^{R(A)}(\omega)\simeq & \pm2\mathrm{i}\mu\omega+\mathrm{const.},~~~~(\mathcal{D}_{b}^{-1})^{K}(\omega)=  4\mathrm{i}\mu\omega\coth\left(\frac{\omega}{2T}\right)\\
(\mathcal{D}_{b}^{-1})^{K}(t,t')= & 4\mathrm{i}\mu\left[(2T+C)\delta(t-t')-\frac{\pi T^{2}}{\sinh^{2}[\pi T(t-t')]}\right],~~~~C=  \int dt\frac{\pi T^{2}}{\sinh^{2}[\pi Tt]}
\end{align}
The above leads to the standard non-local action \cite{Kamenev2011}
\begin{align}
S_{sb}[\boldsymbol{d}_{bR}]= & 2\int dt\left[-\mu\boldsymbol{d}_{bRq}\cdot\dot{\boldsymbol{d}}_{bR}+\mathrm{i}2\mu T\boldsymbol{d}_{bRq}^{2}+\frac{\pi T^{2}}{2}\int dt'\frac{(\boldsymbol{d}_{bRq}(t)-\boldsymbol{d}_{bRq}(t'))^{2}}{\sinh^{2}[\pi T(t-t')]}\right]
\end{align}
Taking semiclassical or high-temperature limit
\begin{align}
S_{sb}[\boldsymbol{d}_{bR}]= & 2\int dt\left[-\mu\boldsymbol{d}_{bRq}\cdot\dot{\boldsymbol{d}}_{bR}+2\mathrm{i}\mu T\boldsymbol{d}_{bRq}^{2}\right] \label{eq:ThermalBathAction_Dipole}
\end{align}
\end{subequations}
We again introduce the Hubbard--Stratonovich noise field
\begin{align}
e^{-\frac{1}{\Delta_{b}}\int dt\boldsymbol{d}_{bRq}^{2}}\propto & \int\mathcal{D}\boldsymbol{\eta}_{bR}e^{\int dt[-\Delta_{b}\boldsymbol{\eta}_{bR}^{2}+2\mathrm{i}\boldsymbol{\eta}_{bR}\cdot\boldsymbol{d}_{bRq}]},~~~~\frac{1}{\Delta_{b}}=  4\mu T
\end{align}

\subsection{Semiclassical dynamics of monitored dipolar particles with bath}

We add the action [Eq.\eqref{eq:MeasBathAction_Dipole}] of the dipole field at each $R$ due to coupling
with the local baths at $R$ to Eq.~\eqref{eq:SK_Z_Rotor} 
\begin{subequations}
\begin{align}
Z\propto & \int\mathcal{D}[\boldsymbol{r},\boldsymbol{p},\theta,L,\xi]\mathcal{D}[\boldsymbol{\eta}_{pR},\boldsymbol{\eta}_{dR},\boldsymbol{\eta}_{bR}]e^{-\sum_{R}\left[\Delta_{p}\int dt\boldsymbol{\eta}_{pR}^{2}+\Delta_{d}\int dt\boldsymbol{\eta}_{dR}^{2}+\Delta_{b}\int dt\boldsymbol{\eta}_{bR}^{2}\right]}e^{\frac{\mathrm{i}}{\hbar}S[\boldsymbol{r},\boldsymbol{p},\theta,L,\eta]}\label{eq:SK_Z_Rotor-1}
\end{align}
with the modified action
\begin{align}
\frac{S}{\hbar}= & 2\int dt\left[\sum_{i}\left(-\frac{1}{I}L_{i}L_{iq}-\frac{1}{m}\boldsymbol{p}_{i}\cdot\boldsymbol{p}_{iq} +\dot{\theta}_{i}L_{iq}-\dot{L}_{i}\theta_{iq}+\dot{\boldsymbol{r}}_{i}\cdot\boldsymbol{p}_{iq}-\dot{\boldsymbol{p}}_{i}\cdot\boldsymbol{r}_{iq}-\partial_{\boldsymbol{r}_{i}}U\cdot\boldsymbol{r}_{iq}\right)\right.\nonumber \\
 & +\sum_{R}\left(-\gamma_{pr}\boldsymbol{\xi}_{pR}\cdot\boldsymbol{r}_{Rq}+\gamma_{dr}\boldsymbol{\xi}_{dR}\cdot\boldsymbol{r}_{Rq}+\gamma_{dd}\boldsymbol{\xi}_{dR}\cdot\boldsymbol{d}_{Rq}+\boldsymbol{\eta}_{pR}\cdot\boldsymbol{p}_{Rq}+\boldsymbol{\eta}_{dR}\cdot\boldsymbol{d}_{Rq}\right.\nonumber\\
 &\left.\left.+\gamma_{b}\boldsymbol{d}_{bRq}\cdot\boldsymbol{d}_{bR}-\mu\boldsymbol{d}_{bRq}\cdot\dot{\boldsymbol{d}}_{bR}+\boldsymbol{\eta}_{bR}\cdot\boldsymbol{d}_{bRq}\right)\right]\label{eq:SK_Action_Bath}\\
d_{bR}^{x}= & \sum_{i}\cos\theta_{i}f(\boldsymbol{r}_{i}-\boldsymbol{R}),\hspace{1em}d_{bRq}^{x}=\sum_{i}\left(-f(\boldsymbol{r}_{i}-\boldsymbol{R})\sin\theta_{i}\theta_{iq}+\cos\theta_{i}\boldsymbol{r}_{iq}\cdot\partial_{\boldsymbol{r}_{i}}f(\boldsymbol{r}_{i}-\boldsymbol{R})\right)\\
d_{bR}^{y}= & \sum_{i}\sin\theta_{i}f(\boldsymbol{r}_{i}-\boldsymbol{R}),\hspace{1em}d_{bRq}^{y}=\sum_{i}\left(f(\boldsymbol{r}_{i}-\boldsymbol{R})\cos\theta_{i}\theta_{iq}+\sin\theta_{i}\boldsymbol{r}_{iq}\cdot\partial_{\boldsymbol{r}_{i}}f(\boldsymbol{r}_{i}-\boldsymbol{R})\right)
\end{align}
\end{subequations}
As earlier, using Eq.\eqref{eq:ff}, we get
\begin{align*}
\sum_{R}\boldsymbol{d}_{bR}\cdot\boldsymbol{d}_{bRq}
\approx & \pi\sum_{ij}\delta_{ij}\sin(\theta_{j}-\theta_{i})\theta_{iq}-\frac{\pi}{2r_{d}^{2}}\sum_{ij}(\boldsymbol{d}_{i}\cdot\boldsymbol{d}_{j})\delta_{ij}\boldsymbol{r}_{ij}\cdot\boldsymbol{r}_{iq}= 0\\
\sum_{R}\dot{\boldsymbol{d}}_{bR}\cdot\boldsymbol{d}_{bRq}
\approx & \pi\sum_{ij}\delta_{ij}\cos(\theta_{j}-\theta_{i})\dot{\theta}_{j}\theta_{iq}+\frac{\pi}{2r_{d}^{2}}\sum_{ij}\sin(\theta_{i}-\theta_{j})\delta_{ij}\boldsymbol{r}_{ij}\cdot\boldsymbol{r}_{iq}\approx \dot{\theta}_{i}\theta_{iq}
\end{align*}
For the additional noise term in Eq.\eqref{eq:SK_Action_Bath},
\begin{align*}
\sum_{R}\boldsymbol{\eta}_{bR}\cdot\boldsymbol{d}_{bRq}
\simeq & \sum_{i}\left[\left(-\sin\theta_{i}\varphi_{bi}^{x}+\cos\theta_{i}\varphi_{bi}^{y}\right)\theta_{iq}+\boldsymbol{\chi}_{bi}\cdot\boldsymbol{r}_{iq}\right]\\
\boldsymbol{\varphi}_{bi}\equiv & \sum_{R}f(\boldsymbol{r}_{i}-\boldsymbol{R})\boldsymbol{\eta}_{bR},~~~~\boldsymbol{\chi}_{bi}\equiv  \sum_{R}\partial_{\boldsymbol{r}_{i}}f(\boldsymbol{r}_{i}-\boldsymbol{R})\left(\boldsymbol{d}_{i}\cdot\boldsymbol{\eta}_{bR}\right)
\end{align*}
where,
\begin{align*}
\langle\varphi_{bi}^{\mu}(t)\varphi_{bj}^{\nu}(t')\rangle
\approx & \frac{\pi}{2\Delta_{b}}\delta(t-t')\delta_{ij}\delta^{\mu\nu},~~~~
\langle\chi_{bi}^{\mu}(t)\chi_{bj}^{\nu}(t')\rangle
\approx \frac{\pi}{4\Delta_{b}r_{d}^{2}}\delta^{\mu\nu}\delta_{ij}\delta(t-t'),~~~~
\langle\chi_{bi}^{\mu}(t)\varphi_{bj}^{\nu}(t')\rangle \approx  0
\end{align*}

Thus we get
\begin{align*}
\frac{S}{\hbar}\simeq  & 2\int dt\left[\sum_{i}\left(-\frac{1}{I}L_{i}L_{iq}-\frac{1}{m}\boldsymbol{p}_{i}\cdot\boldsymbol{p}_{iq} +\dot{\theta}_{i}L_{iq}-\dot{L}_{i}\theta_{iq}+\dot{\boldsymbol{r}}_{i}\cdot\boldsymbol{p}_{iq}-\dot{\boldsymbol{p}}_{i}\cdot\boldsymbol{r}_{iq}-\partial_{\boldsymbol{r}_{i}}U\cdot\boldsymbol{r}_{iq}\right)\right.\\
 & +\sum_{i}\left(-\gamma_{pr}\boldsymbol{p}_{i}\cdot\boldsymbol{r}_{iq}+\gamma_{dr}\kappa\boldsymbol{d}_{i}\cdot\boldsymbol{r}_{iq}+\gamma_{dd}\sum_{j}\ell(\boldsymbol{r}_{i}-\boldsymbol{r}_{j})\sin(\theta_{j}-\theta_{i})\theta_{iq}\right.\\
 &\left.\left. -\mu\dot{\theta}_{i}\theta_{iq}+\boldsymbol{\eta}_{i}\cdot\boldsymbol{p}_{iq}+p_{i}\boldsymbol{\zeta_{i}}\cdot\boldsymbol{r}_{iq}+\tilde{\varphi}_i\theta_{iq}+\tilde{\chi}_i\cdot\boldsymbol{r}_{iq}\right)\right]\\
\tilde{\boldsymbol{\varphi}}_{i}= & \boldsymbol{\varphi}_{i}+\boldsymbol{\varphi}_{bi}\\
\tilde{\boldsymbol{\chi}}_{i}= & \boldsymbol{\chi}_{i}+\boldsymbol{\chi}_{bi}
\end{align*}
The same form of the action is obtained due to the bath-induced action of Eq.\eqref{eq:ThermalBathAction_Dipole} of the dipole due to thermal bath.
As a result, integrating out the quantum components of the fields in Eq.\eqref{eq:SK_Z_Rotor-1}, we get the following Langevin equations, modified from Eq.\eqref{eq:ActiveRotor_S},
\begin{align*}
I\ddot{\theta}_{i}+\mu\dot{\theta}_{i}= & \gamma_{dd}\sum_{j}\ell(r_{ij})\sin(\theta_{j}-\theta_{i})+\tilde{\varphi}_i\\
m\dot{\boldsymbol{r}_{i}}= & \boldsymbol{p}_{i}+m\boldsymbol{\eta}_{i}\\
\dot{\boldsymbol{p}}_{i}+\gamma_{pr}\boldsymbol{p}_{i}= & -\partial_{\boldsymbol{r}_{i}}U+\gamma_{dr}\kappa\boldsymbol{d}_i+\tilde{\boldsymbol{\chi}}_{i}+p_{i}\boldsymbol{\zeta}_{i}\\
\langle\tilde{\varphi}_{i}^{\mu}(t)\tilde{\varphi}_{j}^{\nu}(t')\rangle\approx & \frac{\pi}{2}\left(\frac{1}{\Delta_{d}}+\frac{1}{\Delta_{b}}\right)\delta_{ij}\delta^{\mu\nu}\delta(t-t')\\
\langle\tilde{\chi}_{i}^{\mu}(t)\tilde{\chi}_{j}^{\nu}(t')\rangle\approx & \frac{\pi}{4}\left(\frac{1}{\Delta_{d}r_{l}^{2}}+\frac{1}{\Delta_{b}r_{d}^{2}}\right)\delta^{\mu\nu}\delta_{ij}\delta(t-t')\\
\langle\tilde{\chi}_{i}^{\mu}(t)\tilde{\varphi}_{j}^{\nu}(t')\rangle\approx0,
\end{align*}
where the other noises $\bs{\eta}_i$ and $\bs{\zeta}_i$ remain unchanged from that of Eqs.\eqref{eq:ActiveRotor_S}. The above lead to Eqs.\eqref{eq:ActiveRotor} of the main text. 

Similarly, in the single-particle limit, $r_{d}\ll a$ inter-particle separation, neglecting the inertial term for $\theta_i$ in the overdamped limit, we get $\mu \dot{\theta}_i=\tilde{\varphi}_i$. This leads to diffusive angular variable, $\langle \theta_i^2(t)\rangle \sim t$ and the active Brownian dynamics of Eqs.\eqref{eq:ActiveBrownian} in the main text.


\section{Single active rotor: exact moments and mean-squared displacement}\label{sec:SingleRotor_S}

In this section we consider the single-particle limit of Eqs.~\eqref{eq:ActiveBrownian}, i.e., a non-interacting
particle ($U=0$, $\lambda=0$) with the inertial term in the angular equation neglected. With the noise correlations of
Eqs.~\eqref{eq:Noise_eta}--\eqref{eq:Noise_chi}, it is convenient to introduce the momentum diffusion constants
\begin{align}
D_\chi\equiv c\,\mu^2D_r,\qquad D_\zeta\equiv b\,D,
\label{eq:S_Dchi_Dzeta}
\end{align}
such that $\langle\chi^\alpha(t)\chi^\beta(t')\rangle=2D_\chi\delta_{\alpha\beta}\delta(t-t')$ and $\langle\zeta^\alpha(t)\zeta^\beta(t')\rangle=2D_\zeta\delta_{\alpha\beta}\delta(t-t')$.
Note that the microscopic model ties the noise strengths together: the momentum noise $\bs{\chi}$ and the rotational
noise $\varphi$ both originate from the dipole measurements, and $\bs{\eta}$ and $\bs{\zeta}$ from the momentum measurements. A
change of $D_r$ therefore also changes the additive momentum noise, $D_\chi=c\mu^2D_r$ ($=D_r/2$ for $r_d=1$, $\mu=1$). With
all noises independent, and the multiplicative noise interpreted in the It\^o sense, the dynamics reads
\begin{align}
d\bs{r}=\bs{p}\,dt+\sqrt{2D}\,d\bs{W}^\eta,\qquad
d\bs{p}=(-\gamma\bs{p}+\kappa\bs{d})\,dt+\sqrt{2D_\chi}\,d\bs{W}^\chi+\sqrt{2D_\zeta}\,p\,d\bs{W}^\zeta,\qquad
d\theta=\sqrt{2D_r}\,dW^\varphi,
\label{eq:S_SingleRotor}
\end{align}
where $\bs{d}=(\cos\theta,\sin\theta)$, $p=|\bs{p}|$ and the $W$'s are independent standard Wiener processes. We set $m=1$
and use the shorthand $\bar\gamma\equiv\gamma+D_r$.

\subsection{Dipole orientation}
The angle performs free Brownian motion, $\theta(t)=\theta_0+\sqrt{2D_r}\,W^\varphi(t)$. Since $\langle e^{\ci X}\rangle=e^{-\langle X^2\rangle/2}$
for a centred Gaussian variable $X$,
\begin{align}
\langle\bs{d}(t)\rangle=\bs{d}_0\,e^{-D_rt},\qquad \langle\bs{d}(t)\cdot\bs{d}(s)\rangle=e^{-D_r|t-s|}.
\label{eq:S_DipoleCorr}
\end{align}
The dipole thus decorrelates on the time scale $1/D_r$, and $\kappa\bs{d}$ acts as a self-propulsion force of constant
magnitude and randomly rotating direction.

\subsection{Moments of the momentum}
Although the multiplicative noise $\sqrt{2D_\zeta}\,p\,d\bs{W}^\zeta$ is non-linear in two dimensions (no closed-form solution of
Eq.~\eqref{eq:S_SingleRotor} exists for $D_\zeta>0$), all polynomial moments obey closed linear equations, because the drift is
linear in $\bs{p}$ and the momentum diffusion matrix, $2(D_\chi+D_\zeta p^2)\mathbbm{1}$, is quadratic. Averaging
Eq.~\eqref{eq:S_SingleRotor} and using Eq.~\eqref{eq:S_DipoleCorr} gives the mean momentum
\begin{align}
\langle\bs{p}(t)\rangle=\bs{p}_0e^{-\gamma t}+\frac{\kappa\,\bs{d}_0}{\gamma-D_r}\left(e^{-D_rt}-e^{-\gamma t}\right).
\end{align}
The alignment between momentum and dipole, $C=\langle\bs{p}\cdot\bs{d}\rangle$, follows from It\^o's product rule,
$d(\bs{p}\cdot\bs{d})=\bs{d}\cdot d\bs{p}+\bs{p}\cdot d\bs{d}$ (the cross term vanishes since the noises are independent), with
$d\bs{d}=\bs{d}_\perp d\theta-D_r\bs{d}\,dt$:
\begin{align}
\dot C=\kappa-\bar\gamma\,C\quad\Rightarrow\quad C(t)=C_\infty+(C_0-C_\infty)e^{-\bar\gamma t},\qquad C_\infty=\frac{\kappa}{\gamma+D_r}.
\label{eq:S_C}
\end{align}
For the second moment $M=\langle p^2\rangle$, It\^o's formula with $(d\bs{p})^2=4(D_\chi+D_\zeta p^2)\,dt$ gives
\begin{align}
\dot M=-2(\gamma-2D_\zeta)M+2\kappa C+4D_\chi,\qquad
M_\infty=\frac{2D_\chi+\kappa C_\infty}{\gamma-2D_\zeta}=\frac{2D_\chi+\kappa^2/(\gamma+D_r)}{\gamma-2D_\zeta},
\label{eq:S_M}
\end{align}
with the explicit solution $M(t)=M_\infty+Ae^{-\bar\gamma t}+(M_0-M_\infty-A)e^{-2(\gamma-2D_\zeta)t}$, $A=2\kappa(C_0-C_\infty)/(2\gamma-4D_\zeta-\bar\gamma)$.
The stationary value is finite only for $\gamma>2D_\zeta$: the multiplicative noise makes the momentum distribution heavy
tailed (Sec.~\ref{sec:SteadyState_S}). Similarly, $X=\langle(\bs{p}\cdot\bs{d})^2\rangle$, which determines the fluctuations of the alignment,
obeys $\dot X=-2(\gamma+2D_r)X+2\kappa C+2D_\chi+2(D_\zeta+D_r)M$. Taking the conditional average of the variation-of-constants
form of Eq.~\eqref{eq:S_SingleRotor} gives the stationary two-time correlation
\begin{align}
\langle\bs{p}(t+\tau)\cdot\bs{p}(t)\rangle=M_\infty e^{-\gamma\tau}+\frac{\kappa C_\infty}{\gamma-D_r}\left(e^{-D_r\tau}-e^{-\gamma\tau}\right),\qquad\tau\ge0.
\label{eq:S_pp}
\end{align}

\subsection{Mean-squared displacement and effective diffusion constant}
For arbitrary deterministic initial conditions (with $\bs{r}_0=0$), the MSD $R=\langle r^2\rangle$ follows from the closed linear system
\begin{align}
\dot R=2S+4D,\qquad \dot S=M-\gamma S+\kappa Q,\qquad \dot Q=C-D_rQ,
\label{eq:S_MSD_ODE}
\end{align}
for $S=\langle\bs{r}\cdot\bs{p}\rangle$ and $Q=\langle\bs{r}\cdot\bs{d}\rangle$, obtained from It\^o's formula as above, together with Eqs.~\eqref{eq:S_C}
and \eqref{eq:S_M}. In the stationary state, using $\langle\Delta\bs{r}^2\rangle=4Dt+2\int_0^t(t-\tau)\langle\bs{p}(\tau)\cdot\bs{p}(0)\rangle d\tau$ and
Eq.~\eqref{eq:S_pp},
\begin{align}
\langle\Delta\bs{r}^2(t)\rangle=4Dt+2M_\infty F_\gamma(t)+\frac{2\kappa C_\infty}{\gamma-D_r}\left[F_{D_r}(t)-F_\gamma(t)\right],\qquad
F_\nu(t)=\frac{t}{\nu}-\frac{1-e^{-\nu t}}{\nu^2}.
\end{align}
The MSD is diffusive at short times, $\langle\Delta\bs{r}^2\rangle\simeq4Dt$ (i.e., $D_{\rm eff}\simeq D$), ballistic at intermediate times,
and diffusive again at long times, $\langle\Delta\bs{r}^2\rangle\simeq4D_{\rm eff}t$, with
\begin{align}
D_{\rm eff}=D+\frac{M_\infty}{2\gamma}+\frac{\kappa C_\infty}{2D_r\gamma}
=D+\frac{\kappa^2}{2D_r\gamma(\gamma+D_r)}+\frac{2D_\chi+\kappa^2/(\gamma+D_r)}{2\gamma(\gamma-2D_\zeta)}.
\label{eq:S_Deff}
\end{align}
For $D_\chi=D_\zeta=0$ this reduces to the active-Brownian-particle result $D_{\rm eff}=D+v_0^2/(2D_r)$ with swim speed
$v_0=\kappa/\gamma$ \cite{Romanczuk2012}. The active contribution is further enhanced by the momentum noises $\bs{\chi}$ and
$\bs{\zeta}$, and diverges for $2D_\zeta\to\gamma$. These results agree with direct simulations of Eq.~\eqref{eq:S_SingleRotor} to within
the statistical errors (better than $0.1\%$ for $M$ and $C$). If the multiplicative noise were interpreted in the Stratonovich
sense \cite{Gardiner2009}, all results above would hold with $\gamma\to\gamma-D_\zeta$.

\begin{figure}[h]
\centering
\includegraphics[width=\textwidth]{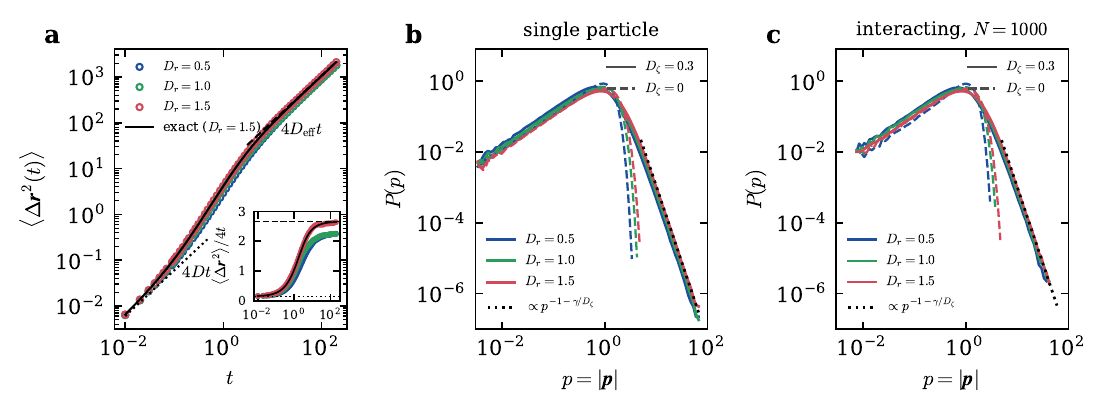}
\caption{Single active rotor with momentum noise, $D=0.15$, $D_\zeta=0.3$, $D_\chi=D_r/2$, $\gamma=\kappa=1$, for $D_r=0.5$, $1$ and $1.5$, and comparison with zero multiplicative noise and with interacting rotors. (a) Mean-squared displacement from simulations (symbols, $4\times10^4$ particles in the stationary state); the solid line is the exact result of Sec.~\ref{sec:SingleRotor_S} for $D_r=1.5$, and the dotted and dashed lines are the short-time ($4Dt$) and long-time ($4D_{\rm eff}t$) asymptotes. Inset: $\langle\Delta\bs{r}^2\rangle/4t$, with the plateaus $D$ (dotted) and $D_{\rm eff}$ (dashed) for $D_r=1.5$. (b) Stationary distribution of the speed $p=|\bs{p}|$ of a single rotor for $D_\zeta=0.3$ (solid lines, $D=0.15$) and without multiplicative noise, $D_\zeta=0$ (dashed lines, $4\times10^4$ particles), with $D_\chi=D_r/2$ in both cases; the dotted line is the power-law tail $\propto p^{-1-\gamma/D_\zeta}$ of Eq.~\eqref{eq:S_tail}, with the amplitude fitted to the simulation for $D_r=1.5$ at $p>10$. (c) Speed distributions of interacting rotors, $N=1000$, $\rho=1$, $\lambda=1$, $r_d=1$, for $D=0.15$, $D_\zeta=0.3$ (solid) and $D=D_\zeta=0$ (dashed), with the same $D_r$; the dotted line is the tail $\propto p^{-1-\gamma/D_\zeta}$ fitted for $D_r=1.5$, $D_\zeta=0.3$.}
\label{fig:S_SingleRotor}
\end{figure}

\paragraph*{Comparison with simulations.} Figure~\ref{fig:S_SingleRotor} compares these results with simulations of Eq.~\eqref{eq:S_SingleRotor} (splitting scheme of Sec.~\ref{sec:Numerics_S}, $h=0.01$, $4\times10^4$ particles in the stationary state) for the parameters of the many-particle simulations and three values of $D_r$, in the ordered phase, near the transition and in the disordered phase of the interacting system. The MSD crosses over from $4Dt$ to $4D_{\rm eff}t$ with $D_{\rm eff}$ of Eq.~\eqref{eq:S_Deff} and agrees with the exact result to within $\approx2\%$, and the measured $\langle p^2\rangle$ agree with $M_\infty$ [Eq.~\eqref{eq:S_M}] to within $1\%$. The speed distribution has the $D_r$-independent power-law tail $P(p)=2\pi p\,g\propto p^{-1-\gamma/D_\zeta}$ of Eq.~\eqref{eq:S_tail}, which is replaced by a Gaussian decay without the multiplicative noise ($D_\zeta=0$). In the interacting system [Fig.~\ref{fig:S_SingleRotor}(c)], the speed distributions keep the same tails, and the alignment only shifts them slightly to larger speeds in the ordered phase. All single-particle quantities change smoothly with $D_r$: the flocking transition is a collective effect.

\section{Single active rotor: stationary distribution}\label{sec:SteadyState_S}

The probability density $P(\bs{r},\bs{p},\theta,t)$ of Eq.~\eqref{eq:S_SingleRotor} obeys the Fokker--Planck equation \cite{Risken1989,Gardiner2009}
\begin{align}
\partial_tP=-\nabla_{\bs{r}}\cdot(\bs{p}P)+D\nabla_{\bs{r}}^2P-\nabla_{\bs{p}}\cdot\left[(-\gamma\bs{p}+\kappa\bs{d})P\right]
+\nabla_{\bs{p}}^2\left[(D_\chi+D_\zeta p^2)P\right]+D_r\partial_\theta^2P,
\label{eq:S_FP}
\end{align}
with the It\^o diffusion coefficient inside both derivatives. By translation and rotation invariance, the stationary density is uniform in space, so that the positions of non-interacting particles are uncorrelated (the reference for the spatial structure in Sec.~\ref{sec:Spatial_S}), and depends on $\bs{p}$ and $\theta$ only through the momentum $\bs{q}=(\bs{p}\cdot\bs{d},\bs{p}\cdot\bs{d}_\perp)$ in the frame of the dipole. Its dynamics has a linear drift and a diffusion matrix quadratic in $\bs{q}$, which is why all moment equations of Sec.~\ref{sec:SingleRotor_S} close.

\paragraph*{Power-law tails.} For large $q=|\bs{q}|$, the radial It\^o equation reduces to $d\ln q\simeq-\gamma\,dt+\sqrt{2D_\zeta}\,dB$, a biased random walk in $\ln q$, whose stationary distribution gives
\begin{align}
g(\bs{q})\propto|\bs{q}|^{-2-\gamma/D_\zeta}\qquad(|\bs{q}|\to\infty),
\label{eq:S_tail}
\end{align}
independently of $\kappa$, $D_\chi$ and $D_r$. Hence $\langle p^n\rangle$ is finite only for $n<\gamma/D_\zeta=\gamma/(bD)$, as stated in the main text, whereas observables based on the dipole orientation and on the momentum direction remain well defined.

\paragraph*{Absence of detailed balance and shape.} For $\kappa=0$ the stationary density is current-free, $g\propto(D_\chi+D_\zeta p^2)^{-1-\gamma/(2D_\zeta)}$. For $\kappa\neq0$ no current-free solution exists, because the angular drift and diffusion depend on $q$ differently from the radial ones; the steady state of a single self-propelled rotor carries circulating probability currents and has no Boltzmann-like form. With increasing noise, the momentum distribution changes from a ring at $|\bs{p}|\approx\kappa/\gamma$ to a central peak at $\bs{p}=0$, a noise-induced change of shape rather than a phase transition; for $D_\zeta=0$ and $D_\chi=D_r/2$ ($\gamma=\kappa=1$) this happens at $D_r\approx0.47$, below the flocking transition, so that near the transition individual particles do not move at a well-defined speed, unlike in the standard Vicsek model.

\section{Numerical simulation of interacting active rotors}\label{sec:Numerics_S}

\subsection{Simulated equations and initial conditions}
We simulate Eqs.~\eqref{eq:ActiveRotor} for $N$ particles in a periodic square box of side $L$ (density $\rho=N/L^2$), with $U=0$,
the inertial term $I\ddot\theta_i$ neglected and $\mu=1$:
\begin{align}
d\bs{r}_i=\bs{p}_i\,dt+\sqrt{2D}\,d\bs{W}^\eta_i,\quad
d\bs{p}_i=(-\gamma\bs{p}_i+\kappa\bs{d}_i)\,dt+\sqrt{2D_\chi}\,d\bs{W}^\chi_i+\sqrt{2D_\zeta}\,p_i\,d\bs{W}^\zeta_i,\quad
d\theta_i=K_i\,dt+\sqrt{2D_r}\,dW^\varphi_i,
\label{eq:S_ManyRotor}
\end{align}
with the alignment torque $K_i=\lambda\sum_{j\neq i}\Theta(r_d-|\bs{r}_i-\bs{r}_j|)\sin(\theta_j-\theta_i)$ (minimum-image distances) and
$D_\chi$, $D_\zeta$ from Eq.~\eqref{eq:S_Dchi_Dzeta}. Since only ensemble averages are computed, we use schemes that are accurate for the
distribution of trajectories (weak accuracy) rather than for individual paths \cite{KloedenPlaten1992,MilsteinTretyakov2004,Higham2001}.

All runs start from a disordered state: the positions $\bs{r}_i$ are drawn uniformly in the box, the orientations $\theta_i$ uniformly in $[0,2\pi)$, and all particles start at rest, $\bs{p}_i=0$. Unlike for the Rayleigh--Helmholtz active particles with velocity alignment (Sec.~\ref{sec:NumericsLandau_S}), $\bs{p}=0$ is not an invariant state here, since the self-propulsion force $\kappa\bs{d}_i$ and the additive noise $\bs{\chi}_i$ set the particles in motion immediately. For a given $D_r$ the same initial configuration is used for all realisations, which differ only by independent noise. Each run has the total time $t_f=1000$, and the first half is discarded as a transient; observables are computed over $t\in[t_f/2,t_f]$. The same protocol is used for the simulations without the momentum-measurement noises (Sec.~\ref{sec:NoMomNoise_S}).

\subsection{Generators and time evolution of expectation values}
For any observable $f(X)$ of the state $X=\{\bs{r}_i,\bs{p}_i,\theta_i\}$, It\^o's formula gives $\frac{d}{dt}\langle f(X_t)\rangle=\langle(\mc{L}f)(X_t)\rangle$,
with the generator (backward Kolmogorov operator) $\mc{L}=\sum_kA_k\partial_k+\frac12\sum_{kl}B_{kl}\partial_k\partial_l$ built from the drift $A$ and the
diffusion matrix $B$ of Eq.~\eqref{eq:S_ManyRotor}; it is the adjoint of the Fokker--Planck operator of Eq.~\eqref{eq:S_FP}. Hence the expectation
value at time $t$ for a given initial state $x$ is
\begin{align}
\langle f(X_t)\rangle_{X_0=x}=\big(e^{t\mc{L}}f\big)(x).
\end{align}
A one-step numerical scheme defines an operator $\mc{Q}_h$ by $(\mc{Q}_hf)(x)=\langle f(X_1^h)\rangle_{X_0^h=x}$, and is of weak order $q$ if
$\mc{Q}_hf=e^{h\mc{L}}f+O(h^{q+1})$ for smooth $f$; the local errors then accumulate to a global error $O(h^q)$ in all expectation
values \cite{TalayTubaro1990,MilsteinTretyakov2004}. If $\mc{L}=\sum_k\mc{L}_k$, the operator $e^{\tau\mc{L}_k}$ propagates expectation values under the
sub-dynamics generated by $\mc{L}_k$ alone. For two pieces,
$(e^{\tau\mc{L}_1}e^{\tau\mc{L}_2}f)(x)=\langle(e^{\tau\mc{L}_2}f)(X^{(1)}_\tau)\rangle_{X^{(1)}_0=x}$, i.e., the product of operators corresponds to
evolving the state first with sub-dynamics 1 and then with sub-dynamics 2. A splitting of $e^{h\mc{L}}$ into a product of
sub-propagators is therefore implemented by applying the corresponding sub-flows one after another to each trajectory.

\subsection{Splitting scheme}
The generator of Eq.~\eqref{eq:S_ManyRotor} is split as $\mc{L}=\mc{L}_D+\mc{L}_M+\mc{L}_K+\mc{L}_N$, with
\begin{align}
\mc{L}_D&=\sum_i\left[\bs{p}_i\cdot\nabla_{\bs{r}_i}+(-\gamma\bs{p}_i+\kappa\bs{d}_i)\cdot\nabla_{\bs{p}_i}\right],\qquad
\mc{L}_M=D_\zeta\sum_ip_i^2\nabla_{\bs{p}_i}^2,\qquad
\mc{L}_K=\sum_iK_i\partial_{\theta_i},\nonumber\\
\mc{L}_N&=\sum_i\left[D\nabla_{\bs{r}_i}^2+D_\chi\nabla_{\bs{p}_i}^2+D_r\partial_{\theta_i}^2\right],
\end{align}
describing, respectively, deterministic motion at fixed orientations, multiplicative noise, alignment, and the additive noises.
One time step $h$ is the symmetric (Strang) composition \cite{Trotter1959,Strang1968,McLachlanQuispel2002}
\begin{align}
e^{h\mc{L}}\approx e^{\frac h2\mc{L}_D}e^{\frac h2\mc{L}_M}e^{\frac h2\mc{L}_K}\,e^{h\mc{L}_N}\,e^{\frac h2\mc{L}_K}e^{\frac h2\mc{L}_M}e^{\frac h2\mc{L}_D}.
\label{eq:S_Strang}
\end{align}
By the Baker--Campbell--Hausdorff formula, $e^{\frac h2\mc{A}}e^{h\mc{B}}e^{\frac h2\mc{A}}=\exp\{h(\mc{A}+\mc{B})+h^3(\frac1{12}[\mc{B},[\mc{B},\mc{A}]]-\frac1{24}[\mc{A},[\mc{A},\mc{B}]])+O(h^5)\}$;
a symmetric product has no error term of order $h^2$, so the local error is $O(h^3)$ and the global weak error is $O(h^2)$,
provided each factor is applied with local error $O(h^3)$ \cite{LeimkuhlerMatthews2013,LeimkuhlerMatthews2015}. The sub-flows are:
\begin{itemize}
\item[(D)] Exact: at fixed $\theta_i$ the force $\bs{f}_i=\kappa\bs{d}_i$ is constant, and
$\bs{p}_i\to e^{-\gamma\tau}\bs{p}_i+\varphi_\tau\bs{f}_i$, $\bs{r}_i\to\bs{r}_i+\varphi_\tau\bs{p}_i+\psi_\tau\bs{f}_i$, with
$\varphi_\tau=(1-e^{-\gamma\tau})/\gamma$ and $\psi_\tau=(\tau-\varphi_\tau)/\gamma$. This step imposes no stability restriction on $h$.
\item[(M)] Exact in law: in complex notation $z=p_x+\ci p_y$, the It\^o equation $dz=\sqrt{2D_\zeta}\,|z|\,dW$ is solved by
$z(\tau)=z(0)\exp[\sqrt{2D_\zeta}(B_1(\tau)+\ci B_2(\tau))]$ with $B_{1,2}$ independent Brownian motions, since the It\^o correction vanishes
for the complex increment, $(dW)^2=0$. The speed is thus multiplied by $e^{\sqrt{2D_\zeta\tau}G_1}$ (geometric Brownian motion)
and the momentum rotated by an angle $\sqrt{2D_\zeta\tau}G_2$, with $G_{1,2}$ independent standard normal variables.
\item[(K)] At frozen positions $\dot\theta_i=K_i(\{\theta\})$ is a smooth ODE, integrated with one Heun (second-order Runge--Kutta)
step of local error $O(\tau^3)$ \cite{HairerLubichWanner2006}. The neighbour lists are built once per sub-step and shared by both stages.
\item[(N)] Exact: independent Gaussian increments $\sqrt{2D\tau}\,\bs{G}$, $\sqrt{2D_\chi\tau}\,\bs{G}'$ and $\sqrt{2D_r\tau}\,G''$ for positions,
momenta and angles.
\end{itemize}
For a single particle all factors are exact, and the only error is the splitting error. For the Ornstein--Uhlenbeck part
($\kappa=D_\zeta=0$), for instance, the scheme samples a Gaussian stationary state with variance
$D_\chi h/\sinh(\gamma h)=(D_\chi/\gamma)[1-(\gamma h)^2/6+O(h^4)]$ per momentum component instead of $D_\chi/\gamma$, which displays the
second-order error explicitly. Comparisons with the exact moments of Sec.~\ref{sec:SingleRotor_S} confirm the second order: the error in
$\langle p^2\rangle$ decreases by a factor $\approx4$ per halving of $h$.

\subsection{Milstein scheme and accuracy checks}\label{sec:MilsteinRotor_S}
As an independent check we also integrate Eq.~\eqref{eq:S_ManyRotor} with the Milstein scheme \cite{Milstein1975,KloedenPlaten1992,MilsteinTretyakov2004}, obtained by truncating the It\^o--Taylor expansion of the increment over one step. Only the multiplicative noise gives correction terms; neglecting the L\'evy areas of the non-commuting momentum noises preserves weak order one, and for particle $i$
\begin{subequations}\label{eq:S_Milstein_rotor}
\begin{align}
\Delta\bs{p}_i&=(-\gamma\bs{p}_i+\kappa\bs{d}_i)h+\sqrt{2D_\chi}\,\Delta\bs{W}^\chi_i+\sqrt{2D_\zeta}\,p_i\,\Delta\bs{W}^\zeta_i\nonumber\\
&\quad+D_\zeta\left[(\bs{p}_i\cdot\Delta\bs{W}^\zeta_i)\Delta\bs{W}^\zeta_i-\bs{p}_i\,h\right]+\frac{\sqrt{D_\chi D_\zeta}}{p_i}(\bs{p}_i\cdot\Delta\bs{W}^\chi_i)\,\Delta\bs{W}^\zeta_i,\\
\Delta\bs{r}_i&=\bs{p}_ih+\sqrt{2D}\,\Delta\bs{W}^\eta_i,\qquad \Delta\theta_i=K_ih+\sqrt{2D_r}\,\Delta W^\varphi_i ,
\end{align}
\end{subequations}
with all right-hand sides, including the alignment torque $K_i$, evaluated at the beginning of the step. Both schemes are driven by the same Gaussian random numbers (the Milstein increment $\Delta\bs{W}^\zeta_i$ is the sum of the two half-step increments of the splitting scheme), so that their difference is much less noisy than either result. The explicit update can overshoot in the heavy tails of the speed distribution; updates giving $|p_\alpha|>200$ are discarded, which happened at most three times per run, whereas the splitting scheme, which treats the multiplicative noise exactly, needs no such safeguard.

\paragraph*{Single particle.} Compared with the exact moments of Sec.~\ref{sec:SingleRotor_S} (Table~\ref{tab:S_conv_rotor}), the splitting error decreases by a factor of about $4$ per halving of $h$ (second order) until it reaches the statistical error, whereas the Milstein error decreases by a factor of about $2.2$ (first order) and is about two orders of magnitude larger at $h=0.125$.

\begin{table}[h]
\centering
\begin{tabular}{l|c|ccc}
\hline\hline
scheme & $h$ & $\delta M$ & $\delta C$ & $\delta\,{\rm MSD}$\\
\hline
splitting & 1     & $-8.37\times10^{-2}$ & $+1.11\times10^{-2}$ & $+9.01\times10^{-2}$\\
          & 0.5   & $-2.05\times10^{-2}$ & $+3.03\times10^{-3}$ & $+1.90\times10^{-2}$\\
          & 0.25  & $-5.02\times10^{-3}$ & $+8.85\times10^{-4}$ & $+6.71\times10^{-3}$\\
          & 0.125 & $-7.7\times10^{-4}$ & $+8\times10^{-5}$ & $+8.7\times10^{-4}$\\
\hline
Milstein  & 0.5    & $+5.03\times10^{-1}$ & $+3.62\times10^{-3}$ & $+2.09\times10^{-1}$\\
          & 0.25   & $+2.06\times10^{-1}$ & $+1.51\times10^{-3}$ & $+8.73\times10^{-2}$\\
          & 0.125  & $+9.48\times10^{-2}$ & $+1.02\times10^{-3}$ & $+3.71\times10^{-2}$\\
          & 0.0625 & $+4.46\times10^{-2}$ & $+7.9\times10^{-4}$ & $+1.91\times10^{-2}$\\
\hline
statistical error & & $1\times10^{-3}$ & $4\times10^{-4}$ & $3\times10^{-3}$\\
\hline\hline
\end{tabular}
\caption{Single active rotor: signed error of $M=\langle p^2\rangle$, $C=\langle\bs{p}\cdot\bs{d}\rangle$ and the MSD at $t=2$ relative to the exact
results of Sec.~\ref{sec:SingleRotor_S}, for $D=0.15$, $D_\chi=0.25$, $D_\zeta=0.1$, $D_r=0.25$, $\gamma=\kappa=1$, $\bs{p}_0=(1,0)$, $\theta_0=\pi/3$, with
$3\times10^6$ trajectories. The exact values are $M=1.52868$, $C=0.77537$ and ${\rm MSD}=5.02476$.}
\label{tab:S_conv_rotor}
\end{table}

\paragraph*{Interacting particles.} For $N=200$ at $\rho=1$ (Table~\ref{tab:S_hdep_rotor}), the splitting results do not depend on $h$ beyond the statistical errors, both in the ordered phase and near the transition, whereas the Milstein results approach them roughly linearly in $h$ and, near the transition, are noticeably biased for $h=0.1$. All results are obtained with the splitting scheme and $h=0.05$.

\begin{table}[h]
\centering
\begin{tabular}{c|c|ccc|ccc}
\hline\hline
 & & \multicolumn{3}{c|}{splitting} & \multicolumn{3}{c}{Milstein}\\
$D_r$ & $h$ & $\langle\Phi_d\rangle$ & $\chi$ & $U$ & $\langle\Phi_d\rangle$ & $\chi$ & $U$\\
\hline
0.5 & 0.1   & 0.7775(45) & 0.32(2) & 0.9898(6) & 0.7583 & 0.33 & 0.9890\\
    & 0.05  & 0.7765(46) & 0.34(2) & 0.9893(5) & 0.7713 & 0.29 & 0.9906\\
    & 0.025 & 0.7756(46) & 0.34(2) & 0.9893(6) & 0.7731 & 0.30 & 0.9902\\
\hline
1.0 & 0.1   & 0.394(13) & 2.81(13) & 0.729(16) & 0.327 & 3.03 & 0.592\\
    & 0.05  & 0.408(13) & 2.58(14) & 0.765(15) & 0.375 & 2.64 & 0.719\\
    & 0.025 & 0.394(13) & 2.82(15) & 0.731(16) & 0.388 & 3.07 & 0.708\\
\hline\hline
\end{tabular}
\caption{Step-size dependence for interacting active rotors, $N=200$, $\rho=1$, $D=0.15$, $D_\zeta=0.3$, $D_\chi=D_r/2$,
$\gamma=\kappa=\lambda=1$, $t_f=100$ (statistics over $t\in[t_f/2,t_f]$), 80 realisations. Statistical errors (last digits in brackets) are
given for the splitting scheme; those of the Milstein results are similar, but the two schemes share their random numbers, so
that their differences are considerably more precise.}
\label{tab:S_hdep_rotor}
\end{table}

\subsection{Alignment step: accuracy and stability}
Linearising the torque around an aligned state gives $\dot{\delta\bs{\theta}}=-\lambda\mathsf{L}\,\delta\bs{\theta}$, with $\mathsf{L}$ the graph Laplacian of
the neighbour network. The Heun step is stable for $(h/2)\lambda\mu_{\max}\le2$, with $\mu_{\max}$ the largest eigenvalue of $\mathsf{L}$, which
satisfies $d_{\max}+1\le\mu_{\max}\le2d_{\max}$ in terms of the largest number of neighbours $d_{\max}$ \cite{GroneMerris1994}. Hence
$h\le2/(\lambda d_{\max})$ is sufficient and $h\le4/[\lambda(d_{\max}+1)]$ is necessary. In dense clusters $d_{\max}$ can exceed the mean
number of neighbours several times, which limits the time step. Because the interaction has a hard cutoff, the torque changes
discontinuously when particles cross the distance $r_d$, and the formal second order is not guaranteed for the interacting
system; we therefore checked the step-size dependence directly (Table~\ref{tab:S_hdep_rotor}). For $N=200$ at density $\rho=1$,
$h=0.1$, $0.05$ and $0.025$ give the same $\langle\Phi_d\rangle$, susceptibility and Binder cumulant within about one standard error,
both in the ordered phase and near the transition. All results are obtained with $h=0.05$.

\subsection{Neighbour search and implementation}
Neighbour pairs within $r_d$ are found with a cell list \cite{AllenTildesley2017}: the box is divided into cells of side $\ge r_d$, and each
pair of particles in the same or adjacent cells is examined once by visiting the own cell and half of the eight neighbouring
cells. The cost per time step is $O(N)$. The simulations use a C code in which independent realisations are distributed over
OpenMP threads and different values of $D_r$ over MPI ranks; each realisation uses its own random-number stream (xoshiro256**
generator \cite{BlackmanVigna2021}, Gaussian variables from the polar method \cite{MarsagliaBray1964}), so that the results are
independent of the number of threads and ranks. Starting from the initial conditions described above, observables are sampled at every time step in the second half of the run,
$t\in[t_f/2,t_f]$. Without interactions ($\lambda=0$), the simulations reproduce the exact single-particle
results of Sec.~\ref{sec:SingleRotor_S} and the uncorrelated reference statistics of Sec.~\ref{sec:Observables_S}. The parameters are listed in
Table~\ref{tab:S_params}.

\begin{table}[h]
\centering
\begin{tabular}{l|l}
\hline\hline
damping, self-propulsion, alignment & $\gamma=\kappa=\lambda=1$, angular damping $\mu=1$, interaction range $r_d=1$\\
noise strengths [Eqs.~\eqref{eq:Noise_eta}--\eqref{eq:Noise_chi}] & $D=0.15$, $b=2$ ($r_p=0.5$), $c=1/2$; i.e., $D_\zeta=0.3$, $D_\chi=D_r/2$\\
density, system sizes & $\rho=1$, $N=200$--$10^4$, $L=\sqrt{N/\rho}$\\
time step, total time & $h=0.05$, $t_f=1000$ (observables over $t\in[t_f/2,t_f]$)\\
realisations & $\mc{N}_{tr}=100$--$500$ per $D_r$ and $N$\\
\hline\hline
\end{tabular}
\caption{Parameters of the many-particle simulations.}
\label{tab:S_params}
\end{table}

\section{Order parameters, Binder cumulants and susceptibilities}\label{sec:Observables_S}

\subsection{Definitions}
For each realisation and time step we compute the dipole (Vicsek) order parameter and the order parameter of the momentum
directions,
\begin{align}
\Phi_d=\Big|\frac1N\sum_i\bs{d}_i\Big|,\qquad \Phi_p=\Big|\frac1N\sum_i\hat{\bs{p}}_i\Big|,\qquad \hat{\bs{p}}_i=\bs{p}_i/|\bs{p}_i|.
\end{align}
Averages $\langle\cdots\rangle$ are taken over realisations and over $t\in[t_f/2,t_f]$. Unit momenta are used in $\Phi_p$ because the speeds
have power-law tails [Eq.~\eqref{eq:S_tail}]: the order parameter $|\frac1N\sum_i\bs{p}_i|$ would inherit them, and its higher moments
(needed for the Binder cumulant) need not exist. We also compute the susceptibilities
\begin{align}
\chi=N\left(\langle\Phi^2\rangle-\langle\Phi\rangle^2\right),\qquad \Phi=\Phi_d,\Phi_p .
\end{align}
For finite-size comparisons, $\chi$ rather than the standard deviation of $\Phi$ has to be used, at fixed density: near a
transition $\chi_{\max}$ grows with $N$, while the standard deviation $\sqrt{\chi/N}$ can decrease.

\subsection{Binder cumulant and reference values}
For an $n$-component order parameter, the cumulant normalised to $0$ for Gaussian fluctuations and to $1$ for perfect order
is $U_n=\frac{n+2}2-\frac n2\langle\Phi^4\rangle/\langle\Phi^2\rangle^2$; for the two-dimensional order parameters used here this gives
$U=2-\langle\Phi^4\rangle/\langle\Phi^2\rangle^2$ \cite{Binder1981}. For independent particles the reference value follows from the moments of a sum of
$N$ independent isotropic two-dimensional vectors $\bs{v}_i$ with $\langle|\bs{v}|^2\rangle=m_2$ and $\langle|\bs{v}|^4\rangle=\kappa_vm_2^2$: only paired
indices contribute to $\langle|\sum_i\bs{v}_i|^4\rangle=\sum_{ijkl}\langle(\bs{v}_i\cdot\bs{v}_j)(\bs{v}_k\cdot\bs{v}_l)\rangle=N\kappa_vm_2^2+2N(N-1)m_2^2$, so that
\begin{align}
U=-\frac{\kappa_v-2}{N}.
\end{align}
For unit vectors ($\bs{d}_i$, $\hat{\bs{p}}_i$), $\kappa_v=1$ and the disordered value is $U=1/N$ rather than $0$. In the same limit the central
limit theorem gives a Rayleigh distribution of $\Phi$, with $\langle\Phi\rangle\simeq\sqrt{\pi/(4N)}$ and $\chi\simeq1-\pi/4$. For the speed-weighted
order parameter, $\kappa_v=\langle p^4\rangle/\langle p^2\rangle^2$ would depend on the speed distribution and diverge for $\gamma\le4D_\zeta$.

\subsection{Spatial structure}\label{sec:Spatial_S}
The alignment torque in Eq.~\eqref{eq:S_ManyRotor} depends on the positions only through the sets of neighbours within $r_d$. The translational dynamics, including the momentum noises, therefore affects the orientational order only through the spatial arrangement of the particles, while aligned particles move coherently and can accumulate. This coupling between density and order underlies clustering, travelling bands and giant number fluctuations in Vicsek-type models \cite{TonerTu1995,TonerTu1998,Gregoire2004,Chate2020}. We characterise the spatial structure by two statistics, sampled every few time steps in $t\in[t_f/2,t_f]$ and pooled over realisations.

\paragraph*{Number fluctuations.} The box is divided into $m\times m$ sub-boxes of side $\ell=L/m$ ($r_d/2\le\ell\le L/2$), and we compute the standard deviation $\Delta N=[{\rm Var}(n)]^{1/2}$ of the number $n$ of particles per sub-box as a function of the mean occupation $\langle n\rangle=N/m^2$. For uncorrelated positions,
\begin{align}
{\rm Var}_{\rm rand}(n)=\langle n\rangle\left(1-\frac1{m^2}\right),
\label{eq:S_Var_rand}
\end{align}
and $\Delta N/\Delta N_{\rm rand}>1$ signals density correlations on the scale $\ell$. Writing $\Delta N\propto\langle n\rangle^{\beta}$ (fit for $\ell\le L/4$ and $\langle n\rangle\ge1$), uncorrelated or short-range-correlated particles give $\beta=1/2$ ($\beta_{\rm rand}\approx0.49$ for the same fit of Eq.~\eqref{eq:S_Var_rand}), $\beta>1/2$ signals giant number fluctuations, i.e., long-range density correlations, and $\beta=1$ corresponds to complete separation into dense and dilute regions.

\paragraph*{Local density.} For each particle we count the number $n_{\rm nb}$ of other particles within $r_d$, i.e., the number of terms in its alignment torque. For uncorrelated positions $n_{\rm nb}$ is binomially distributed with mean $\langle n_{\rm nb}\rangle_{\rm rand}=(N-1)q_d$ and variance ${\rm Var}_{\rm rand}(n_{\rm nb})=(N-1)q_d(1-q_d)$, $q_d=\pi r_d^2/L^2$. An excess of $\langle n_{\rm nb}\rangle$ shows that particles are more often within interaction range of each other than by chance, and an excess variance (Sec.~\ref{sec:Neighbours_S}) that some particles sit in dense groups while others are nearly isolated.

Without interactions, the stationary positions are uniform and uncorrelated (Sec.~\ref{sec:SteadyState_S}), and the simulations reproduce all random references above.

\subsection{Number fluctuations}\label{sec:NumberFluct_S}
\begin{figure}[h]
\centering
\includegraphics[width=\textwidth]{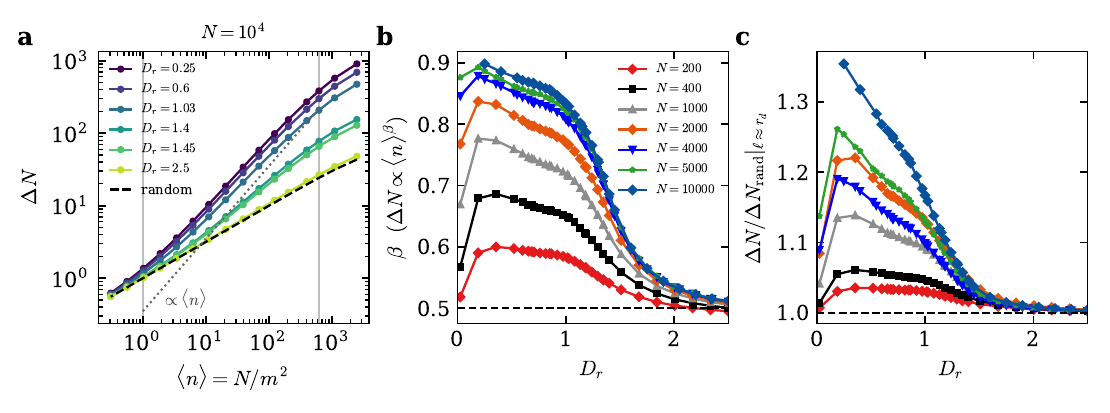}
\caption{Number fluctuations of the monitored dipolar particles, for the parameters of Fig.~\ref{fig:DipoleOrder} of the main text ($D=0.15$, $D_\zeta=0.3$, $D_\chi=D_r/2$, $\gamma=\kappa=\lambda=\mu=1$, $r_d=1$, $\rho=1$). (a) Standard deviation $\Delta N$ of the number of particles in sub-boxes of side $\ell=L/m$ versus their mean occupation $\langle n\rangle=N/m^2$, for $N=10^4$ and several $D_r$; the dashed line is the reference $\Delta N_{\rm rand}$ for uncorrelated positions [Eq.~\eqref{eq:S_Var_rand}], the dotted line indicates $\Delta N\propto\langle n\rangle$, and the vertical lines mark the fit range $\langle n\rangle\ge1$, $\ell\le L/4$. (b) Number-fluctuation exponent $\beta$ obtained from a fit of $\ln\Delta N$ versus $\ln\langle n\rangle$ in this range, as a function of $D_r$ for $N=200$--$10^4$; the dashed line marks $\beta=1/2$. (c) Excess fluctuations $\Delta N/\Delta N_{\rm rand}=({\rm Var}/{\rm Var}_{\rm rand})^{1/2}$ at the sub-box size $\ell$ closest to the interaction range $r_d$.}
\label{fig:S_NumberFluct}
\end{figure}

Figure~\ref{fig:S_NumberFluct} shows the number fluctuations for the simulations of Fig.~\ref{fig:DipoleOrder}. For $N=10^4$, $\Delta N$ follows the random reference in the disordered phase ($D_r=2.5$), but grows much faster with $\langle n\rangle$ in the ordered phase, up to about twenty times the random value for the largest sub-boxes. The exponent $\beta\approx0.86$--$0.90$ in the ordered phase is comparable to or larger than the value $\beta\approx0.8$ of giant number fluctuations in polar flocks \cite{TonerTu1998,Ramaswamy2010,Chate2020}; it decreases through the transition ($\beta\approx0.74$ at $D_r\approx1.3$), approaches $\beta_{\rm rand}$ only for $D_r\gtrsim2$, and increases with $N$ without being fully converged. On the scale of the interaction range, the excess is modest, $\Delta N/\Delta N_{\rm rand}\lesssim1.35$: the anomalous fluctuations come from long-range density correlations rather than from local aggregation.

\begin{figure}[h]
\centering
\includegraphics[width=\textwidth]{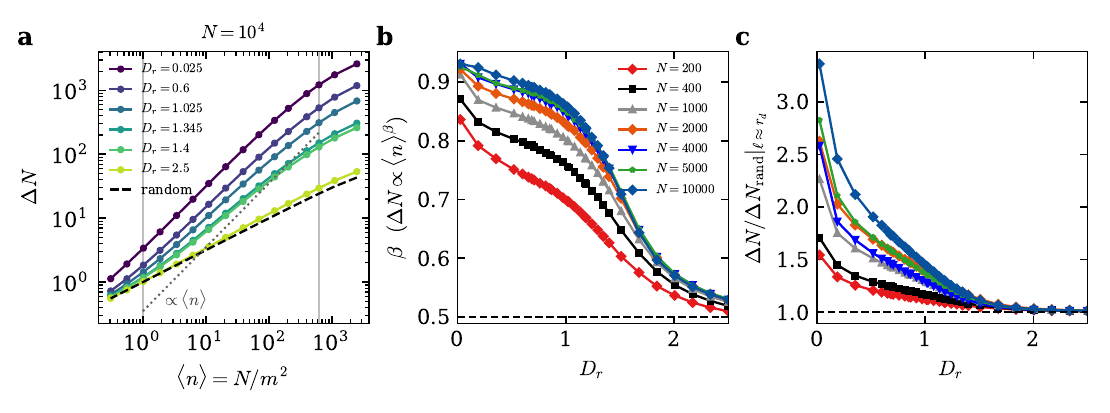}
\caption{Number fluctuations without the momentum-measurement noises, $D=D_\zeta=0$, with otherwise the parameters of Fig.~\ref{fig:S_NumberFluct} ($D_\chi=D_r/2$, $\gamma=\kappa=\lambda=\mu=1$, $r_d=1$, $\rho=1$). (a) $\Delta N$ versus $\langle n\rangle$ for $N=10^4$ and several $D_r$, with the random reference (dashed), $\Delta N\propto\langle n\rangle$ (dotted) and the fit range (vertical lines). (b) Number-fluctuation exponent $\beta$ versus $D_r$ for $N=200$--$10^4$; the dashed line marks $\beta=1/2$. (c) Excess fluctuations $\Delta N/\Delta N_{\rm rand}=({\rm Var}/{\rm Var}_{\rm rand})^{1/2}$ at the sub-box size closest to $r_d$.}
\label{fig:S_NumberFluct_Dzeta0}
\end{figure}

Without the momentum-measurement noises (Fig.~\ref{fig:S_NumberFluct_Dzeta0}), the density fluctuations are much stronger: at $D_r=0.025$, $\Delta N\approx\langle n\rangle$ for the largest sub-boxes (sixty times the random value) and $\beta\approx0.93$, close to complete separation into dense and dilute regions, and $\Delta N/\Delta N_{\rm rand}$ reaches $3.4$ on the scale of $r_d$. The translational and multiplicative noises thus suppress local aggregation, while large-scale density fluctuations survive, which is a natural origin of the different finite-size behaviour of the order in the two cases (Secs.~\ref{sec:NoMomNoise_S} and \ref{sec:FSS_S}).

\subsection{Neighbour statistics}\label{sec:Neighbours_S}
\begin{figure}[h]
\centering
\includegraphics[width=\textwidth]{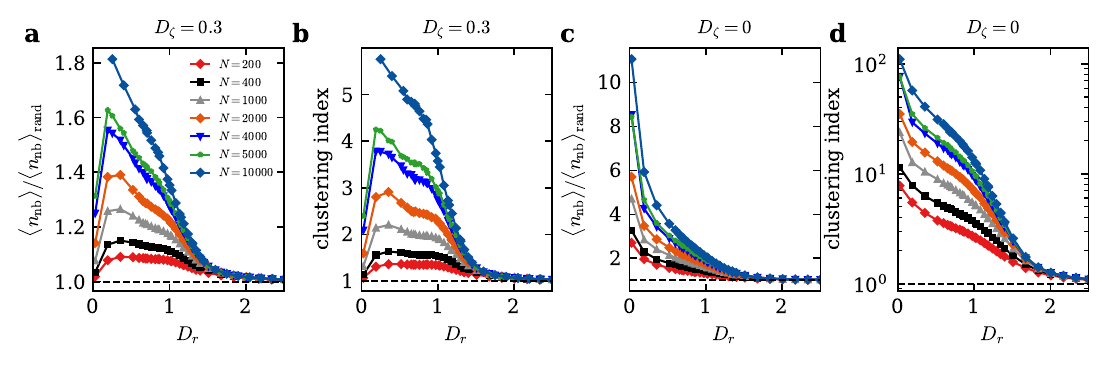}
\caption{Neighbour statistics of the monitored dipolar particles, for (a,b) $D=0.15$, $D_\zeta=0.3$ and (c,d) $D=D_\zeta=0$, with $D_\chi=D_r/2$, $\gamma=\kappa=\lambda=\mu=1$, $r_d=1$, $\rho=1$ and $N=200$--$10^4$. (a,c) Mean number of neighbours within $r_d$ relative to that of uncorrelated positions, $\langle n_{\rm nb}\rangle/\langle n_{\rm nb}\rangle_{\rm rand}$. (b,d) Clustering index $\mc{C}={\rm Var}(n_{\rm nb})/{\rm Var}_{\rm rand}(n_{\rm nb})$ (logarithmic scale in d). Dashed lines mark the values $1$ for uncorrelated positions.}
\label{fig:S_Neighbours}
\end{figure}

Figure~\ref{fig:S_Neighbours} shows the mean number of neighbours within $r_d$ relative to its random value, $\langle n_{\rm nb}\rangle_{\rm rand}=(N-1)q_d\approx\pi\rho r_d^2\approx3.1$, and the clustering index
\begin{align}
\mc{C}=\frac{{\rm Var}(n_{\rm nb})}{{\rm Var}_{\rm rand}(n_{\rm nb})},
\end{align}
which equals $1$ for uncorrelated positions. With the momentum-measurement noises, particles in the ordered phase have up to $80\%$ more neighbours than by chance and $\mc{C}\approx6$, and both quantities decrease to $1$ for $D_r\gtrsim2$, following the number-fluctuation exponent. Without these noises, dense clusters dominate: $\langle n_{\rm nb}\rangle/\langle n_{\rm nb}\rangle_{\rm rand}\approx11$ and $\mc{C}\approx110$ at $D_r=0.025$, and $\mc{C}\approx3.6$ even at $D_r=1.4$ ($N=10^4$). Since the susceptibility maxima lie at nearly the same $D_r$ in both cases, the location of the transition is not set by the mean local density alone.

\subsection{Order of the momentum directions}\label{sec:MomentumOrder_S}
\begin{figure}[h]
\centering
\includegraphics[width=\textwidth]{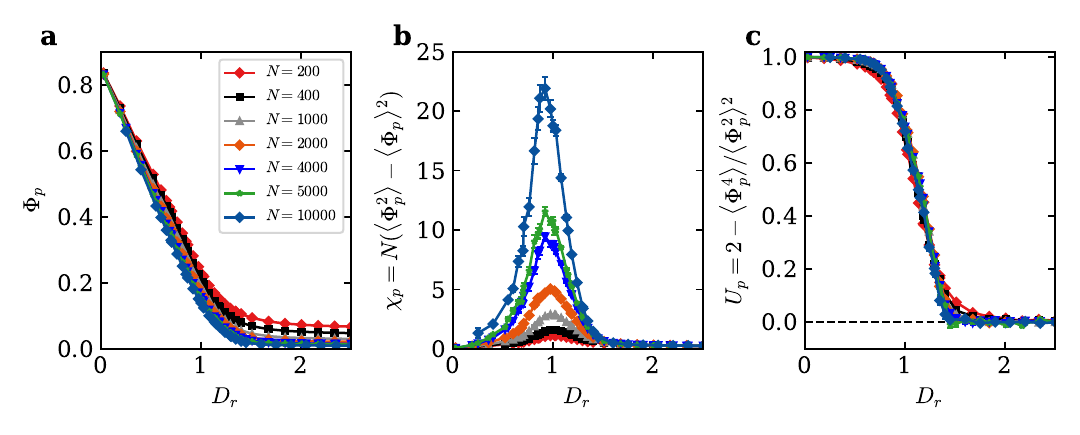}
\caption{Order of the momentum directions of the monitored dipolar particles. (a) Order parameter $\Phi_p=|(1/N)\sum_i\hat{\bs{p}}_i|$, (b) its susceptibility $\chi_p=N(\langle\Phi_p^2\rangle-\langle\Phi_p\rangle^2)$ and (c) its Binder cumulant $U_p=2-\langle\Phi_p^4\rangle/\langle\Phi_p^2\rangle^2$ as a function of $D_r$, for $N=200$--$10^4$ at density $\rho=1$, from the same simulations as Fig.~\ref{fig:DipoleOrder} of the main text: $\gamma=\kappa=\lambda=\mu=1$, $r_d=1$, $D=0.15$, $D_\zeta=0.3$, $D_\chi=D_r/2$, $h=0.05$, $t_f=1000$ (observables over $t\in[t_f/2,t_f]$), $100$--$500$ realisations per point. Error bars from the jackknife over realisations; the dashed line in (c) marks $U_p=0$.}
\label{fig:S_MomentumOrder}
\end{figure}

Figure~\ref{fig:S_MomentumOrder} shows the order parameter of the momentum directions $\Phi_p$, its susceptibility $\chi_p$ and its Binder cumulant $U_p$ for the same simulations as Fig.~\ref{fig:DipoleOrder} of the main text. The momenta follow the dipoles through the self-propulsion force $\kappa\bs{d}_i$, but they are also rotated by the momentum noises $\bs{\chi}_i$ and $p_i\bs{\zeta}_i$, with $\hat{\bs{p}}_i$ independent of the speed for the latter (Sec.~\ref{sec:SingleRotor_S}). As a result, even for $D_r\to0$, where the dipoles are almost perfectly aligned ($\Phi_d\approx0.99$), the momentum directions are only partially aligned, $\Phi_p\approx0.84$, and $\Phi_p<\Phi_d$ for all $D_r$. Apart from this reduction, the momentum order is slaved to the dipole order: for $N\ge2000$ the maxima of $\chi_p$ lie at the same values of $D_r$ as those of $\chi_d$ ($D_r\approx0.97$ for $N=2000$ and $\approx0.92$ for $N\ge4000$), and grow with $N$ in the same way, with heights about three times smaller ($\chi_p\approx22$ for $N=10^4$). The Binder cumulants $U_p$ of different sizes nearly coincide in the transition region, more closely than $U_d$, and reach zero at $D_r\approx1.45$--$1.5$ for the largest systems, without a negative minimum within the errors. For large $D_r$, $\Phi_p$ decreases as $N^{-1/2}$ and $\chi_p\approx0.25$, slightly above the values for uncorrelated directions, $\langle\Phi_p\rangle\simeq\sqrt{\pi/(4N)}$ and $\chi_p=1-\pi/4\approx0.21$ (Sec.~\ref{sec:Observables_S}), which indicates weak short-range correlations of the momentum directions. Since $\Phi_p$ is built from unit vectors, it is not affected by the power-law tails of the speed distribution [Eq.~\eqref{eq:S_tail}].

\subsection{Simulations without the momentum-measurement noises}\label{sec:NoMomNoise_S}
\begin{figure}[h]
\centering
\includegraphics[width=\textwidth]{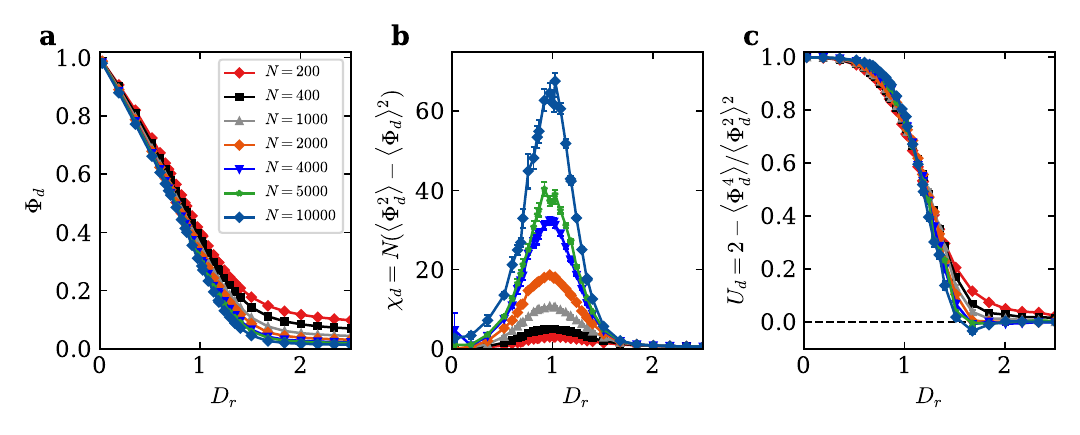}
\caption{Dipole order without the momentum-measurement noises. (a) Dipole order parameter $\Phi_d$, (b) its susceptibility $\chi_d=N(\langle\Phi_d^2\rangle-\langle\Phi_d\rangle^2)$ and (c) its Binder cumulant $U_d=2-\langle\Phi_d^4\rangle/\langle\Phi_d^2\rangle^2$ as a function of $D_r$, for $N=200$--$10^4$ at density $\rho=1$, with $D=D_\zeta=0$ and otherwise the parameters of Fig.~\ref{fig:DipoleOrder} of the main text: $\gamma=\kappa=\lambda=\mu=1$, $r_d=1$, $D_\chi=D_r/2$, $h=0.05$, $t_f=1000$ (observables over $t\in[t_f/2,t_f]$), $300$--$500$ realisations per point. Error bars from the jackknife over realisations; the dashed line in (c) marks $U_d=0$.}
\label{fig:S_DipoleOrder_Dzeta0}
\end{figure}

\begin{figure}[h]
\centering
\includegraphics[width=\textwidth]{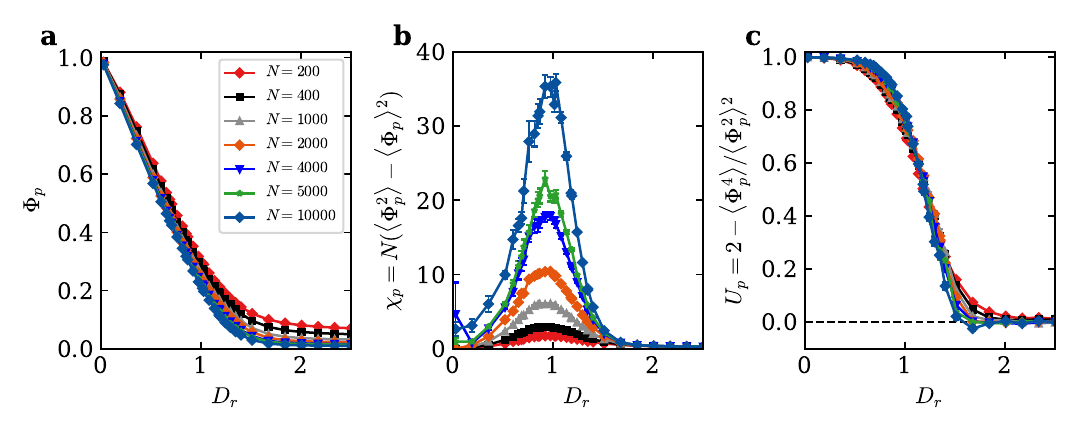}
\caption{Order of the momentum directions without the momentum-measurement noises. (a) Order parameter $\Phi_p=|(1/N)\sum_i\hat{\bs{p}}_i|$, (b) its susceptibility $\chi_p$ and (c) its Binder cumulant $U_p$ as a function of $D_r$, from the same simulations as Fig.~\ref{fig:S_DipoleOrder_Dzeta0} ($D=D_\zeta=0$, $D_\chi=D_r/2$, $\gamma=\kappa=\lambda=\mu=1$, $r_d=1$, $\rho=1$, $N=200$--$10^4$). Error bars from the jackknife over realisations; the dashed line in (c) marks $U_p=0$.}
\label{fig:S_MomentumOrder_Dzeta0}
\end{figure}

To isolate the effect of the momentum-measurement noises, we repeated the simulations of Fig.~\ref{fig:DipoleOrder} with $D=D_\zeta=0$, keeping $D_\chi=D_r/2$ and all other parameters (Figs.~\ref{fig:S_DipoleOrder_Dzeta0} and \ref{fig:S_MomentumOrder_Dzeta0}). The transition stays at nearly the same noise strength, with susceptibility maxima at $D_r\approx0.95$--$1.0$ compared with $0.92$--$0.97$ for $D_\zeta=0.3$, but the finite-size behaviour differs. In the ordered phase, $U_d$ increases with $N$ (from $0.865$ for $N=200$ to $0.924$ for $N=10^4$ at $D_r\approx0.81$) and the curves of different sizes cross at $D_r\approx1.05$--$1.15$, as expected for long-range order \cite{TonerTu1995,TonerTu1998}, whereas for $D_\zeta=0.3$ they nearly coincide, as for quasi-long-range order. The maximum of $\chi_d$ grows as $L^{1.6}$ instead of $L^{1.8}$, and for $N=10^4$ $U_d$ has a marginal negative minimum, $-0.03\pm0.01$ at $D_r\approx1.68$. The momentum directions follow the dipoles more closely than for $D_\zeta=0.3$: $\Phi_p\approx\Phi_d\approx0.98$ for $D_r\to0$ (compared with $\Phi_p\approx0.84$), $U_p\approx U_d$ at all $D_r$, and the maxima of $\chi_p$ lie at the same $D_r$ as those of $\chi_d$, with about half their height.

\subsection{Finite-size scaling}\label{sec:FSS_S}
We test whether the data of Figs.~\ref{fig:DipoleOrder} and \ref{fig:S_DipoleOrder_Dzeta0} obey the finite-size scaling of a continuous transition, $\Phi_d=L^{-\beta/\nu}F_\Phi(x)$, $\chi_d=L^{\gamma/\nu}F_\chi(x)$ and $U_d=F_U(x)$, with $x=(D_r-D_c)L^{1/\nu}$ and a critical point $D_c$ and exponent $\nu$ common to all three quantities. The parameters $(D_c,1/\nu,\beta/\nu,\gamma/\nu)$ are obtained by minimising the mean collapse quality $S$ of the three quantities, where $S$ is the mean squared deviation of each data point from the interpolation of the curves of the other sizes, in units of the combined statistical errors, so that $S\approx1$ for a collapse within the errors. We use $N\ge1000$ and $0.52\le D_r\le1.4$; the quoted errors are statistical only, from fits to resampled data.

\begin{figure}[h]
\centering
\includegraphics[width=0.85\textwidth]{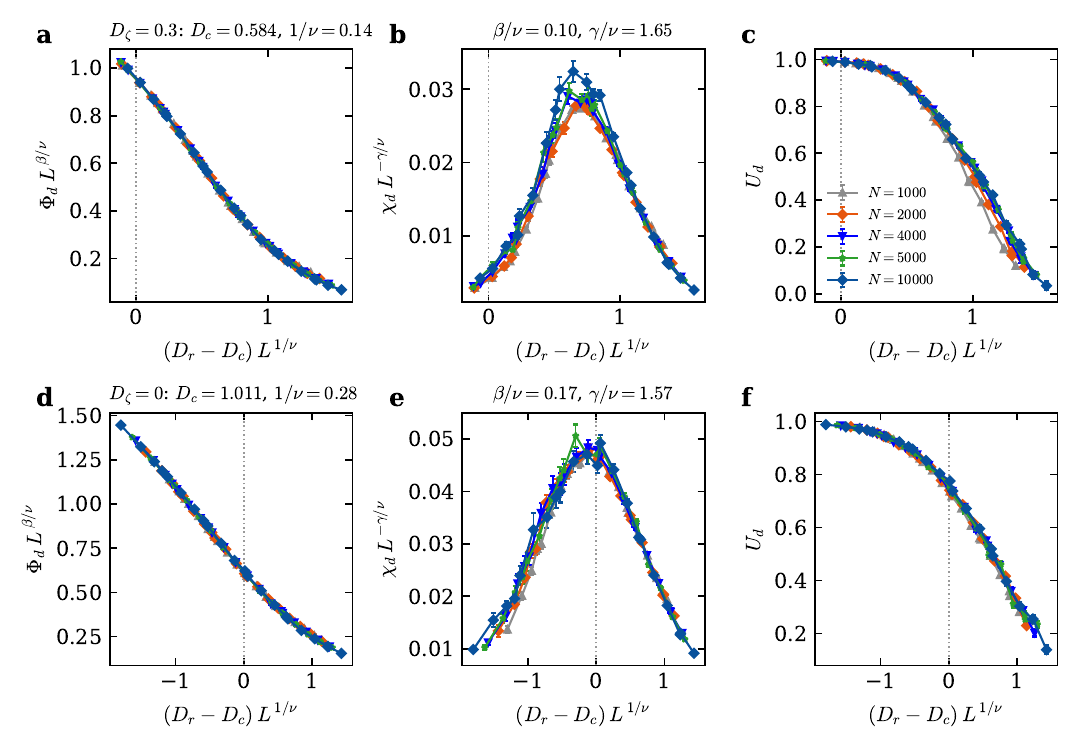}
\caption{Finite-size scaling collapses of the dipole order parameter $\Phi_d$, its susceptibility $\chi_d$ and its Binder cumulant $U_d$, with $D_c$ and $\nu$ common to the three quantities, for (a)--(c) $D=0.15$, $D_\zeta=0.3$ (data of Fig.~\ref{fig:DipoleOrder}) and (d)--(f) $D=D_\zeta=0$ (data of Fig.~\ref{fig:S_DipoleOrder_Dzeta0}); in both cases $D_\chi=D_r/2$, $\gamma=\kappa=\lambda=\mu=1$, $r_d=1$, $\rho=1$. Sizes $N=1000$--$10^4$ and $0.52\le D_r\le1.4$ are used; the fitted parameters are given above the panels. Collapse qualities: $S=7.5$ (a--c) and $S=1.9$ (d--f).}
\label{fig:S_FSS}
\end{figure}

Without the momentum-measurement noises ($D=D_\zeta=0$), a common collapse of reasonable quality exists [Fig.~\ref{fig:S_FSS}(d)--(f)], with $S=1.9$ ($0.5$, $2.3$ and $3.0$ for $\Phi_d$, $\chi_d$ and $U_d$), $D_c=1.011(4)$, $1/\nu=0.282(3)$, $\beta/\nu=0.170(3)$ and $\gamma/\nu=1.569(6)$, close to the hyperscaling relation $\gamma/\nu+2\beta/\nu=d=2$. However, collapsing each quantity separately gives better collapses but different parameters, $D_c=1.15$, $0.95$ and $1.06$ and $1/\nu=0.40$, $0.28$ and $0.23$ for $\Phi_d$, $\chi_d$ and $U_d$, which differ far beyond the statistical errors; the common fit is a compromise. Together with the large value of $\nu\approx3.5$, this indicates strong corrections to scaling, or a crossover rather than a critical point, at the accessible sizes. The momentum directions give similar results ($D_c=1.034$, $1/\nu=0.27$, $S=1.9$).

With the multiplicative noise ($D_\zeta=0.3$), no common collapse exists [Fig.~\ref{fig:S_FSS}(a)--(c)]. The best fit has $S=7.5$, mostly from $\chi_d$ ($S=9.2$) and $U_d$ ($S=12.5$), with $D_c=0.58$, far below the susceptibility maxima, and $1/\nu=0.14$; the spread of $U_d$ is visible in Fig.~\ref{fig:S_FSS}(c). The reason is that $U_d$ hardly depends on $N$ over a wide range of $D_r$ (Fig.~\ref{fig:DipoleOrder}c), so that the Binder cumulants of different sizes do not cross and $U_d$ alone would collapse only for $1/\nu\to0$, while $\Phi_d$ and $\chi_d$ require a finite $1/\nu$. The same holds for the momentum directions ($S=11.4$). A Binder cumulant independent of the system size, together with a slow, power-law-like decrease of $\Phi_d$ with $N$ in the ordered regime, is characteristic of quasi-long-range order, as in the two-dimensional XY model, rather than of a conventional critical point. The multiplicative noise thus changes the finite-size behaviour qualitatively, while leaving the position of the susceptibility maxima nearly unchanged. In neither case do the accessible sizes allow reliable critical exponents, and the nature of the transition remains open.

\subsection{Error estimates and combination of runs}
Successive time steps of a realisation are strongly correlated, whereas different realisations are independent. Errors of
the non-linear estimators $U$ and $\chi$ are therefore obtained with the jackknife method over realisations \cite{Efron1982}: from the
time averages $(\overline{\Phi},\overline{\Phi^2},\overline{\Phi^4})_k$ of each realisation $k=1,\dots,\mc{N}_{tr}$, leave-one-out estimates $U_{(k)}$ and
$\chi_{(k)}$ are formed, and $\delta U^2=\frac{\mc{N}_{tr}-1}{\mc{N}_{tr}}\sum_k(U_{(k)}-\bar U)^2$, and likewise for $\chi$. Runs with different random
seeds, or on coarse and fine grids of $D_r$, are combined exactly by pooling the raw moments $\langle\Phi\rangle$, $\langle\Phi^2\rangle$ and
$\langle\Phi^4\rangle=(2-U)\langle\Phi^2\rangle^2$ with weights given by the numbers of samples, and recomputing $\chi$ and $U$ from the pooled moments.
The location $D_r^*(N)$ and height $\chi_{\max}(N)$ of the susceptibility maximum are obtained from weighted quadratic fits around
the maximum.

\section{Non-reciprocal interaction in the semiclassical limit of monitored
quantum rotors}\label{sec:NonReciprocalRotor_S}
The derivation of the semiclassical Eq.\eqref{eq:NonReciprocal_XY} for the dynamics of the planar rotors on a lattice of Sec.\ref{sec:NonReciprocal_Rotor} follows steps similar to those described in Sec.~\ref{sec:ActiveRotor_S} above. The monitoring protocol, involving the Kraus operator for dipole operator and non-reciprocal feedback, has been discussed in Sec.\ref{sec:NonReciprocal_Rotor}. The density matrix evolution of the rotors can be written as 
\begin{align}
\rho(t_{n}^{+},\{\xi_{n},\xi\})= & \prod_{i}\left(U_{in}M_{in}\right)e^{-\mathrm{i}\mathcal{H}_{s}\delta t/\hbar}\rho(t_{n-1}^{+},\{\xi\})\prod_{i}e^{\mathrm{i}\mathcal{H}_{s}\delta t/\hbar}\left(M_{in}U_{in}^{\dagger}\right).
\end{align}
The evolution can be written in terms of a Schwinger--Keldysh generating function
\begin{subequations}
\begin{align}
Z[t_f,\{\xi\}]
= & \int\mathcal{D}[\theta,L]e^{\frac{\mathrm{i}}{\hbar}S[\theta,L,\xi]}\langle\theta_{+}(t_{0})|\rho_{0}|\theta_{-}(t_{0})\rangle
\end{align}
Here $\rho_{0}$ is the initial density matrix. The action is given
by
\begin{align}
S[\theta,L,\xi]= & \int_{0}^{t_{f}}dt\sum_{s=\pm}s\left[\sum_{i}\left(-\frac{L_{is}^{2}}{2I}+\dot{\theta}_{is}L_{is}\right) +\sum_{ij}\gamma_{ij}(\boldsymbol{\xi}_{i})\boldsymbol{\xi}_{j}\cdot\boldsymbol{d}_{i}+\sum_{i}\frac{\mathrm{i}s\hbar}{2\Delta}(\boldsymbol{\xi}_{i}-\boldsymbol{d}_{i})^{2}\right]
\end{align}
\end{subequations}

In the above, we have defined $I/\hbar^{2}\to I$. Now, we make Keldysh
rotations into classical $\phi_{ic}\equiv \phi_{i}$ and quantum components
$\phi_{iq}$, i.e., $\phi_{is}=\phi_{i}+s\phi_{iq}$ ($\phi=\theta,L$).
These lead to the following action
\begin{align*}
S= & 2\int_{0}^{t_{f}}dt\left[\sum_{i}(-\frac{1}{I}L_{i}L_{iq}+\dot{\theta}_{i}L_{iq}+L_{i}\dot{\theta}_{iq})+\sum_{ij}\gamma_{ji}(\boldsymbol{\xi}_{i})\boldsymbol{\xi}_{j}\cdot\boldsymbol{d}_{iq}) +\sum_{is}\frac{\mathrm{i}\hbar}{2\Delta}(\boldsymbol{\xi}_{i}-\boldsymbol{d}_{is})^{2}\right]
\end{align*}
To take the semiclassical limit, we make the transformation $\phi_{q}/\hbar\to \phi_{q}$
, expand in powers of $\hbar$, and take $\Delta/\hbar^2\to\Delta$ such that
\begin{align*}
\frac{1}{ 2\Delta \hbar^2}\sum_{s}\left(\boldsymbol{\xi}_{i}-\boldsymbol{d}_{is}\right)^{2}\approx & \frac{\left(\boldsymbol{\xi}_{i}-\boldsymbol{d}_{i}\right)^{2}}{\Delta \hbar^2}+\frac{1}{\Delta}\boldsymbol{d}_{iq}^{2}+\mathcal{O}(\hbar)+\cdots
\end{align*}
As a result, the quantum trajectory is fixed by $\{\bs{\xi}_(t)\}=\{\bs{d}_i(t)\}$.
 We introduce the Hubbard--Stratonovich noise field,
\begin{align*}
e^{-\frac{1}{\Delta}\sum_{i}\int dt\boldsymbol{d}_{iq}^{2}}\propto & \int\mathcal{D}\boldsymbol{\eta}e^{\int dt\sum_{i}[-\Delta\boldsymbol{\eta}_{i}^{2}+2\mathrm{i}\boldsymbol{\eta}_{i}\cdot\boldsymbol{d}_{iq}]},
\end{align*}
to obtain the semiclassical generating function,
\begin{align*}
Z\propto & \int\mathcal{D}[\theta,L,\xi]\mathcal{D}\boldsymbol{\eta}e^{-\sum_{i}\frac{\Delta}{\hbar^{2}}\int dt\boldsymbol{\eta}_{i}^{2}}e^{\frac{\mathrm{i}}{\hbar}S[\theta,L,\eta]},
\end{align*}
and the action
\begin{align*}
\frac{S}{\hbar}= & 2\int dt\left[\sum_{i}(-\frac{1}{I}L_{i}L_{iq}+\dot{\theta}_{i}L_{iq}-\dot{L}_{i}\theta_{iq} +\sum_{j}\gamma_{ij}(\boldsymbol{\xi}_{i})\boldsymbol{\xi}_{j}\cdot\boldsymbol{d}_{iq}+\bs{\eta}_i\cdot \bs{d}_{iq}\right]\\
d_{i}^{x}= & \cos\theta_{i},\hspace{1em}d_{iq}^{x}=-\sin\theta_{i}\theta_{iq}\\
d_{i}^{y}= & \sin\theta_{i},\hspace{1em}d_{iq}^{y}=\cos\theta_{i}\theta_{iq}
\end{align*}
Here,
\begin{align*}
\sum_{ij}\gamma_{ij}(\boldsymbol{\xi}_{i})\boldsymbol{\xi}_{j}\cdot\boldsymbol{d}_{iq}
\simeq & \sum_{ij}\gamma_{ij}(\theta_{i})\sin(\theta_{j}-\theta_{i})\theta_{iq}
\end{align*}
For the noise term, we get
\begin{align*}
\sum_{i}\boldsymbol{\eta}_{i}\cdot\boldsymbol{d}_{iq}= & \sum_{i}\varphi_{i}\theta_{iq},~~~~
\varphi_{i}=  (-\sin\theta_{i}\eta_{i}^{x}+\cos\theta_{i}\eta_{i}^{y})\\
\langle\eta_{i}^{\mu}(t)\eta_{j}^{\nu}(t')\rangle= & \frac{1}{2\Delta}\delta_{ij}\delta^{\mu\nu}\delta(t-t')~~~~\Rightarrow\langle\varphi{}_{i}(t)\varphi_{j}(t')\rangle=  \frac{1}{2\Delta}\delta_{ij}\delta(t-t')
\end{align*}
The above lead to the action of Eq.\eqref{eq:S_NonReciprocal}. Subsequently, integrating out the quantum components from the generating function, we get the semiclassical Eq.\eqref{eq:NonReciprocal_XY} for the non-reciprocally interacting rotors.

\section{Semiclassical dynamics of monitored particles with momentum measurements}\label{sec:ActiveParticles}

In Sec.\ref{sec:ActiveParticles}, we consider a model similar to that of Sec.\ref{sec:ActiveRotor}, albeit simpler, having particles without any internal degrees of freedom, unlike the dipolar particles of Sec.\ref{sec:ActiveRotor}. We perform only measurements collective momentum operators, like that of Eq.\eqref{eq:MeasOp_p}, 
\begin{align}
\hat{\boldsymbol{p}}_{R}= & \frac{1}{2}\sum_{i}\left[\hat{\boldsymbol{p}}_{i}f_{p}(\hat{\boldsymbol{r}}_{i}-\boldsymbol{R})+f_{p}(\hat{\boldsymbol{r}}_{i}-\boldsymbol{R})\hat{\boldsymbol{p}}_{i}\right]
\end{align}
with detectors placed on a square lattice $\{\bs{R}\}$ with lattice spacing $r_p$ and $f_p(r)=\exp{(-r^2/2r_p^2)}$. However, unlike that in Eq.\eqref{eq:MeasOp_p}, we now take $r_p\sim a$, inter-particle spacing. The rest of the measurement protocol is same as that for the momentum measurements in Sec.\ref{sec:ActiveRotor}, with the Kraus operator in Eq.\eqref{eq:Kraus_ActiveRotor} with $\phi=p$. Subsequently, we apply the non-linear feedbak of Eq.\eqref{eq:Feedback_Nonlinear} through the operator,
\begin{align*}
\hat{\boldsymbol{r}}_{R}= & \sum_{i}(\hat{\boldsymbol{r}}_{i}-\boldsymbol{R})f_p(\hat{\boldsymbol{r}}_{i}-\boldsymbol{R})
\end{align*}
as discussed in Sec.\ref{sec:ActiveParticles}. As earlier, the density matrix evolution is obtained as,
\begin{align*}
\rho(t_{n}^{+},\{\xi_{n},\xi\})= & \prod_{R}(U_{pRn}M_{pRn})e^{-\mathrm{i}\mathcal{H}_{s}\delta t/\hbar}\rho(t_{n-1}^{+},\{\xi\})e^{\mathrm{i}\mathcal{H}_{s}\delta t/\hbar}\prod_{R}(M_{pRn}U_{pRn}^{\dagger}).
\end{align*},
with corresponding Schwinger--Keldysh generating function and action,
\begin{align*}
Z[\{\xi\}]= 
= & \int\mathcal{D}[\boldsymbol{r},\boldsymbol{p}]e^{\frac{\mathrm{i}}{\hbar}S[\boldsymbol{r},\boldsymbol{p},\boldsymbol{\xi}]}\langle\boldsymbol{r}_{+}(t_{0})|\rho_{0}|\boldsymbol{r}_{-}(t_{0})\rangle\\
S[\boldsymbol{r},\boldsymbol{p},\boldsymbol{\xi}]= & \int_{t_{0}}^{t_{f}}dt\sum_{s=\pm}s\left[\sum_{i}\left(-\frac{\boldsymbol{p}_{is}^{2}}{2m}+\dot{\boldsymbol{r}}_{is}\cdot\boldsymbol{p}_{is}\right)-U(\{\boldsymbol{r}_{is}\})+\sum_{R}(\gamma-\beta\xi_{pR}^{2})\boldsymbol{\xi}_{pR}\cdot\boldsymbol{r}_{Rs}+\sum_{R}\frac{\mathrm{i}s\hbar}{2\Delta}(\boldsymbol{\xi}_{pR}-\boldsymbol{p}_{Rs})^{2}\right]
\end{align*}
We now follow the same procedure as discussed above for the other models, i.e., we write the action in terms of classical and quantum components of the fields, scale the quantum components $\phi_{iq}/\hbar\to \phi_{iq}$ with $\Delta_p/\hbar^2\to \Delta_p$, to obtain the semiclassical action,
\begin{align*}
\frac{S}{\hbar}= & 2\int dt\left[\sum_{i}\left(-\frac{1}{m}\boldsymbol{p}_{i}\cdot\boldsymbol{p}_{iq}-\partial_{\boldsymbol{r}_{i}}U(\{\boldsymbol{r}_{i}\})\cdot\boldsymbol{r}_{iq}+\boldsymbol{r}_{i}\cdot\boldsymbol{p}_{iq}-\dot{\boldsymbol{p}}_{i}\cdot\boldsymbol{r}_{iq}\right)+\sum_{R}\left\{(\gamma-\beta p_{R}^{2})\boldsymbol{p}_{R}\cdot\boldsymbol{r}_{Rq}+\mathrm{i}\frac{\hbar^{2}}{\Delta_p}\boldsymbol{p}_{Rq}^{2}\right\}\right]
\end{align*}
where the quantum trajectory is given by $\{\bs{\xi}_{pR}\}=\{\bs{p}_R\}$. Introducing the Hubbard--Stratonovich noise field through,
\begin{align*}
e^{-\frac{1}{\Delta}\sum_{R}\int dt\boldsymbol{p}_{Rq}^{2}}\propto & \int\mathcal{D}\boldsymbol{\eta}e^{\int dt\sum_{R}[-\Delta_p\boldsymbol{\eta}_{R}^{2}+2\mathrm{i}\boldsymbol{\eta}_{R}\cdot\boldsymbol{p}_{Rq}]},
\end{align*}
and using Eqs.\eqref{eq:r_clq_S}, \eqref{eq:p_clq_S} and Eq.\eqref{eq:ff}, however with $(r_{ij})_{i\neq j}\simeq r_p$, we get
\begin{align*}
\sum_{R}\boldsymbol{p}_{R}\cdot\boldsymbol{r}_{Rq}= & \sum_{ij}\ell(r_{ij})\left[\frac{1}{2}\boldsymbol{p}_{j}-\frac{1}{4r_{p}^{2}}(\boldsymbol{p}_{j}\cdot\boldsymbol{r}_{ij})\boldsymbol{r}_{ij}\right]\cdot\boldsymbol{r}_{iq}\\
&\approx \frac{1}{2}\sum_{ij} \ell(r_{ij}) \bs{p}_j.
\end{align*}
In the above, we neglect the second term since only $r_{ij}/r_p<1$ contributes to the therm due to the presence of the Gaussian function $\ell(r_{ij})$.
Similarly, we neglect the non-local parts in the non-linear feedback term and approximate
it as
\begin{align*}
\sum_{R}p_{R}^{2}\boldsymbol{p}_{R}\cdot\boldsymbol{r}_{Rq}\approx & \sum_{i}p_{i}^{2}\boldsymbol{p}_{i}\cdot\boldsymbol{r}_{iq}+\cdots
\end{align*}

Following steps similar to those in Eqs.\eqref{eq:eta_p_S}, we get
\begin{align*}
\sum_{R}\boldsymbol{\eta}_{pR}\cdot\boldsymbol{p}_{R}
= & \sum_{i}\left(\boldsymbol{\eta}_{i}\cdot\boldsymbol{p}_{iq}+\boldsymbol{\zeta_{i}}\cdot\boldsymbol{r}_{iq}\right)\\
\boldsymbol{\eta}_{i}\equiv & \sum_{R}f(\boldsymbol{r}_{i}-\boldsymbol{R})\boldsymbol{\eta}_{pR},~~~~\boldsymbol{\zeta}_{i}\equiv  \sum_{R}\partial_{\boldsymbol{r}_{i}}f(\boldsymbol{r}_{i}-\boldsymbol{R})\left(\boldsymbol{p}_{i}\cdot\boldsymbol{\eta}_{pR}\right)
\end{align*}
Since $\boldsymbol{\eta}_{pR}$ is a white noise,
\begin{align*}
\langle\eta_{i}^{\mu}(t)\eta_{j}^{\nu}(t')\rangle \simeq & \frac{\pi}{2\Delta_p}\ell(r_{ij})\delta^{\mu\nu}\delta(t-t')\approx \frac{\pi}{2\Delta_p}\delta_{ij}\delta^{\mu\nu}\delta(t-t')\\
\langle\zeta_{i}^{\mu}(t)\zeta_{j}^{\nu}(t')\rangle \simeq & \frac{\pi}{2\Delta_p}p_{i}^{2}\frac{1}{2r_{p}^{2}}\left[\delta^{\mu\nu}-\frac{(r_{i}^{\mu}-r_{j}^{\mu})(r_{i}^{\nu}-r_{j}^{\nu})}{2r_{p}^{2}}\right]\ell(r_{ij})\delta(t-t')
\end{align*}
We define,
\begin{align*}
\boldsymbol{\zeta}_{i}\to & p_{i}\boldsymbol{\zeta}_{i},~~~~
\langle\zeta_{i}^{\mu}(t)\zeta_{j}^{\nu}(t')\rangle\approx \frac{\pi}{4\Delta_{p}r_p^2}\left[\delta^{\mu\nu}-\frac{(r_{i}^{\mu}-r_{j}^{\mu})(r_{i}^{\nu}-r_{j}^{\nu})}{2r_{d}^{2}}\right]\ell(r_{ij})\delta(t-t')\approx \frac{\pi}{4\Delta_{p}r_p^2}\delta_{ij}\delta^{\mu\nu}\delta(t-t')
\end{align*}
Furthermore, we can look at cross correlations between $\boldsymbol{\eta}_{i}$
and $\boldsymbol{\zeta}_{i}$,
\begin{align*}
\langle\zeta_{i}^{\mu}(t)\eta_{j}^{\nu}(t')\rangle \simeq & \frac{\pi}{2\Delta_{p}}\left(\sum_{\alpha}p_{i}^{\alpha}\right)\frac{1}{2r_{p}^{2}}(r_{i}^{\mu}-r_{j}^{\mu})\ell(r_{ij})\delta(t-t')\approx 0
\end{align*}
In numerical calculations, we neglect the spatial correlations as indicated above by ``$\approx$".

Finally integrating out the quantum components of the fields from the SK generating function, redefining $(1/2)\gamma \ell(0)\to \gamma$ and replacing $(1/2)\sum_{j\neq i } \ell(r_{ij}) \bs{p}_j \to \lambda \sum_{j\neq i; r_{ij}\leq r_p}\bs{p}_j$, we get the semiclassical Eqs.\eqref{eq:ActiveParticles} of the main text in Sec.\ref{sec:ActiveParticles}.


\section{Rayleigh--Helmholtz particles: single-particle dynamics and stationary distributions}\label{sec:SingleLandau_S}

In this section we consider the single-particle limit of the Rayleigh--Helmholtz particles of Eqs.~\eqref{eq:r_particle} and \eqref{eq:p_particles}, i.e., a non-interacting
particle ($U=0$, $\lambda=0$), and derive the exact results that serve as references for the many-particle simulations of
Sec.~\ref{sec:NumericsLandau_S}. With the noise correlations of Eqs.~\eqref{eq:Noise_eta} and \eqref{eq:Noise_zeta}, the momentum
diffusion constant $D_\zeta\equiv bD$ [Eq.~\eqref{eq:S_Dchi_Dzeta}] and the multiplicative noise interpreted in the It\^o sense, the
dynamics reads
\begin{align}
d\bs{r}=\bs{p}\,dt+\sqrt{2D}\,d\bs{W}^\eta,\qquad
d\bs{p}=(\gamma-up^2)\,\bs{p}\,dt+\sqrt{2D_\zeta}\,p\,d\bs{W}^\zeta,
\label{eq:S_Landau_single}
\end{align}
where $p=|\bs{p}|$ and $\bs{W}^{\eta},\bs{W}^{\zeta}$ are independent two-dimensional Wiener processes. The correlators of $\bs{\eta}$ and
$\bs{\zeta}$ obtained in Sec.~\ref{sec:ActiveParticles} have the ratio $\langle\zeta\zeta\rangle/\langle\eta\eta\rangle=1/(2r_p^2)$, i.e.,
$b=1/(2r_p^2)=1/2$ and $D_\zeta=D/2$ for $r_p=1$; in this section we keep $D_\zeta$ general. Without noise, $\bs{p}=0$ is unstable and
the circle $p=p^*\equiv\sqrt{\gamma/u}$ is a stable manifold: the nonlinear feedback $u$ saturates the exponential growth generated by the
positive linear feedback $\gamma$ and selects a preferred speed $p^*$.

\subsection{Polar decomposition}
Write $\bs{p}=p\,\hat{\bs{p}}$ with $\hat{\bs{p}}=(\cos\theta,\sin\theta)$ and $\hat{\bs{p}}_\perp=(-\sin\theta,\cos\theta)$. The diffusion
matrix of $\bs{p}$ is $2D_\zeta p^2\mathbbm{1}$. It\^o's formula for $p$ and $\theta$, with $\partial_{p_\alpha}p=\hat p_\alpha$,
$\nabla_{\bs{p}}^2p=1/p$ and $\nabla_{\bs{p}}^2\theta=0$, gives
\begin{align}
dp=\left[(\gamma+D_\zeta)\,p-u\,p^3\right]dt+\sqrt{2D_\zeta}\,p\,dW_\parallel,\qquad
d\theta=\sqrt{2D_\zeta}\,dW_\perp,
\label{eq:S_Landau_polar}
\end{align}
with $dW_\parallel=\hat{\bs{p}}\cdot d\bs{W}^\zeta$ and $dW_\perp=\hat{\bs{p}}_\perp\cdot d\bs{W}^\zeta$. Rotating a Wiener vector by a
state-dependent angle preserves its law (L\'evy's characterisation), so $W_\parallel$ and $W_\perp$ are independent standard Wiener
processes. The drift $D_\zeta p$ is the It\^o correction due to the curvature of the polar coordinates; it cancels the It\^o correction of the
logarithm, so that $d\ln p=(\gamma-up^2)\,dt+\sqrt{2D_\zeta}\,dW_\parallel$. Two consequences follow.
\begin{itemize}
\item The direction of the momentum performs free Brownian motion, independent of the speed, with rotational diffusion constant
$D_\zeta=bD$: $\langle\hat{\bs{p}}(t)\cdot\hat{\bs{p}}(0)\rangle=e^{-D_\zeta|t|}$ [cf. Eq.~\eqref{eq:S_DipoleCorr}]. The multiplicative noise
thus plays the role of the rotational noise of the rotors of Sec.~\ref{sec:SingleRotor_S} and sets the persistence time $1/D_\zeta$ of the motion.
\item The speed obeys a closed one-dimensional equation. The drift of $\ln p$ is positive for $p<p^*$, so that the origin, although an invariant
point of Eq.~\eqref{eq:S_Landau_single}, is repelling and cannot be reached from $p>0$. In simulations, particles must therefore start with
non-zero momenta (Sec.~\ref{sec:NumericsLandau_S}).
\end{itemize}
If the multiplicative noise were interpreted in the Stratonovich sense, all results of this section would hold with $\gamma\to\gamma+D_\zeta$.

\subsection{Stationary distributions}
The probability density $P(\bs{r},\bs{p},t)$ of Eq.~\eqref{eq:S_Landau_single} obeys the Fokker--Planck equation
\begin{align}
\partial_tP=-\nabla_{\bs{r}}\cdot(\bs{p}P)+D\nabla_{\bs{r}}^2P-\nabla_{\bs{p}}\cdot\left[(\gamma-up^2)\bs{p}P\right]+D_\zeta\nabla_{\bs{p}}^2\left(p^2P\right).
\label{eq:S_Landau_FP}
\end{align}
The stationary density is uniform in space and, by rotational symmetry, a function of $p$ only. For the speed density
$\rho(p)=2\pi p\,P_{\rm st}(p)$, the vanishing of the radial probability current in the It\^o equation \eqref{eq:S_Landau_polar},
$[(\gamma+D_\zeta)p-up^3]\rho=D_\zeta\partial_p(p^2\rho)$, gives $\partial_p\ln\rho=(\gamma/D_\zeta-1)/p-up/D_\zeta$, hence
\begin{align}
\rho_{\rm st}(p)=\frac{2c^\nu}{\Gamma(\nu)}\,p^{2\nu-1}e^{-cp^2},\qquad \nu=\frac{\gamma}{2D_\zeta},\quad c=\frac{u}{2D_\zeta}.
\label{eq:S_Landau_rho}
\end{align}
Equivalently, $p^2$ is Gamma distributed with shape $\nu$ and rate $c$, and the momentum density in the plane is
$P_{\rm st}(\bs{p})\propto p^{\gamma/D_\zeta-2}e^{-up^2/2D_\zeta}$. The moments are
\begin{align}
\langle p^{2k}\rangle=\frac{\Gamma(\nu+k)}{\Gamma(\nu)\,c^k},\qquad
\langle p^2\rangle=\frac{\gamma}{u},\quad {\rm Var}(p^2)=\frac{2D_\zeta\gamma}{u^2},\quad
\langle p\rangle=\sqrt{\frac{2D_\zeta}{u}}\,\frac{\Gamma(\nu+\frac12)}{\Gamma(\nu)}.
\label{eq:S_Landau_moments}
\end{align}
The mean-square momentum $\langle p^2\rangle=\gamma/u$ is thus independent of the noise strength: the noise changes only the shape of the
distribution. Several features are worth noting.
\begin{itemize}
\item Because of the cubic term, the tails are Gaussian, $\propto e^{-up^2/2D_\zeta}$, and all moments are finite. This is in contrast
to the rotor model [Eq.~\eqref{eq:S_tail}], where the multiplicative noise generates power-law tails without such a term.
\item For $D_\zeta\ll\gamma$ the speed is concentrated in a narrow shell around $p^*$ of relative width $\simeq\sqrt{D_\zeta/2\gamma}$. The speed
density $\rho_{\rm st}(p)$ has its maximum at $p=\sqrt{(\gamma-D_\zeta)/u}$ for $D_\zeta<\gamma$, and diverges as $p^{\gamma/D_\zeta-1}$ at
small $p$ for $D_\zeta>\gamma$. The density in the momentum plane has a ring-shaped maximum at $p=\sqrt{(\gamma-2D_\zeta)/u}$ for
$D_\zeta<\gamma/2$ and an (integrable) peak at the origin for $D_\zeta>\gamma/2$. These are noise-induced changes in the shape of the
distribution, not phase transitions (cf.\ Sec.~\ref{sec:SteadyState_S}).
\item The stationary state has no probability currents, unlike the steady state of the self-propelled rotor, and is reached from every initial
condition with $p>0$.
\end{itemize}

\subsection{Persistent motion and effective diffusion constant}
In the stationary state, $\langle\Delta\bs{r}^2(t)\rangle=4Dt+2\int_0^t(t-\tau)\langle\bs{p}(\tau)\cdot\bs{p}(0)\rangle d\tau$. Since the angular increment over a time $\tau$ is Gaussian with variance $2D_\zeta\tau$ and independent of the speed [Eq.~\eqref{eq:S_Landau_polar}], $\langle\bs{p}(\tau)\cdot\bs{p}(0)\rangle=\langle p(\tau)p(0)\rangle\,e^{-D_\zeta\tau}$ exactly. The MSD therefore crosses over from $4Dt$ at short times to $4D_{\rm eff}t$ at long times, with $D_{\rm eff}=D+\frac12\int_0^\infty\langle p(\tau)p(0)\rangle e^{-D_\zeta\tau}d\tau$. For $D_\zeta\ll\gamma$, the speed stays close to $p^*$, $\langle p(\tau)p(0)\rangle\simeq p^{*2}$, and
\begin{align}
D_{\rm eff}\simeq D+\frac{p^{*2}}{2D_\zeta}=D+\frac{\gamma}{2uD_\zeta},
\label{eq:S_Landau_Deff}
\end{align}
the active-Brownian result with swim speed $p^*$ and rotational diffusion constant $D_\zeta$ \cite{Romanczuk2012}. The exact value follows from the speed process alone: $\int_0^\infty\langle p(\tau)p(0)\rangle e^{-D_\zeta\tau}d\tau=\langle p\,(D_\zeta-\mathcal{L})^{-1}p\rangle$, where $\mathcal{L}=(\gamma-ue^{2x})\partial_x+D_\zeta\partial_x^2$ is the generator of the speed dynamics in the variable $x=\ln p$ and the average is over $\rho_{\rm st}$ [Eq.~\eqref{eq:S_Landau_rho}]. Solving $(D_\zeta-\mathcal{L})g=e^x$ numerically gives
\begin{align}
D_{\rm eff}=D+\frac12\langle p\,g(\ln p)\rangle .
\label{eq:S_Landau_Deff_exact}
\end{align}
For $D=0$, $\gamma=1$, $u=1/4$ and $D_\zeta/\gamma=0.05$, $0.1$ and $0.2$, Eq.~\eqref{eq:S_Landau_Deff_exact} lies $2.4\%$, $4.6\%$ and $8.5\%$ below the estimate~\eqref{eq:S_Landau_Deff}, in agreement with simulations ($3\%$, $4\%$ and $9\%$, statistical error $\approx1\%$).

\begin{figure}[h]
\centering
\includegraphics[width=\textwidth]{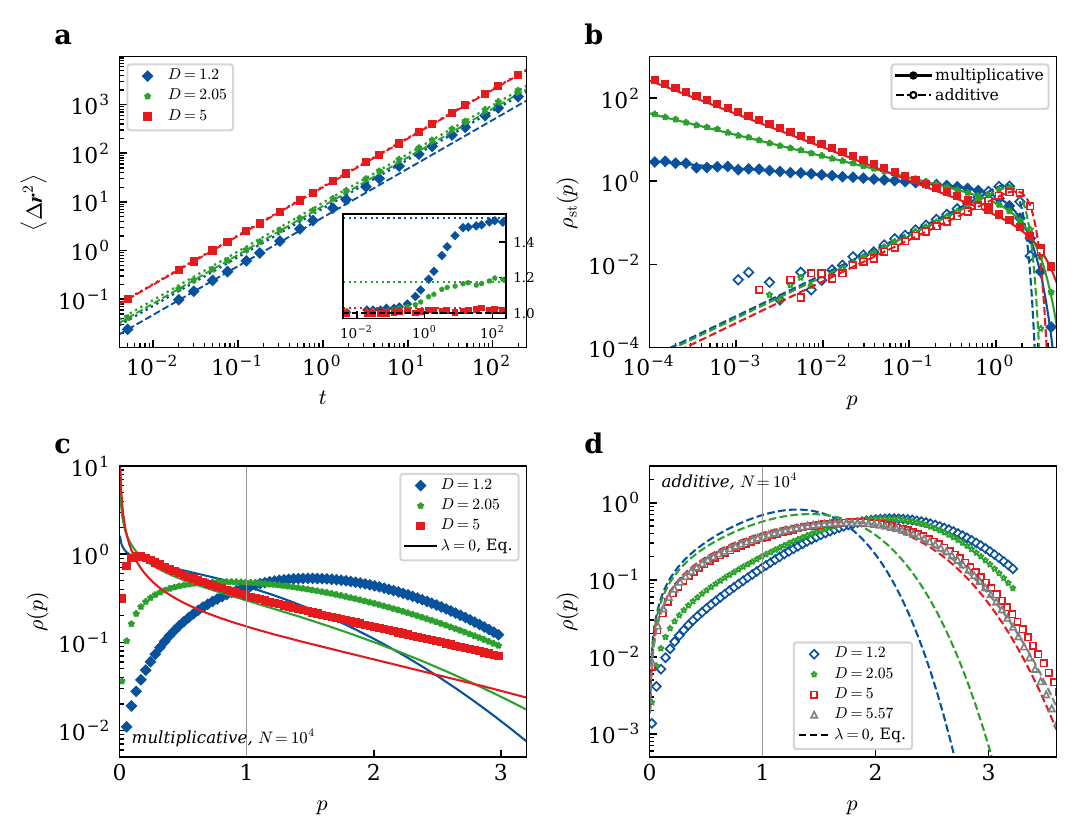}
\caption{Single and interacting Rayleigh--Helmholtz particles, $\gamma=u=1/2$, for $D=1.2$, $2.05$ and $5$ (below, near and above the flocking transition of the interacting system with multiplicative noise). (a) Mean-square displacement of a single particle with multiplicative noise $D_\zeta=D/2$, from simulations of Eq.~\eqref{eq:S_Landau_single} (symbols); the dashed lines are the short-time asymptotes $4Dt$ and the dotted lines the long-time asymptotes $4D_{\rm eff}t$ with the exact $D_{\rm eff}$ of Eq.~\eqref{eq:S_Landau_Deff_exact}. Inset: $\langle\Delta\bs{r}^2\rangle/4Dt$ versus $t$, showing the crossover from $1$ (dashed) to $D_{\rm eff}/D$ (dotted). (b) Stationary speed density of a single particle with multiplicative noise $D_\zeta=D/2$ (filled symbols: simulations; solid lines: Eq.~\eqref{eq:S_Landau_rho}) and with additive noise $D_\chi=D/2$ (open symbols: simulations; dashed lines: Eq.~\eqref{eq:S_Landau_Padd}); $2\times10^4$ particles, time step $h=0.005$. (c) Speed distribution of $N=10^4$ interacting particles with multiplicative noise (symbols; $\lambda=1/2$, $r_p=1$, $\rho=1$, $t_f=1000$, data of Fig.~\ref{fig:LandauOrder}), compared with the single-particle result Eq.~\eqref{eq:S_Landau_rho} ($\lambda=0$, lines). (d) The same for additive noise $D_\chi=D/2$ (data of Fig.~\ref{fig:S_LandauOrder_add}), with the additional value $D=5.57$ in the disordered phase, compared with Eq.~\eqref{eq:S_Landau_Padd} (dashed lines). The vertical lines in (c,d) mark $p^*=1$.}
\label{fig:S_single_Landau}
\end{figure}

Figure~\ref{fig:S_single_Landau} illustrates these results for the parameters of the many-particle simulations ($\gamma=u=1/2$, $D_\zeta=D/2$) at $D=1.2$, $2.05$ and $5$, i.e., below, near and above the flocking transition ($D_c\approx2.1$, Sec.~\ref{sec:LandauFSS_S}), from simulations of $2\times10^4$ independent particles (Euler scheme for $\ln p$, $\theta$ and $\bs{r}$, $h=0.005$). The exact values $D_{\rm eff}=1.84$, $2.41$ and $5.14$ agree with the long-time slopes of the simulated MSD within $\approx2\%$ [panel (a)], whereas Eq.~\eqref{eq:S_Landau_Deff} is inaccurate for $D_\zeta\gtrsim\gamma$. The active contribution $D_{\rm eff}-D$ is only $53\%$, $18\%$ and $3\%$ of $D$: near and above the transition a single particle moves almost like a passive Brownian particle, and the order of the many-particle system is generated by the alignment rather than by single-particle persistence. The simulated speed densities agree with Eq.~\eqref{eq:S_Landau_rho} and diverge as $p^{2\nu-1}$ at small speeds [panel (b)], so that a sizeable fraction of the particles is nearly at rest ($25\%$ with $p<0.1$ at $D=2.05$); additive noise $D_\chi=D/2$ instead gives a density that vanishes $\propto p$ and peaks above $p^*$ [Eq.~\eqref{eq:S_Landau_Padd}]. In the interacting system [panels (c) and (d), $N=10^4$], the alignment term $\lambda\sum_j\Theta(r_p-r_{ij})\bs{p}_j$, which is not proportional to $\bs{p}_i$, acts on a slow particle like an additive force. With multiplicative noise it removes the weight at small speeds even in the disordered phase (fraction with $p<0.1$ reduced to $1\%$ at $D=2.05$), and in the ordered phase it raises the typical speed above $p^*$ for both types of noise. With additive noise, the interacting distribution in the disordered phase ($D=5.57$) is close to the single-particle one.

\subsection{Remarks on additive momentum noise}\label{sec:LandauAdditive_S}
The momentum measurements of Sec.~\ref{sec:ActiveParticles} generate multiplicative noise only. For comparison, and since an additive momentum noise $\bs{\chi}$ appears in the rotor model [Eq.~\eqref{eq:Noise_chi}], we consider the single particle with an additive momentum noise of strength $D_\chi$ in place of the multiplicative noise,
\begin{align}
d\bs{r}=\bs{p}\,dt+\sqrt{2D}\,d\bs{W}^\eta,\qquad
d\bs{p}=(\gamma-up^2)\,\bs{p}\,dt+\sqrt{2D_\chi}\,d\bs{W}^\chi.
\label{eq:S_Landau_add}
\end{align}
In polar variables, $dp=[\gamma p-up^3+D_\chi/p]\,dt+\sqrt{2D_\chi}\,dW_\parallel$ and $d\theta=(\sqrt{2D_\chi}/p)\,dW_\perp$: speed and direction are now coupled, with the speed-dependent rotational diffusion constant $D_\theta(p)=D_\chi/p^2$, and the drift $D_\chi/p$ makes $\bs{p}=0$ non-invariant. The zero-current condition $(\gamma-up^2)\bs{p}\,P=D_\chi\nabla_{\bs{p}}P$ gives the Boltzmann-like stationary density
\begin{align}
P_{\rm st}(\bs{p})\propto\exp\left[\frac{\gamma p^2-up^4/2}{2D_\chi}\right],
\label{eq:S_Landau_Padd}
\end{align}
with a maximum on the ring $p=p^*$, faster-than-Gaussian tails and a speed density $\rho(p)=2\pi pP_{\rm st}$ that vanishes $\propto p$ at small speeds and peaks above $p^*$. Since $q=p^2$ is a normal variable with mean $\gamma/u$ and variance $2D_\chi/u$ truncated to $q\ge0$,
\begin{align}
\langle p^2\rangle=\frac\gamma u+\sqrt{\frac{2D_\chi}{u}}\,\lambda_z,\qquad
{\rm Var}(p^2)=\frac{2D_\chi}{u}\left(1-z\lambda_z-\lambda_z^2\right),
\label{eq:S_Landau_add_moments}
\end{align}
with $z=\gamma/\sqrt{2uD_\chi}$, $\lambda_z=\varphi(z)/\Phi(z)$, and $\varphi$, $\Phi$ the standard normal density and distribution function. Unlike for multiplicative noise, $\langle p^2\rangle$ exceeds $\gamma/u$ and grows with $D_\chi$. For weak noise, $D_\theta\simeq D_\chi/p^{*2}$ and
\begin{align}
D_{\rm eff}\simeq D+\frac{p^{*4}}{2D_\chi}=D+\frac{\gamma^2}{2u^2D_\chi},
\label{eq:S_Landau_Deff_add}
\end{align}
a leading-order estimate that lies $7\%$ and $16\%$ above simulations for $2D_\chi/\gamma p^{*2}=0.05$ and $0.1$; the deviations exceed those for multiplicative noise because slow particles reorient faster. The two cases are compared in Table~\ref{tab:S_MultAdd}.

\begin{table}[h]
\centering
\begin{tabular}{l|l|l}
\hline\hline
 & multiplicative noise (Sec.~\ref{sec:SingleLandau_S}) & additive noise\\
\hline
speed and direction & independent, $D_\theta=D_\zeta$ & coupled, $D_\theta(p)=D_\chi/p^2$\\
$\langle p^2\rangle$ & $\gamma/u$ for all $D_\zeta$ & $\gamma/u+\sqrt{2D_\chi/u}\,\lambda_z>\gamma/u$\\
tails of $P_{\rm st}(\bs{p})$ & Gaussian, $e^{-up^2/2D_\zeta}$ & $e^{-up^4/4D_\chi}$\\
small speeds & $\propto p^{\gamma/D_\zeta-2}$ (divergent for $D_\zeta>\gamma/2$) & $P_{\rm st}(0)$ finite\\
speed distribution peak & $\sqrt{(\gamma-D_\zeta)/u}<p^*$ ($D_\zeta<\gamma$) & $\sqrt{[\gamma+\sqrt{\gamma^2+4uD_\chi}]/2u}>p^*$\\
origin $\bs{p}=0$ & invariant, repelling & not invariant\\
$D_{\rm eff}$ (weak noise) & $D+p^{*2}/2D_\zeta$ & $D+p^{*4}/2D_\chi$\\
\hline\hline
\end{tabular}
\caption{Single particle with multiplicative and with additive momentum noise.}
\label{tab:S_MultAdd}
\end{table}

\section{Numerical simulation of interacting Rayleigh--Helmholtz particles}\label{sec:NumericsLandau_S}

\subsection{Simulated equations and initial conditions}
We simulate Eqs.~\eqref{eq:r_particle} and \eqref{eq:p_particles} for $N$ particles in a periodic square box of side $L$ (density $\rho=N/L^2$),
with $U=0$ and the length unit $r_p=1$:
\begin{align}
d\bs{r}_i&=\bs{p}_i\,dt+\sqrt{2D}\,d\bs{W}^\eta_i,\nonumber\\
d\bs{p}_i&=\Big[(\gamma-up_i^2)\bs{p}_i+\lambda\sum_{j\neq i}\Theta(r_p-|\bs{r}_i-\bs{r}_j|)\,\bs{p}_j\Big]dt+\sqrt{2D_\zeta}\,p_i\,d\bs{W}^\zeta_i,
\label{eq:S_Landau_sim}
\end{align}
with minimum-image distances and $D_\zeta=bD$ ($b=1/2$ for $r_p=1$, Sec.~\ref{sec:SingleLandau_S}). As only ensemble averages are
computed, we use schemes that are accurate for the distribution of trajectories (weak accuracy), as in Sec.~\ref{sec:Numerics_S}. Since $\bs{p}=0$ is invariant under the
multiplicative noise, all particles start at uniformly random positions with small random momenta (Gaussian, standard deviation $0.15$), the same configuration for
all realisations at a given $D$, which are driven by independent noise. Each run has the total time $t_f=1000$, and observables are computed over $t\in[t_f/2,t_f]$; the first half is discarded as a transient.

\subsection{Splitting scheme}
We split the generator (Sec.~\ref{sec:Numerics_S}) of Eq.~\eqref{eq:S_Landau_sim} as $\mc{L}=\mc{L}_D+\mc{L}_K+\mc{L}_N$ with
\begin{align}
\mc{L}_D&=\sum_i\left[\bs{p}_i\cdot\nabla_{\bs{r}_i}+(\gamma-up_i^2)\bs{p}_i\cdot\nabla_{\bs{p}_i}\right],\qquad
\mc{L}_N=\sum_i\left[D\nabla_{\bs{r}_i}^2+D_\zeta p_i^2\nabla_{\bs{p}_i}^2\right],\nonumber\\
\mc{L}_K&=\lambda\sum_i\Big(\sum_{j\neq i}\Theta_{ij}\bs{p}_j\Big)\cdot\nabla_{\bs{p}_i},
\end{align}
with $\Theta_{ij}=\Theta(r_p-|\bs{r}_i-\bs{r}_j|)$, describing, respectively, the deterministic motion without alignment, the alignment, and all noises. One time step $h$ is the
symmetric (Strang) composition
\begin{align}
e^{h\mc{L}}\approx e^{\frac h2\mc{L}_K}e^{\frac h2\mc{L}_D}\,e^{h\mc{L}_N}\,e^{\frac h2\mc{L}_D}e^{\frac h2\mc{L}_K},
\label{eq:S_Landau_Strang}
\end{align}
with local error $O(h^3)$ (Sec.~\ref{sec:Numerics_S}), provided each factor is applied exactly. The sub-flows are as follows.
\begin{itemize}
\item[(D)] Exact. The vector field $(\gamma-up^2)\bs{p}$ is radial, so that the direction is conserved and the speed obeys $\dot p=\gamma p-up^3$. In terms of $q=p^{-2}$, $\dot q=-2\gamma q+2u$ is linear, which gives
\begin{align}
p\to f_\tau(p)=\frac{e^{\gamma\tau}p}{\sqrt{1+(u/\gamma)p^2\,(e^{2\gamma\tau}-1)}},\qquad
\bs{r}\to\bs{r}+\hat{\bs{p}}\,I_\tau(p),
\label{eq:S_Landau_flow}
\end{align}
where $I_\tau(p)=\int_0^\tau f_{\tau'}(p)\,d\tau'$ is the displacement. With $w=\sqrt{u/\gamma}\,p$ one has $\dot w=\gamma w(1-w^2)$ and $\frac{d}{d\tau}{\rm artanh}\,w=\gamma w$, so that
\begin{align}
I_\tau(p)=\frac{{\rm artanh}\,w(\tau)-{\rm artanh}\,w(0)}{\sqrt{\gamma u}}\qquad(w<1),
\label{eq:S_Landau_ID}
\end{align}
with ${\rm artanh}\to{\rm arcoth}$ for $w>1$. Close to $w=1$, where the difference of ${\rm artanh}$ is ill-conditioned, and for $w>1$, the second-order expansion $I_\tau\simeq p\tau+\frac12(\gamma p-up^3)\tau^2$ is used; for the step $\tau=h/2=0.025$ used here its relative error is below $10^{-3}$ for $p\le2p^*$. The flow is a contraction towards $p^*$ and imposes no stability restriction on $h$. Since positions are advanced inside this sub-flow, with the momentum at the beginning of the sub-step, the second sub-step uses the momentum after the noise step.
\item[(N)] Exact in law. The positions receive independent Gaussian increments $\sqrt{2Dh}\,\bs{G}$. The multiplicative noise is solved exactly as in sub-flow (M) of Sec.~\ref{sec:Numerics_S}: by Eq.~\eqref{eq:S_Landau_polar} without drift terms, $d\ln p=\sqrt{2D_\zeta}\,dW_\parallel$ and $d\theta=\sqrt{2D_\zeta}\,dW_\perp$, so that the speed is multiplied by $e^{\sqrt{2D_\zeta h}\,G_1}$ and the momentum is rotated by the angle $\sqrt{2D_\zeta h}\,G_2$, with independent standard normal variables $G_{1,2}$.
\item[(K)] At frozen positions the alignment is a linear equation, $\dot{\bs{p}}=\Lambda\bs{p}$ with $\Lambda=\lambda\,\mathsf{A}\otimes\mathbbm{1}$ and $\mathsf{A}$ the (symmetric) adjacency matrix of the neighbour network, whose exact solution is $e^{\tau\Lambda}\bs{p}$. We apply one explicit Euler step, $\bs{p}\to(\mathbbm{1}+\tau\Lambda)\bs{p}$, whose local error $\frac12\tau^2\Lambda^2\bs{p}$ does not cancel between the two half-kicks. For aligned particles with $n$ neighbours this is a relative error $\approx\frac12(\lambda n\tau)^2$ per half-kick. The neighbour list is built once per time step (positions change only in the sub-flows D and N) and used for both half-kicks.
\end{itemize}
For a single particle all factors are exact and the only error is the splitting error, so that the scheme is of second order for $\lambda=0$. With alignment, the Euler half-kick makes the scheme of first order in $h$ in the coupling.

\subsection{Milstein scheme and accuracy checks}
As an independent check we integrate Eq.~\eqref{eq:S_Landau_sim} with the Milstein scheme (Sec.~\ref{sec:Numerics_S}). For the multiplicative noise the diagonal It\^o--Taylor terms give, for $\alpha=x,y$,
\begin{align}
\Delta p_\alpha=\Big[(\gamma-up^2)p_\alpha+\lambda\sum_j\Theta_{ij}p_{j\alpha}\Big]h+\sqrt{2D_\zeta}\,p\,\Delta W^\zeta_\alpha+D_\zeta\,p_\alpha\left[(\Delta W^\zeta_\alpha)^2-h\right],
\end{align}
with $\Delta\bs{r}=\bs{p}h+\sqrt{2D}\Delta\bs{W}^\eta$; the neglected cross terms involve iterated integrals of independent Wiener processes, have zero mean and do not affect the weak order one. Both schemes use the same Gaussian random numbers. We find the following.
\begin{itemize}
\item \emph{Single particle.} For $\gamma=u=1/2$ and $h=0.05$, the splitting scheme reproduces $\langle p^2\rangle=\gamma/u$ to within $0.6\%$ for $0.05\le D_\zeta\le1.5$ ($8\times10^4$ particles), and the speed histograms agree with Eq.~\eqref{eq:S_Landau_rho}. At $D_\zeta=1/2$, where $\langle p^2\rangle=1$ and ${\rm Var}(p^2)=2$ exactly, the error of ${\rm Var}(p^2)$ is $-0.36$, $-0.13$, $-0.038$, $-0.012$ for $h=0.2$, $0.1$, $0.05$, $0.025$, decreasing by a factor $\approx3$ per halving of $h$ (a factor $4$ is expected for second order); the error of $\langle p^2\rangle$ is about $0.3\%$ or less for $h\le0.05$ (statistical errors of order $10^{-3}$). The Milstein errors of ${\rm Var}(p^2)$, $+0.14$ and $+0.06$ at $h=0.05$ and $0.025$, decrease only by a factor $\approx2$ per halving (first order), and the scheme is unreliable for $h=0.1$ (frequent clamping of divergent values) and unstable for $h=0.2$: the explicit step of the cubic term diverges for $p>\sqrt{(2+\gamma h)/(uh)}$ ($\approx9$, $6.4$, $4.6$ for $h=0.05$, $0.1$, $0.2$ at $\gamma=u=1/2$), a speed that the multiplicative noise reaches occasionally.
\item \emph{Interacting particles.} Table~\ref{tab:S_hdep} shows the dependence on $h$ for $N=200$, $\rho=1$, $\gamma=u=1/2$, $\lambda=0.3$ and $D=2D_\zeta$ ($r_p=1$) at two noise strengths, one in the ordered phase and one close to the crossover. Between $h=0.05$ and $0.025$, $\langle\Phi_p\rangle$ and $\langle\Phi\rangle$ change by $0.2\%$ and $0.5\%$ for $D_\zeta=0.25$, and by $1.1\%$ and $1.6\%$ for $D_\zeta=0.5$ (differences of two to five standard errors), consistently with the first-order error of the alignment step, while $\chi_p$ and $U_p$ differ by at most about two standard errors. Because the interaction has a hard cutoff, the formal order is not guaranteed for the interacting system, and the step-size dependence has to be checked for the parameters used. All results are obtained with the splitting scheme and $h=0.05$.
\end{itemize}

\begin{table}[h]
\centering
\begin{tabular}{c|c|cccc}
\hline\hline
$D_\zeta$ & $h$ & $\langle\Phi_p\rangle$ & $\langle\Phi\rangle$ & $U_p$ & $\chi_p$\\
\hline
0.25 & 0.1 & 0.8045(5) & 1.2439(9) & 0.9961(1) & 0.128(3)\\
 & 0.05 & 0.8072(2) & 1.2588(8) & 0.9963(1) & 0.123(3)\\
 & 0.025 & 0.8085(5) & 1.2656(11) & 0.9962(2) & 0.127(6)\\
\hline
0.5 & 0.1 & 0.5708(11) & 0.7622(16) & 0.9608(17) & 0.684(32)\\
 & 0.05 & 0.5796(21) & 0.7823(35) & 0.9616(17) & 0.695(32)\\
 & 0.025 & 0.5863(15) & 0.7952(28) & 0.9662(15) & 0.613(27)\\
\hline\hline
\end{tabular}
\caption{Step-size dependence of the order parameters of the interacting Rayleigh--Helmholtz particles for $N=200$, $\rho=1$, $\gamma=u=1/2$, $\lambda=0.3$, $D=2D_\zeta$, $t_f=100$ (statistics over $t\in[t_f/2,t_f]$). Mean and standard error (last digits in brackets) over six independent runs of 20 realisations each; $U_p$ and $\chi_p$ refer to $\Phi_p$.}
\label{tab:S_hdep}
\end{table}

\subsection{Additive momentum noise}
For purely additive momentum noise (Sec.~\ref{sec:LandauAdditive_S}), the noise generator is $\mc{L}_N=\sum_i[D\nabla_{\bs{r}_i}^2+D_\chi\nabla_{\bs{p}_i}^2]$ and the noise sub-flow (N) is a set of independent Gaussian shifts, $\bs{p}_i\to\bs{p}_i+\sqrt{2D_\chi h}\,\bs{G}'_i$ (exact; the direction of $\bs{p}_i$ is not preserved). All other sub-flows, including the position update, are unchanged, and the Milstein scheme reduces to the Euler--Maruyama scheme because the noise coefficient is constant. For $\gamma=u=1/2$ and $D_\chi=1/2$, where $\langle p^2\rangle=1.578$ and ${\rm Var}(p^2)=1.088$ from Eq.~\eqref{eq:S_Landau_add_moments}, the error of ${\rm Var}(p^2)$ is $-0.101$, $-0.028$, $-0.0077$, $-0.0025$ for the splitting scheme and $+0.35$, $+0.14$, $+0.063$, $+0.030$ for Euler--Maruyama, for $h=0.2$, $0.1$, $0.05$, $0.025$: a decrease by factors $3.6$, $3.6$, $3.1$ (second order) and $\approx2$ (first order), respectively. At $h=0.05$ the error of $\langle p^2\rangle$ is $0.03\%$ (splitting) and $0.1\%$ (Euler--Maruyama).

\subsection{Neighbour search and implementation}
Neighbour pairs within $r_p$ are found with a cell list, exactly as described in Sec.~\ref{sec:Numerics_S}, at a cost $O(N)$ per time step. The simulations use a C code in which independent realisations are distributed over OpenMP threads and different noise strengths $D$ over MPI ranks; each realisation uses its own random-number stream (xoshiro256** generator \cite{BlackmanVigna2021}, Gaussian variables from the polar method \cite{MarsagliaBray1964}), so that the results do not depend on the numbers of threads and ranks. The order parameters are sampled at every time step in the second half of the run, $t\in[t_f/2,t_f]$ (the more expensive spatial statistics of Sec.~\ref{sec:ObservablesLandau_S} every few time steps), and the position MSD is measured from the time $t_f/2$. Without interactions ($\lambda=0$), the simulations reproduce the single-particle results of Sec.~\ref{sec:SingleLandau_S} and the reference values of Sec.~\ref{sec:ObservablesLandau_S}. The parameters are listed in Table~\ref{tab:S_params_Landau}.

\begin{table}[h]
\centering
\begin{tabular}{l|l}
\hline\hline
linear and nonlinear feedback, alignment & $\gamma=u=\lambda=1/2$, interaction range $r_p=1$\\
noise strengths [Eqs.~\eqref{eq:Noise_eta}, \eqref{eq:Noise_zeta}] & $b=1/(2r_p^2)=1/2$, i.e., $D_\zeta=D/2$; $D=0.05$--$5$\\
additive momentum noise (Sec.~\ref{sec:LandauAdditiveOrder_S}) & $D_\chi=D/2$ in place of $D_\zeta$; $D=0.05$--$10$\\
density, system sizes & $\rho=1$, $N=200$--$10^4$, $L=\sqrt{N/\rho}$\\
time step, total time & $h=0.05$, $t_f=1000$ (observables over $t\in[t_f/2,t_f]$)\\
realisations & $\mc{N}_{tr}=300$--$600$ (multiplicative), $200$--$500$ (additive) per $D$ and $N$\\
\hline\hline
\end{tabular}
\caption{Parameters of the many-particle simulations of the Rayleigh--Helmholtz particles.}
\label{tab:S_params_Landau}
\end{table}

\section{Observables for the Rayleigh--Helmholtz particles}\label{sec:ObservablesLandau_S}

\subsection{Definitions}
For each realisation and time step we compute the order parameter of the momentum directions and the momentum order parameter,
\begin{align}
\Phi_p=\Big|\frac1N\sum_i\hat{\bs{p}}_i\Big|,\qquad \Phi=\Big|\frac1N\sum_i\bs{p}_i\Big|,\qquad \hat{\bs{p}}_i=\bs{p}_i/|\bs{p}_i|,
\end{align}
together with the mean-square momentum $N^{-1}\sum_ip_i^2$, which is compared with $\gamma/u$ [Eq.~\eqref{eq:S_Landau_moments}]. In contrast to the rotor model (Sec.~\ref{sec:Observables_S}), the speed distribution has Gaussian tails, so that all moments of $\Phi$ exist and both order parameters can be used: $\Phi_p$ measures the orientational order independent of the speeds, while $\Phi$ also weights it with the speeds and approaches the mean speed in a fully aligned state. Averages are taken over realisations and over $t\in[t_f/2,t_f]$. As in Sec.~\ref{sec:Observables_S}, we compute the susceptibilities and Binder cumulants of two-dimensional order parameters,
\begin{align}
\chi=N\left(\langle\Phi^2\rangle-\langle\Phi\rangle^2\right),\qquad U=2-\frac{\langle\Phi^4\rangle}{\langle\Phi^2\rangle^2},\qquad \Phi=\Phi_p,\Phi,
\end{align}
with errors from the jackknife over realisations and pooling of runs as described there.

\subsection{Reference values for non-interacting particles}
For non-interacting particles, $\bs{p}_i$ are independent and isotropic, and the results of Sec.~\ref{sec:Observables_S} apply with the speed moments of Eq.~\eqref{eq:S_Landau_moments}: $U=-(\kappa_v-2)/N$, with $\kappa_v=\langle p^4\rangle/\langle p^2\rangle^2$ for $\Phi$ and $\kappa_v=1$ for $\Phi_p$. The distribution of $\Phi$ is Rayleigh (central limit theorem). Since $\langle p^4\rangle/\langle p^2\rangle^2=1+2D_\zeta/\gamma$, we obtain
\begin{align}
&\Phi_p:\quad \langle\Phi_p\rangle\simeq\sqrt{\frac{\pi}{4N}},\quad \chi\simeq1-\frac\pi4,\quad U=\frac1N,\nonumber\\
&\Phi:\quad \langle\Phi\rangle\simeq\sqrt{\frac{\pi\gamma}{4uN}},\quad \chi\simeq\frac\gamma u\left(1-\frac\pi4\right),\quad U=\frac{1-2D_\zeta/\gamma}{N}.
\label{eq:S_Landau_ref}
\end{align}
For additive momentum noise (Sec.~\ref{sec:LandauAdditive_S}), the same relations hold with $\langle p^2\rangle$ from Eq.~\eqref{eq:S_Landau_add_moments} in place of $\gamma/u$, i.e., $\langle\Phi\rangle\simeq\sqrt{\pi\langle p^2\rangle/4N}$, $\chi\simeq\langle p^2\rangle(1-\pi/4)$, and $\kappa_v=1+{\rm Var}(p^2)/\langle p^2\rangle^2$. The reference value of $U$ for $\Phi$ changes sign at $D_\zeta=\gamma/2$, where $\bs{p}$ is a two-dimensional Gaussian variable ($\kappa_v=2$). In an ordered state, $U\to1$ for both order parameters.

\subsection{Spatial structure}\label{sec:SpatialLandau_S}
To characterise the spatial structure of the flock we compute two statistics in addition to the order parameters. \emph{Number fluctuations:} the box is divided into $m\times m$ sub-boxes of side $\ell=L/m$ ($\ell$ from $L/2$ down to $r_p/2$), and the variance of the number $n$ of particles per sub-box is computed as a function of the mean number $\bar n=N/m^2$. For uncorrelated positions $n$ is binomial, with ${\rm Var}_{\rm rand}(n)=\bar n(1-1/m^2)$. Writing $\Delta N=\sqrt{{\rm Var}(n)}\propto\bar n^\beta$ (fit for $\ell\le L/4$ and $\bar n\ge1$), $\beta=1/2$ for uncorrelated particles, while $\beta>1/2$ signals giant number fluctuations. \emph{Local density:} the number $n_{\rm nb}$ of neighbours of a particle within $r_p$ follows, for uncorrelated positions, a binomial distribution ${\rm Bin}(N-1,q)$ with $q=\pi r_p^2/L^2$ (periodic box). We compute the distribution $P(n_{\rm nb})$, its mean and variance, the clustering index ${\rm Var}(n_{\rm nb})/[(N-1)q(1-q)]$ ($=1$ for uncorrelated positions) and the fraction of isolated particles $P(n_{\rm nb}=0)$ compared with $(1-q)^{N-1}$. These estimators reproduce the references for uniformly random configurations. Non-interacting particles (Sec.~\ref{sec:SingleLandau_S}) have uniformly distributed, uncorrelated positions in the stationary state, which gives the reference for the interacting simulations.

\subsection{Order of the momentum directions with additive momentum noise}\label{sec:LandauAdditiveOrder_S}
\begin{figure}[h]
\centering
\includegraphics[width=\textwidth]{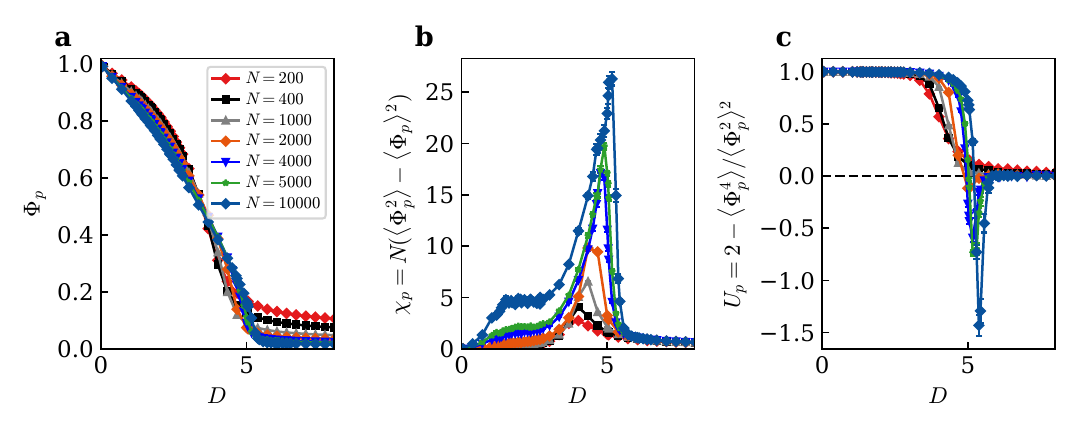}
\caption{Order of the momentum directions with purely additive momentum noise. (a) $\Phi_p=|(1/N)\sum_i\hat{\bs{p}}_i|$, (b) its susceptibility $\chi_p=N(\langle\Phi_p^2\rangle-\langle\Phi_p\rangle^2)$ and (c) its Binder cumulant $U_p=2-\langle\Phi_p^4\rangle/\langle\Phi_p^2\rangle^2$ as a function of $D$, for $N=200$--$10^4$ particles at density $\rho=1$, from simulations of Eq.~\eqref{eq:S_Landau_sim} with the multiplicative noise replaced by an additive momentum noise of strength $D_\chi=D/2$ (Sec.~\ref{sec:LandauAdditive_S}). Parameters: $\gamma=u=\lambda=1/2$, $r_p=1$, translational noise $D$; splitting scheme with $h=0.05$, total simulation time $t_f=1000$, observables computed over $t\in[t_f/2,t_f]$ and over $200$--$500$ realisations per point. The range $D\le8$ is shown; simulations extend to $D=10$, where the curves continue the disordered-phase trend. Error bars (jackknife over realisations) are shown in (b) and (c); the dashed line in (c) marks $U_p=0$. Compare with Fig.~\ref{fig:LandauOrder} of the main text for the multiplicative noise.}
\label{fig:S_LandauOrder_add}
\end{figure}

For comparison with Fig.~\ref{fig:LandauOrder} of the main text, we replaced the multiplicative noise $p_i\bs{\zeta}_i$ in Eq.~\eqref{eq:S_Landau_sim} by an additive momentum noise of strength $D_\chi=D/2$ (Sec.~\ref{sec:LandauAdditive_S}), which has the same strength for particles at the preferred speed $p^*=1$, keeping all other parameters (Fig.~\ref{fig:S_LandauOrder_add}).

The flocking phase then extends to considerably larger noise: the maximum of $\chi_p$ moves from $D\approx4.0$ for $N=200$ to $D\approx5.1$ for $N=10^4$, i.e., to larger noise with increasing $N$, whereas it moves to smaller noise ($D\approx2.45\to2.23$) with multiplicative noise. This shift is not explained by the single-particle reorientation rate, which at $D_\chi=2.6$ ($\approx1.7$) exceeds that at the multiplicative transition ($D_\zeta\approx1.1$). For $N\ge2000$, the Binder cumulant develops a negative minimum that deepens with the system size, from $U_p=-0.12(1)$ for $N=2000$ to $-1.43(10)$ for $N=10^4$, and the drop of $\Phi_p$ sharpens. A negative Binder cumulant signals coexistence of ordered and disordered states, the standard finite-size signature of the discontinuous flocking transition of Vicsek-type models, associated with travelling bands \cite{Gregoire2004,Chate2020}, which we have not checked for here. With multiplicative noise, instead, $U_p\ge-0.003(3)$ at all $D$ and $N$. The maxima of $\chi_p$ (from $\approx2.7$ to $\approx27$) are lower bounds for the largest systems, because the peaks are narrower than the $D$ grid ($\Delta D\approx0.1$--$0.33$). Deep in the ordered phase, ${\rm Var}(\Phi_p)$ increases with $N$ for $N\gtrsim1000$, unlike for multiplicative noise; whether this reflects slow relaxation or genuine large-scale fluctuations of the polar order cannot be decided from these data. In the disordered phase, $\Phi_p\approx1.5\sqrt{\pi/(4N)}$ and $\chi_p\approx0.50$ are closer to the values for uncorrelated directions than with multiplicative noise. The type of momentum noise generated by the measurements therefore matters: the multiplicative noise, which randomises the direction of motion at a rate independent of the speed, gives a transition without the coexistence signatures found for additive noise at the accessible sizes.

\subsection{Finite-size scaling}\label{sec:LandauFSS_S}
As for the dipolar particles (Sec.~\ref{sec:FSS_S}), we test the finite-size scaling of a continuous transition, $\Phi_p=L^{-\beta/\nu}F_\Phi(x)$, $\chi_p=L^{\gamma/\nu}F_\chi(x)$ and $U_p=F_U(x)$ with $x=(D-D_c)L^{1/\nu}$, where $D_c$ and $\nu$ are common to the three quantities and the parameters minimise the mean collapse quality $S$ (in units of the statistical errors, $S\approx1$ for a collapse within the errors). We use $N\ge1000$; the quoted errors are statistical, from fits to resampled data.

\begin{figure}[h]
\centering
\includegraphics[width=\textwidth]{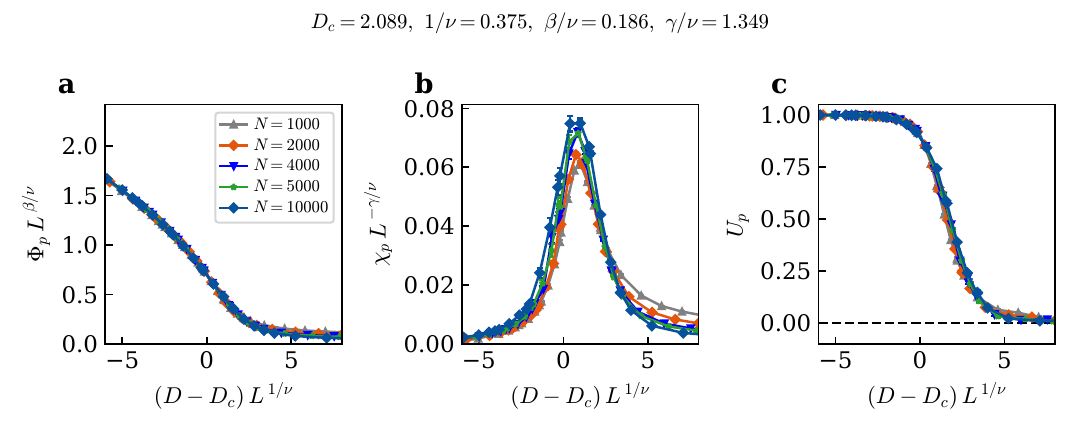}
\caption{Finite-size scaling collapses of (a) the order parameter of the momentum directions $\Phi_p$, (b) its susceptibility $\chi_p$ and (c) its Binder cumulant $U_p$ for the Rayleigh--Helmholtz particles with multiplicative noise (data of Fig.~\ref{fig:LandauOrder}), with $D_c$ and $\nu$ common to the three quantities. Parameters: $\gamma=u=\lambda=1/2$, $r_p=1$, $D_\zeta=D/2$, $\rho=1$, $h=0.05$, $t_f=1000$. Sizes $N=1000$--$10^4$ and $1.4\le D\le2.9$ are used in the fit; the fitted parameters are given above the panels. Collapse quality $S=24$. The dashed line in (c) marks $U_p=0$.}
\label{fig:S_FSS_Landau}
\end{figure}

\emph{Multiplicative noise.} For $1.4\le D\le2.9$ the three quantities collapse well by eye (Fig.~\ref{fig:S_FSS_Landau}), with $D_c=2.089(4)$, $1/\nu=0.375(2)$, $\beta/\nu=0.186(2)$ and $\gamma/\nu=1.349(5)$. The collapse is, however, not within the statistical errors: $S=24$ ($3.2$, $57$ and $13$ for $\Phi_p$, $\chi_p$ and $U_p$). It is limited mainly by the susceptibility, whose rescaled maxima still grow with $N$ [Fig.~\ref{fig:S_FSS_Landau}(b)]: the maxima themselves grow as $L^{1.56}$ for $N\ge1000$, faster than the fitted $\gamma/\nu$. The parameters depend on the fit window more than the statistical errors allow ($1/\nu=0.32$, $\beta/\nu=0.18$ and $\gamma/\nu=1.47$ for $1.6\le D\le2.6$), and separate collapses of $\Phi_p$, $\chi_p$ and $U_p$ give $D_c=2.14$, $2.00$ and $2.17$. The exponents satisfy the hyperscaling relation $\gamma/\nu+2\beta/\nu=2$ only approximately ($1.72$--$1.82$), and $\nu\approx3$ is large, as for the dipolar particles without measurement noise. Unlike the dipolar particles with multiplicative noise (Sec.~\ref{sec:FSS_S}), the Binder cumulants of different sizes meet near $D\approx2.0$--$2.2$ and collapse with the same $D_c$ and $\nu$ as $\Phi_p$ and $\chi_p$. The finite-size behaviour is thus consistent with a continuous transition near $D_c\approx2.1$ ($D_\zeta\approx1.05$), but strong corrections to scaling at the accessible sizes ($L\le100$) prevent reliable exponents.

\emph{Additive noise.} No collapse exists. The best common fit in the transition region ($4.4\le D\le5.8$, $N\ge1000$) has $S=118$, with $D_c=6.0$, beyond all susceptibility maxima, and $\gamma/\nu=0.22$ and $\beta/\nu=0.61$, which are inconsistent with the growth of the measured maxima ($\propto L^{1.38}$) and with hyperscaling. This is expected from the signatures of a discontinuous transition (Sec.~\ref{sec:LandauAdditiveOrder_S}): the Binder cumulant develops a minimum that deepens with $N$ instead of curves crossing at a common point, and the susceptibility maxima drift to larger $D$ with $N$. At a discontinuous transition the maxima would eventually grow as $L^d=N$ and shift as $L^{-d}$; the present sizes and the coarse $D$ grid do not reach this regime, so we do not attempt a scaling analysis of this kind.

\subsection{Number fluctuations}\label{sec:LandauNumberFluct_S}
\begin{figure}[h]
\centering
\includegraphics[width=\textwidth]{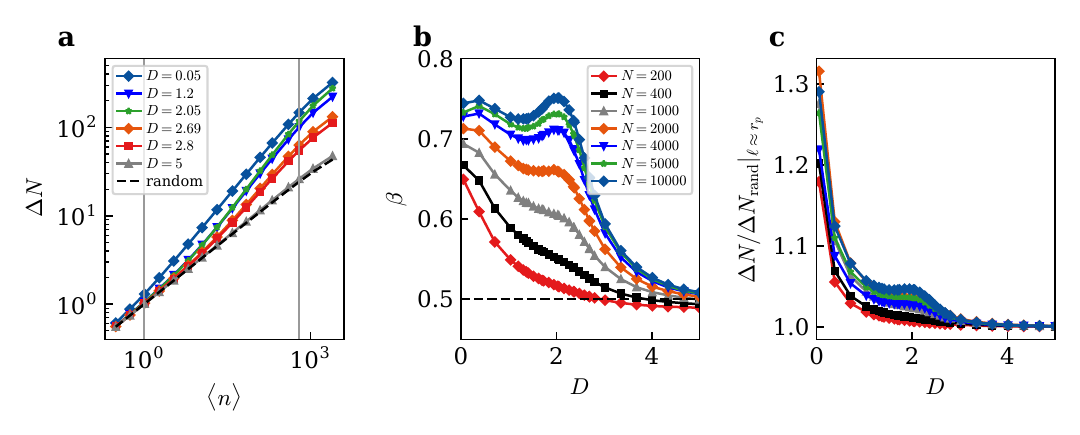}
\caption{Number fluctuations of the Rayleigh--Helmholtz particles with multiplicative noise, for the parameters of Fig.~\ref{fig:LandauOrder} of the main text ($\gamma=u=\lambda=1/2$, $r_p=1$, $D_\zeta=D/2$, $\rho=1$, $h=0.05$, $t_f=1000$). (a) Standard deviation $\Delta N$ of the number of particles in sub-boxes of side $\ell=L/m$ versus their mean occupation $\langle n\rangle=N/m^2$, for $N=10^4$ and several $D$; the dashed line is the reference $\Delta N_{\rm rand}$ for uncorrelated positions, and the vertical lines mark the fit range $\langle n\rangle\ge1$, $\ell\le L/4$. (b) Number-fluctuation exponent $\beta$ obtained from a fit of $\ln\Delta N$ versus $\ln\langle n\rangle$ in this range, as a function of $D$ for $N=200$--$10^4$; the dashed line marks $\beta=1/2$. (c) Excess fluctuations $\Delta N/\Delta N_{\rm rand}=({\rm Var}/{\rm Var}_{\rm rand})^{1/2}$ at the sub-box size $\ell$ closest to the interaction range $r_p$.}
\label{fig:S_NumberFluct_Landau}
\end{figure}

Figure~\ref{fig:S_NumberFluct_Landau} shows the number fluctuations (Sec.~\ref{sec:SpatialLandau_S}) for the simulations with multiplicative noise of Fig.~\ref{fig:LandauOrder} of the main text. In the disordered phase, $\Delta N$ follows the random reference $\Delta N_{\rm rand}=[\langle n\rangle(1-1/m^2)]^{1/2}$ on all scales, whereas in the ordered phase and near the transition it grows faster with the box size, reaching six to seven times the random value for the largest sub-boxes ($N=10^4$). The exponent $\beta$ of $\Delta N\propto\langle n\rangle^\beta$ is anomalous throughout the ordered phase, $\beta\approx0.73$--$0.75$ for $N=10^4$, with a weak maximum near the critical point $D_c\approx2.1$ (Sec.~\ref{sec:LandauFSS_S}), and it approaches $1/2$ for $D\gtrsim4$. These values are below the $\beta\approx0.8$ of giant number fluctuations in polar flocks \cite{TonerTu1998,Ramaswamy2010,Chate2020} and below those of the dipolar particles (Sec.~\ref{sec:NumberFluct_S}), but $\beta$ still increases with $N$ (e.g., from $0.65$ for $N=200$ to $0.74$ for $N=10^4$ at $D=0.05$). On the scale of the interaction range, the excess fluctuations are small, $\Delta N/\Delta N_{\rm rand}\lesssim1.3$, so that, as for the dipolar particles, the anomalous fluctuations originate from large-scale density correlations rather than from local aggregation.

\begin{figure}[h]
\centering
\includegraphics[width=\textwidth]{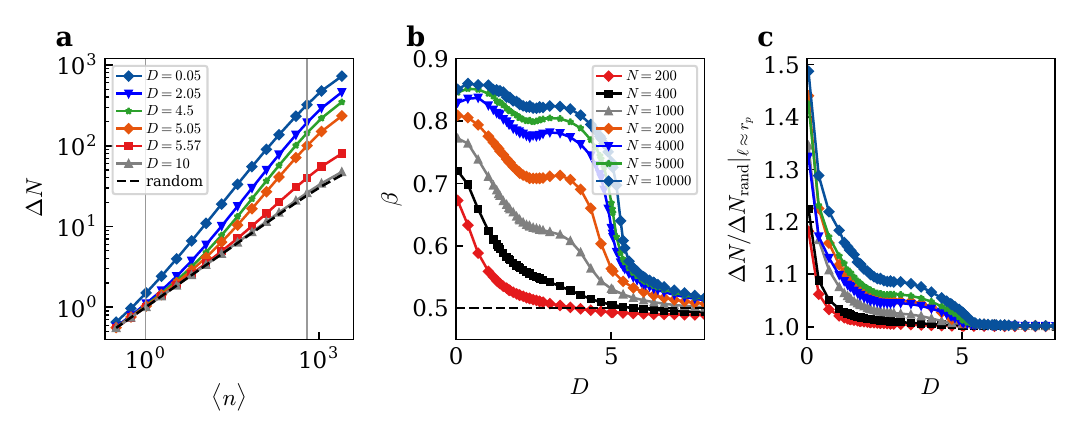}
\caption{Number fluctuations of the Rayleigh--Helmholtz particles with additive momentum noise $D_\chi=D/2$, for the parameters of Fig.~\ref{fig:S_LandauOrder_add} ($\gamma=u=\lambda=1/2$, $r_p=1$, $\rho=1$, $h=0.05$, $t_f=1000$). (a) $\Delta N$ versus $\langle n\rangle=N/m^2$ for $N=10^4$ and several $D$; the dashed line is the random reference $\Delta N_{\rm rand}$, and the vertical lines mark the fit range $\langle n\rangle\ge1$, $\ell\le L/4$. (b) Number-fluctuation exponent $\beta$ versus $D$ for $N=200$--$10^4$; the dashed line marks $\beta=1/2$. (c) Excess fluctuations $\Delta N/\Delta N_{\rm rand}=({\rm Var}/{\rm Var}_{\rm rand})^{1/2}$ at the sub-box size $\ell$ closest to $r_p$. The range $D\le8$ is shown; compare with Fig.~\ref{fig:S_NumberFluct_Landau} for the multiplicative noise.}
\label{fig:S_NumberFluct_Landau_add}
\end{figure}

With additive momentum noise (Fig.~\ref{fig:S_NumberFluct_Landau_add}), the density fluctuations are considerably stronger: for $N=10^4$, $\Delta N$ reaches $17$ times the random value at small noise, and $\beta\approx0.82$--$0.85$ for $D\lesssim3$, comparable to giant number fluctuations in polar flocks and to the dipolar particles. The exponent drops abruptly across the transition, which sharpens and moves to larger $D$ with increasing $N$ (Sec.~\ref{sec:LandauAdditiveOrder_S}), and approaches $1/2$ only slowly in the disordered phase. The local excess is also larger, $\Delta N/\Delta N_{\rm rand}\approx1.5$ at small noise. Such strong density fluctuations are consistent with the coexistence signatures found for the additive noise, which in Vicsek-type models accompany density bands \cite{Gregoire2004,Chate2020}.

\subsection{Local density}\label{sec:LandauLocalDensity_S}
The local environment of the particles is characterised by the number $n_{\rm nb}$ of other particles within the interaction range $r_p$ of a particle (Sec.~\ref{sec:SpatialLandau_S}). For uncorrelated positions, $n_{\rm nb}$ follows the binomial distribution ${\rm Bin}(N-1,q)$ with $q=\pi r_p^2/L^2$, so that $\langle n_{\rm nb}\rangle_{\rm rand}=(N-1)q\approx\pi\rho r_p^2$. We define the clustering index as the variance of $n_{\rm nb}$ relative to this reference,
\begin{equation}
{\rm clustering\ index}=\frac{{\rm Var}(n_{\rm nb})}{(N-1)q(1-q)},
\end{equation}
which equals $1$ for uncorrelated positions and exceeds $1$ when particles are found preferentially in dense or dilute regions, i.e., when the number of neighbours fluctuates more strongly from particle to particle than for a uniform distribution. Since the average is taken over particles, $\langle n_{\rm nb}\rangle/\langle n_{\rm nb}\rangle_{\rm rand}>1$ likewise indicates that a typical particle sits in a region denser than the average density $\rho$.

\begin{figure}[h]
\centering
\includegraphics[width=\textwidth]{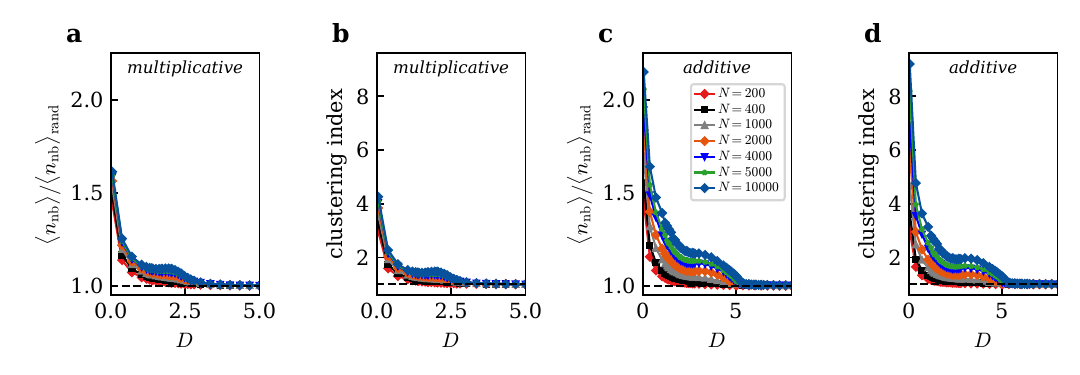}
\caption{Local density of the Rayleigh--Helmholtz particles. (a,c) Mean number of neighbours within $r_p$, relative to the value $\langle n_{\rm nb}\rangle_{\rm rand}=(N-1)\pi r_p^2/L^2$ for uncorrelated positions, and (b,d) clustering index ${\rm Var}(n_{\rm nb})/[(N-1)q(1-q)]$, as functions of $D$ for $N=200$--$10^4$, with (a,b) multiplicative momentum noise $D_\zeta=D/2$ (data of Fig.~\ref{fig:LandauOrder}) and (c,d) additive momentum noise $D_\chi=D/2$ (data of Fig.~\ref{fig:S_LandauOrder_add}). Parameters: $\gamma=u=\lambda=1/2$, $r_p=1$, $\rho=1$, $h=0.05$, $t_f=1000$. The dashed lines mark the random value $1$.}
\label{fig:S_Neighbours_Landau}
\end{figure}

Figure~\ref{fig:S_Neighbours_Landau} shows both quantities for the two types of momentum noise. With multiplicative noise [Fig.~\ref{fig:S_Neighbours_Landau}(a,b)], the excess is largest at the smallest noise, $\langle n_{\rm nb}\rangle/\langle n_{\rm nb}\rangle_{\rm rand}=1.61$ and a clustering index of $4.3$ for $N=10^4$ at $D=0.05$, where the translational noise is also weakest. In the ordered phase at larger noise, the excess is moderate ($\approx1.1$ and $\approx1.5$ for $1\lesssim D\lesssim2.3$), with a weak maximum near the transition, and it vanishes for $D\gtrsim3$. With additive noise [Fig.~\ref{fig:S_Neighbours_Landau}(c,d)], local clustering is about twice as strong: for $N=10^4$, $\langle n_{\rm nb}\rangle/\langle n_{\rm nb}\rangle_{\rm rand}=2.15$ and a clustering index of $9.2$ at $D=0.05$, and $\approx1.2$ and $\approx2.0$ on the plateau $2\lesssim D\lesssim3$. Both quantities fall to their random values across the transition, at $D\approx5.2$--$5.6$ for the largest systems. In both cases, the excess grows with $N$ in the ordered phase, consistent with the growth of the number-fluctuation exponent $\beta$ (Sec.~\ref{sec:LandauNumberFluct_S}). The stronger local clustering with additive noise agrees with its stronger large-scale density fluctuations.

\end{document}